\documentclass[11pt]{article}
\usepackage[utf8]{inputenc}
\usepackage{amsmath}
\usepackage{bbm}
\usepackage{hyperref}
\usepackage{cleveref}
\usepackage{pslatex}
\usepackage{graphicx}
\usepackage{tabularx}
\usepackage[T1]{fontenc}
\usepackage{threeparttable}
\usepackage{booktabs}
\usepackage{float}
\usepackage{floatpag}
\usepackage{blindtext}
\usepackage{etoolbox}
\usepackage{pdflscape}
\usepackage{array}
\usepackage{float}
\usepackage{soul}
\usepackage{color}
\usepackage{amssymb}
\usepackage{rotating}
\usepackage{caption}
\usepackage{needspace}
\usepackage{multirow}
\usepackage{mathabx}
\usepackage{amsthm}
\usepackage{placeins}
\usepackage{setspace}
\usepackage{authblk}
\usepackage{comment}
\usepackage{epstopdf}
\usepackage{layout}
\usepackage{layouts}
\usepackage{xcolor}
\usepackage[maxfloats=256]{morefloats}
\usepackage{bm}
\usepackage{siunitx}
\usepackage[margin=0.92in]{geometry}
\newcolumntype{L}[1]{>
{\raggedright\let\newline\\\arraybackslash\hspace{2pt}}m{#1}}
\newcolumntype{C}[1]{>{\centering\let\newline\\\arraybackslash\hspace{2pt}}m{#1}}
\newcolumntype{R}[1]{>{\raggedleft\let\newline\\\arraybackslash\hspace{2pt}}m{#1}}

\usepackage{xr}

\usepackage{subcaption}
\usepackage{changepage}
\usepackage{fancyhdr}

\usepackage[margin=0.92in]{geometry}

\renewcommand{\Pr}[2][{}]{\mathbb{P}_{#1}\left(#2\right)}
\newcommand{\E}[2][{}]{\mathbb{E}_{#1}\left[#2\right]}

\newcommand{\R}{\mathbb{R}}
\newcommand{\D}{\mathcal{D}}

\newcommand{\Z}{\mathbb{Z}}
\newcommand{\N}{\mathbb{N}}

\newcommand{\med}[1]{\text{Med}[#1]}

\providecommand{\keywords}[1]{\textbf{{Keywords:}} #1}

\newtheorem{theorem}{Theorem}[section]

\newtheorem{lemma}{Lemma}[theorem]

\crefname{assumption}{Assumption}{Assumptions}
\Crefname{assumption}{Assumption}{Assumptions}

\title{Social influence and collective wisdom in sequential estimation}

\author[1,2]{Marina Kontalexi}
\author[1,3]{Alexandros Gelastopoulos}
\author[1]{Pantelis P. Analytis} 
\affil[1]{Department of Business and Management, University of Southern Denmark}
\affil[2]{National Technical University of Athens}
\affil[3]{Department of Social and Behavioral Sciences, Toulouse School of Economics, University of Toulouse Capitole, Toulouse, France}

\date{\today}
\begin{document}

\maketitle
\thispagestyle{fancy}  

\pagenumbering{arabic}


\begin{abstract}


Social influence is widely believed to undermine collective wisdom in sequential decision making, yet so far we lack a theoretical account of when it does so in estimation settings. Here, we develop a general framework for studying how the aggregate signal shown to people affects the accumulation of collective wisdom in sequential estimation. We prove that social systems displaying the mean of previous responses converge to a unique equilibrium, and collective performance is no worse than if people answered independently. By contrast, social systems displaying the median are path-dependent with a continuum of possible equilibria, the size of which depends only on the proportion of people who copy the signal. We test a set of new predictions for social systems displaying the median using data from a large-scale experiment on crowd wisdom covering 399 estimation tasks. We find that in settings where many people copy the observed median, the social system converges quickly to an equilibrium response and collective performance deteriorates substantially compared with independent responses. We then propose a simple correction that preserves both the social signal and collective performance, namely excluding from the displayed signal the responses of people who simply copied the signal. Our framework allows for arbitrary continuous rules by which people combine their own belief with the social signal and can be extended to other aggregation metrics.

\end{abstract}


\maketitle

\newpage

\section{Introduction}

More than a century ago, Francis Galton conducted an ingenious experiment at a Plymouth fair that would come to define an entire field of research --- he asked people to estimate the weight of an ox that was exhibited at
the fair. Around 800 people, many of them quite knowledgeable in the domain (farmers, butchers, and traders), participated in Galton's pioneering field study, and provided an estimate for the ox's weight. Galton found that the median estimate was surprisingly close to the actual weight of the ox (1207 pounds vs. 1198 pounds actual weight) \cite{galton1907vox}, a result that has fascinated scientists working across fields and the general public alike, and is behind the recent resurgence of the notion of the wisdom of the crowds \cite{surowiecki2005wisdom,wallis2014revisiting,davis2014crowd,sunstein2015wiser}. Since then, the idea of crowd wisdom has been effectively applied in a wide array of domains, ranging from predicting key performance indicators of economies \cite{mannes2014wisdom}, to forecasting the value of stocks \cite{da2020harnessing}, predicting the outcome of sports events \cite{madsen2025goal}, or even predicting the size of effects produced in scientific experiments \cite{forsell2019predicting}.

As soon as Galton published his results, a debate sparked about whether the mean or median is a better metric to capture collective wisdom \cite{hooker1907mean}. Galton himself had a preference for the median, as he believed that it had better properties and resembled the principle of majority voting \cite{galton1907one,black1948rationale}. However, in his study, the mean happened to be even closer to the correct answer (see \cite{surowiecki2005wisdom}, 1197 vs. 1198 pounds actual weight). After more than a century of scientific debate, the question has not been fully settled. The mean appears to outperform other metrics in domains where the distribution of responses is bell-shaped and well behaved \cite{genre2013combining,stigler1977robust}, but the median or geometric mean have proven to be much more robust in settings where the distribution of estimates are skewed or heavy-tailed \cite{huber2011robust,lobo2026fat,jayles2017social,becker2017network}. This debate has been conducted almost entirely under Galton's assumption of independence. Once people respond sequentially and observe an aggregate of earlier answers, as it is often done in crowdsourcing systems and online platforms \cite{muchnik2013social, botelho2024audience}, the metric is no longer just a summary statistic to be evaluated on bias and/or robustness; it becomes a signal that shapes what people will do next. The choice among metrics thus becomes a design decision that affects how the social system evolves.



So far, several empirical contributions have shown that social influence can undermine the wisdom of the crowds in settings where people have access to the responses of other individuals \cite{lorenz2011social,simoiu2019studying,da2020harnessing}, but without considering that the aggregation metric shown to participants (e.g., mean or median) may itself have a large impact on the results. In addition, the existing theory offers limited traction in that regard. Formal work on social influence and collective wisdom has concentrated on binary or discrete choice settings, where 
informational cascades may lock in \cite{frey2021social,bikhchandani1992theory,banerjee1992simple,acemoglu2022learning,analytis2023ranking,becker2022crowd}, or game theoretical forecasting settings, where agents simultaneously express their beliefs about the likelihood of an event to occur \cite{jia2023herding}. Yet neither maps onto sequential estimation, in which responses are both sequential and continuous. Furthermore, current accounts of why social influence harms estimation remain verbal or statistical \cite{lorenz2011social,page2008difference}, and the few existing formal models either let people observe the full history of previous actions \cite{lee1993convergence,eyster2010naive} or take the displayed aggregate as given \cite{vives1993fast,besbes2018information}. None of the earlier models elaborate on how the choice of aggregate shapes the dynamics of social systems, so the literature does not which metrics are vulnerable to social influence, or by how much.   

 In this contribution, we put forward a novel theoretical framework for studying the effect of social influence in sequential estimation settings when different aggregation metrics are used to summarize collective wisdom. We start from sensible behavioral assumptions about individual-level behavior and use the theory of stochastic processes to generate aggregate-level predictions \cite{hill1980strong,kontalexi2025social}. Each individual is presented with an aggregation metric of the responses of all previous individuals, which can be their mean, geometric mean, or median. In our model, some people copy the observed metric and report back the same value (e.g. because they consider their own private signal relatively uninformative), and the rest integrate their own initial belief and the current aggregation metric. We then study the behavior of the social system when different aggregation metrics are used to communicate the collective knowledge accumulated. 
 
 We show that social influence can produce strikingly different collective behavior patterns depending on which aggregation measure is used. When people have access to (or cognitively process) the mean (or geometric mean) of the previous responses, the system converges to a unique equilibrium, which is predicted to be the same as the mean (geometric mean) of the distribution of individual beliefs. Thus, any negative effect of social influence should be due to the increased statistical variance (as opposed to bias) for short sequences of decision-makers. This effect should dissipate as the number of decision-makers increases. By contrast, when people have access to (or use) the median of past responses, the social system is path-dependent and may converge to any value within an interval, the size of which increases with the proportion of people that copy the previous aggregate response (copiers) and is independent of the strength of social influence for non-copiers. In addition, the time required for convergence decreases rapidly as the proportion of copiers increases. Thus, in the case of the median, but not for the mean, systems where a larger proportion of people copy the social signal are more erratic and sensitive to initial responses, and the potential of social influence to undermine collective wisdom is much greater. 

 We test the new theoretical predictions about the median by reanalyzing data from a recent large scale experiment on the wisdom of the crowd with and without social influence conducted by Simoiu et al. \cite{simoiu2019studying}. At the same time, we reassess older propositions about the collective wisdom produced by different aggregation metrics. The experiment reported by Simoiu et al. \cite{simoiu2019studying} is unprecedented in its scale and featured several hundreds of categorical and estimation questions. It included a control condition with a classic estimation task in which people gave responses without any social influence, and three conditions where people observed a social signal before responding. Each condition had more than 100 participants. In one of the social influence conditions, which is pertinent to our theory, people provided estimates sequentially after observing the aggregated historical median. In our re-analysis, we focus on 20 distinct question domains of estimation questions, with 19 to 20 questions each. In total, we reanalyze 399 eligible questions, with a total of 99662 responses, divided almost equally between the control and the relevant social influence condition. 
 
 
In the original study, Simoiu et al. \cite{simoiu2019studying} examined whether social influence undermines collective wisdom, comparing the crowd performance of different conditions. They demonstrated that showing the aggregated median response had a detrimental effect on collective wisdom, by focusing on the effect of initial accuracy and domain-level expertise on crowd performance. Our reanalysis of the study highlights the moderating role of the probability of copying for the social system. We show that, in line with our theoretical predictions, social influence has an increasingly negative effect on collective wisdom as the proportion of individuals copying the historical median increases. In question domains where a small proportion of people copied, the collective outcome was comparable with the control condition. By contrast, collective performance was worse than in the control condition in domains where many people copied the median. Social systems with many copiers converged much faster, and in most cases the resulting estimate was further away from the truth. Thus, although the median was by far the best metric of collective wisdom in the control condition, collective wisdom could not live up to its potential in social systems where many individuals copied the social signal. 

\enlargethispage{5mm}

Taken together, our results provide a mechanistic account of how social influence shapes collective wisdom in sequential estimation, and identify a single measurable quantity — the proportion of respondents who simply copy the displayed value — that governs how far a social system can diverge from a crowd of individuals who estimate a quantity independently. Our results also have a direct implication for the design of online information systems. Because copiers can be readily identified from response data in real-time, systems that display the median can exclude them from the aggregate shown to later respondents. We provide simulation evidence that such a correction eliminates path dependence and restores a unique equilibrium at a small cost in accuracy. Our framework extends naturally to study other aggregation metrics and interaction structures, and it can accommodate different behavioral strategies for combining private and social signals.

\section{The model}

We study a setting where people make estimates sequentially. We assume that a proportion of individuals copies the provided aggregate estimate, while the rest respond with a convex combination of their initial beliefs and the observed signal. Copying and weighing of own and social information are behavioral strategies that are prevalent in the experimental literature on social learning \cite{henrich2015secret,toyokawa2019social,rendell2010copy}, advice-taking, and belief-updating \cite{soll2009strategies,yaniv2000advice,larrick2006intuitions}, and can be effective heuristic strategies or even rational responses from a Bayesian point of view \cite{bahrami2010optimally,banerjee1992simple,bikhchandani1992theory,schlag1998imitate}.


Formally, a population of individuals sequentially report their response to an estimation question, as a value in the interval $[0,1]$. The $i$-th agent has a latent belief $r_i$, drawn from a given continuous distribution $\D$, which reflects their response in the absence of any social information. For simplicity, we assume that $\D$ has full support on the interval $[0,1]$. Each agent is also presented with an aggregated signal $x$ of all previous responses (mean or median). With probability $c\in (0,1)$, the agent copies the observed information $x$, independently of the value of $x$ and their latent belief. Otherwise, the agent reports a weighted average of their latent belief and the signal. That is, the $i$-th agent's response is 


\begin{equation}
\label{eqModel2}
    R_i = 
\begin{cases} 
x & \text{w.p.}\;c \\ \lambda x +(1-
\lambda)r_i & \text{w.p.}\;1-c,
\end{cases} 
\end{equation}
where $\lambda \in [0,1)$. 


\subsection{Dynamics when presenting (or responding to) the Mean}
\label{sec:mean}

We will develop our theory building on the concept of a social influence curve to describe how a social system may gradually adapt and converge to a value. Social influence curves have been used in binary choice settings to illustrate that social systems may sustain more than one equilibria and are inherently unpredictable \cite{simon1954bandwagon,granovetter1978threshold,arthur1994increasing,gelastopoulos2026marginal}. Here we adapt and extend the theory to study sequential estimation settings.

Assume first that the signal $x$ that agents receive is the average of the responses of all previous individuals, that is $x=\overline{R}_{i-1}=\frac{1}{i-1}\sum_{j=1}^{i-1}R_j$. Let us denote by $\mu$ the population mean of the latent beliefs, that is $\mu=\E{r_i}=\E{r_1}$. We are interested in whether the empirical average $\overline{R}_n$ converges to the population mean $\mu$ as the number of agents grows ($n\to\infty$). If this is always the case, then social influence has no long-term impact on the wisdom of the crowds; the average of a large number of estimates will be the same with or without social influence.

To answer this question, we first calculate the conditional expectation of $R_i$, the response of the $i$-th agent, conditioned on the observed empirical mean $x$. We have from \cref{eqModel2},
\begin{equation}
\begin{aligned}
\label{eqConditionalMean}
    \E{R_i\mid x} & = c\cdot \E{x\mid x}+(1-c)\cdot \E{\lambda\cdot x+(1-\lambda)r_i\mid x}\\
    & = cx+\lambda (1-c)x+(1-\lambda)(1-c)\E{r_i}\\
    & = (c+\lambda-c\lambda)\cdot x+(1-\lambda)(1-c)\cdot \mu.
\end{aligned}
\end{equation}
We have used the fact that the latent belief $r_i$, the observed signal $x$, and whether the agent reports $x$ or $r_i$ are jointly independent.

\begin{figure} [tb!]
    \centering
    \includegraphics[width=0.80\linewidth]{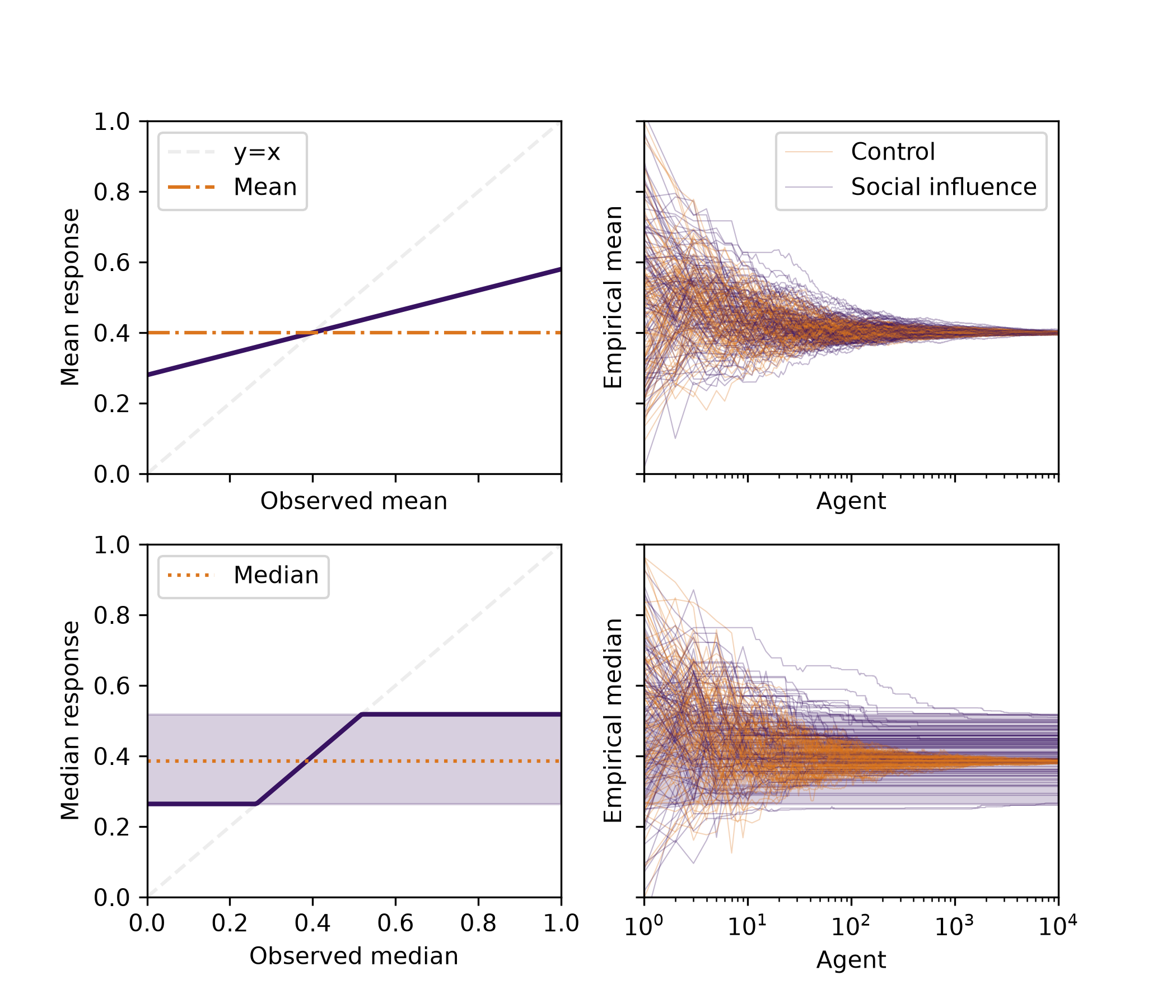}
    \caption{Comparison of two otherwise identical sequential estimation systems described by \cref{eqModel2} where the mean or the median is used to aggregate the accumulated social information. \textbf{Left}: The social influence curves of the systems with respect to the signal used. In the system where the mean of previous responses is used as the signal (top), the social influence curve crosses the diagonal only once, exactly at the mean of the latent belief distribution $\mu:=\E{r_i}$. For the system with the median as the signal, the social influence curve lies on top of the diagonal for an interval of values of $x$. All the values in that interval are possible long-term limits of the social system, implying that the system may converge to any of them. \textbf{Right}: The trajectories of the mean (top) and the median (bottom) in the corresponding systems with and without social influence (purple vs. orange color). The system where the mean is used as a social signal converges to the mean response of the original distribution after a few hundred individuals have provided a response. By contrast, the system where the median is used has different macroscopic behavior, depending on the existence or not of social influence. When there is no social influence, the system converges to the median of the latent distribution. However, under social influence, the system may converge to a wide interval of possible values. Each simulation involved 10000 agents with latent beliefs drawn i.i.d. from $\text{Beta}(2,3)$, copying parameter $c=0.3$, and $\lambda=0$. We repeat this procedure 100 times per condition (400 times total).} 
    \label{fig:trajectories}
\end{figure}

As a function of $x$, $\E{R_i\mid x}$ tells us how the observed empirical mean affects the expected response of the agent, and we call it the \textit{social influence (SI) curve}, consistent with previous uses of the term \cite{kontalexi2025social,gelastopoulos2026marginal,keijzerpreference}: the function that gives the expected value of the response of a participant, for a given value of the aggregate signal. \Cref{eqConditionalMean} shows that for the model we consider, this function is a straight line (see also \cref{fig:trajectories}).

\begin{figure} [htbp!]
    \centering
    \includegraphics[width=0.9\linewidth]{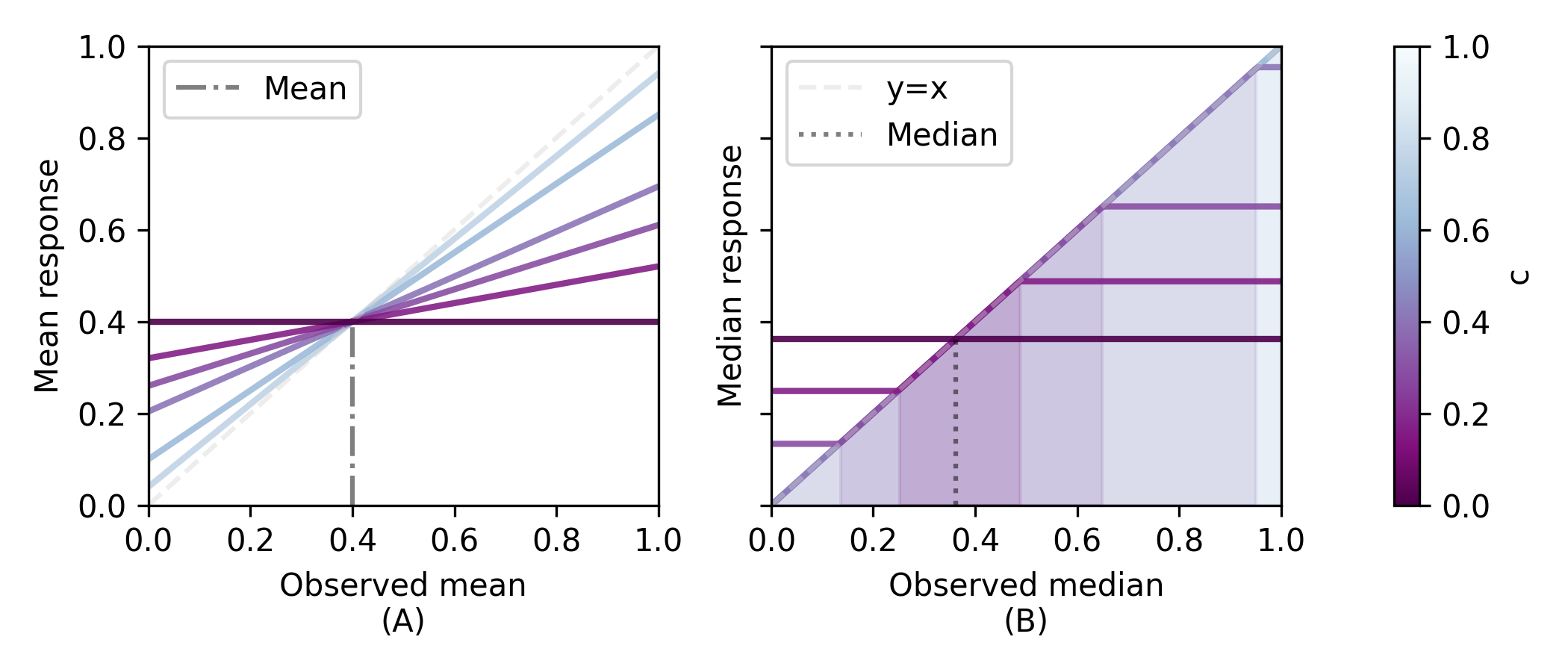}
    \caption{Social influence curves and possible equilibria for the model given by \cref{eqModel2} with $\lambda=0$, 
    when the displayed information is the mean (left) vs. median (right) and for varying proportions of copying probability. \textbf{Left:} When the mean is displayed instead of the median, there is a unique equilibrium at the population mean; given enough time, the system will converge to this value (Theorem~\ref{theoremMean}). \textbf{Right:} When the displayed information is the median, the proportion $c$ of people copying the displayed value has a drastic impact on the region of possible equilibria. As $c$ increases, the set of possible equilibria also increases, and for $c \geq 0.5$ it spans the entire range of possible answers.} 
    \label{fig:avg_med} 
\end{figure}

The point where the social influence curve crosses the $45^o$ line $y=x$ is of special interest. To see this, note that 
if $\E{R_i\mid x}>x$, then future agents will tend (on average) to report a higher value than the current empirical average, hence this average will tend to increase. Similarly, when $\E{R_i\mid x}<x$, agents tend to give answers smaller than $x$, leading this average to decrease over time. An \textit{equilibrium} occurs when $\E{R_i\mid x}=x$, that is, at a value where agents on average report a value equal to the one they observe. To find this value, we substitute $x$ for $\E{R_i\mid x}$ in the above equation and obtain
\begin{equation}
\label{eqEquilibriumMean}
    x=(c+\lambda-c\lambda)\cdot x+(1-\lambda)(1-c)\cdot \mu \Leftrightarrow x=\frac{(1-\lambda)(1-c)}{(1-\lambda)(1-c)}\cdot \mu=\mu .
\end{equation}
This equation is saying that, for this model, there is a single equilibrium exactly at the population mean $\mu$, independently of the values of $c$ and $\lambda $ (\cref{fig:avg_med}A). Thus, we expect the social influence to have no long-term impact on the wisdom of the crowds: the average estimate with social influence should converge to the same value that it would without social influence. This is illustrated numerically in \cref{fig:trajectories} (top panels) and formalized in the following theorem. Its proof follows from a law of large numbers for dependent variables \cite{blum1980strong} and is given in the Appendix.

\begin{theorem}
\label{theoremMean}
    In the model described by \cref{eqModel2} with the signal presented being the average of previous responses, $\overline{R}_n$ converges to $\mu $ as $n\to\infty$ with probability $1$.
\end{theorem}

Kontalexi et al. \cite{kontalexi2025social} investigate the impact of social influence in sequential rating systems and also discuss conditions with a relaxed independence assumption, under which the equilibrium is not necessarily at the population mean $\mu$, including cases where the system supports multiple equilibria.

\subsubsection{Geometric mean}
\label{sectionGeometricMean}

A similar argument to the one developed above holds in the case that the signal $x$ presented is the geometric mean, under certain behavioral assumptions. Specifically, if we assume that the weighting of the private and social signal is done by geometric averaging, that is, non-copiers report $x^{\lambda }\cdot r_i^{1-\lambda}$, then we obtain an analogous result as for the arithmetic mean by considering $\log R_i$, for which we have:
\begin{equation}
\label{eqModelgeometric}
    \log R_i = 
\begin{cases} 
\log x & \text{w.p.}\;c \\ \lambda \log x +(1-
\lambda)\log r_i & \text{w.p.}\;1-c.
\end{cases} 
\end{equation}
Because now $x$ is the geometric mean of $R_1,\ldots ,R_{i-1}$, we have that $\log x$ is the arithmetic mean of $\log R_1,\ldots ,\log R_{i-1}$. Therefore, \cref{eqModelgeometric} has the same form as \cref{eqModel2}, with $\log R_i$ in place of $R_i$. This means that \cref{theoremMean} applies, implying that $\overline{\log R_i}$ converges to $\E{\log r_i}$. That is, the empirical geometric mean, which can be written as $\exp{(\overline{\log R_i})}$, converges to $\exp{(\E{\log r_i})}$, i.e., the geometric mean of $r_i$.

The situation is slightly different if we assume that non-copiers report a weighted \textit{arithmetic} average of the signal (that is the empirical geometric mean) and their latent rating, that is $\lambda x+(1-\lambda) r_i$. In that case, the empirical geometric mean may converge to values that differ from the true geometric mean, but the possible equilibria are still isolated points (see \cref{appendixGeometricMean} in the Appendix).

\subsubsection{Discussion}

For the mean and the geometric mean, our framework predicts the gradual attenuation of any initial extreme estimates. Such a gradual decrease in the impact of early extreme estimates was observed in classic experiments in psychology and sociology \cite{zucker1977role,jacobs1961perpetuation}, that were following up on Sherif's famous autokinetic experiment \cite{sherif1935study}.  In these studies, extreme values were seeded in a sequential estimation experiment, in which people were asked to report how far a visual stimulus moved in space and had access to the estimate(s) of the individual(s) before them. Although the individuals in these studies were substantially influenced by the initial estimates, the reported value converged to the average of the original distribution. 

Theorem \ref{theoremMean} also has parallels in the economic theory of social learning in sequential choice settings with continuous action spaces. Work on that strand shows that when individuals behave rationally, and can express their beliefs through a sufficiently rich set of actions, the system converges to the correct response \cite{lee1993convergence}, even though the convergence rate can be slow when agents observe only a noisy aggregate of others’ actions \cite{vives1993fast,larson2015inertia}.

Finally, social systems where people are exposed to or respond to the mean can be also juxtaposed to a special case of the French-Degroot model of opinion dynamics \cite{degroot1974reaching,french1956formal} where people assign the same weight to all other individuals when they express/update their opinion. This connects our Theorem \ref{theoremMean} to a broader literature exploring the conditions under which DeGroot-style aggregation eventually leads to consensus \cite{hegselmann2005opinion,friedkin1990social} and preserve the wisdom of the crowd \cite{golub2010naive,demarzo2003persuasion}. Our result can be read as a convergence-to-truth guarantee for the simplest case of uniform weighting across a path-like graph, where nodes are connected only with nodes behind them in the path, and where the beliefs of the population are unbiased (i.e. the mean crowd estimate corresponds to the truth).

\subsection{Dynamics when presenting the Median}

\label{sec:median}

In the previous section, we saw that when the signal presented to the agent is the mean of previous responses, then this empirical mean converges over time to the population mean. The situation is different in the case of the median.

Suppose that agent $i$ observes the median of the responses of all previous agents, that is $x=M_{i-1}:=\text{Med}(R_1,\ldots ,R_{i-1})$. Because there is positive probability that an agent's response is equal to their signal ($c>0$), it is likely that multiple previous responses are exactly equal to this value $M_{i-1}$. When this is the case, even a different response given by a single or a few agents might not be enough to affect the value of the empirical median. This can have consequences for the convergence of the empirical median, as we show next.

We are interested in the possible limits of the empirical median. These are the values that, when reached by the empirical median, there is positive probability that it never moves again. We will state our results for a more general model than the one described by \cref{eqModel2}. Specifically, in the case that the agent does not copy the signal, we will allow their response to be an arbitrary continuous function (subject to certain restrictions) of their latent belief and signal, not necessarily a weighted average. That is, we consider the model
\begin{equation}
\label{eqModel3}
    R_i = 
\begin{cases} 
x & \text{w.p.}\;c \\ f(x,r_i) & \text{w.p.}\;1-c,
\end{cases}
\end{equation}
where $f$ is some arbitrary continuous function that is non-decreasing in $x$ and that takes values on the same side of $x$ as $r_i$ does, that is, $f(x,r_i)>x$ whenever $r_i>x$, $f(x,r_i)<x$ whenever $r_i<x$, and $f(x,x)=x$. It is immediate to see that \cref{eqModel2} is a special case of \cref{eqModel3} and satisfies the stated assumptions.

Our main results assert that, when the signal is the median of previous responses, the equilibria of the system can be found as those values $x$ for which, conditioned on the signal being $x$, the median of the distribution of $R_i$ is also equal to $x$. In other words, if we define the function of the conditional median $g(x):=\text{Med}[R_i\mid M_{i-1}=x]$,\footnote{The event $M_{i-1}=x$ is likely to have zero probability, so some care is needed with the interpretation of quantities like $\text{Med}[R_i\mid M_{i-1}=x]$. We assume that the agent's response $R_{i}$ admits a regular conditional distribution, i.e., there exists a probability kernel $q:[0,1]\times {\cal B}([0,1])\to [0,1]$ such that $\Pr{R_i\in B\mid X}=q(X,B)$ a.s., for any $B\in {\cal B}([0,1])$, where ${\cal B}([0,1])$ denotes the Borel $\sigma$-algebra on $[0,1]$. Then $\text{Med}[R_i\mid M_{i-1}=x]$ simply means the median of $q(x,\cdot )$. Other occurrences of conditioning on possibly null events throughout the text should be understood in a similar way.} then the possible limits are the fixed points of this function (points satisfying $g(x)=x$). This is exactly analogous to the case of using the mean as the signal, where the limit was the solution to $\E{R_i\mid x}=x$. However, in the case of the median, the solutions of $g(x)=x$ are not isolated points, but they form an interval, and the empirical median may converge anywhere inside this interval.

\begin{theorem}
\label{theoremMedian3}
\begin{enumerate}
    \item In the model of \cref{eqModel3}, with $x$ being the median of previous responses, let $g(x):=\text{Med}\, [R_i\mid M_{i-1}=x]$. We have
    \begin{equation}
        \begin{array}{cc}
             g(x)=x, & \text{if }\ x\in [L,U] \\
             g(x)>x, & \text{if }\ x<L \\
             g(x)<x, & \text{if }\ x>U.
        \end{array}
    \end{equation}
    where $L$ and $U$ are given as follows: If $c\geq 0.5$, then $L=0$ and $U=1$. If $c<0.5$, then they are the $1-\frac{1}{2(1-c)}$ and $\frac{1}{2(1-c)}$ percentiles of the distribution of $r$, respectively, that is, they satisfy
    \begin{equation}
    \label{eq:LU}
        \Pr{r>L}=\frac{1}{2(1-c)}=\Pr{r<U}.
    \end{equation}
    \item In the special case of \cref{eqModel2}, we even have $g(x)=\lambda x+(1-\lambda)L$ on $x<L$ and $g(x)=\lambda x+(1-\lambda)U$ on $x>U$.
\end{enumerate}
\end{theorem}

\begin{figure} [ht]
    \centering
    \includegraphics[width=0.65\linewidth]{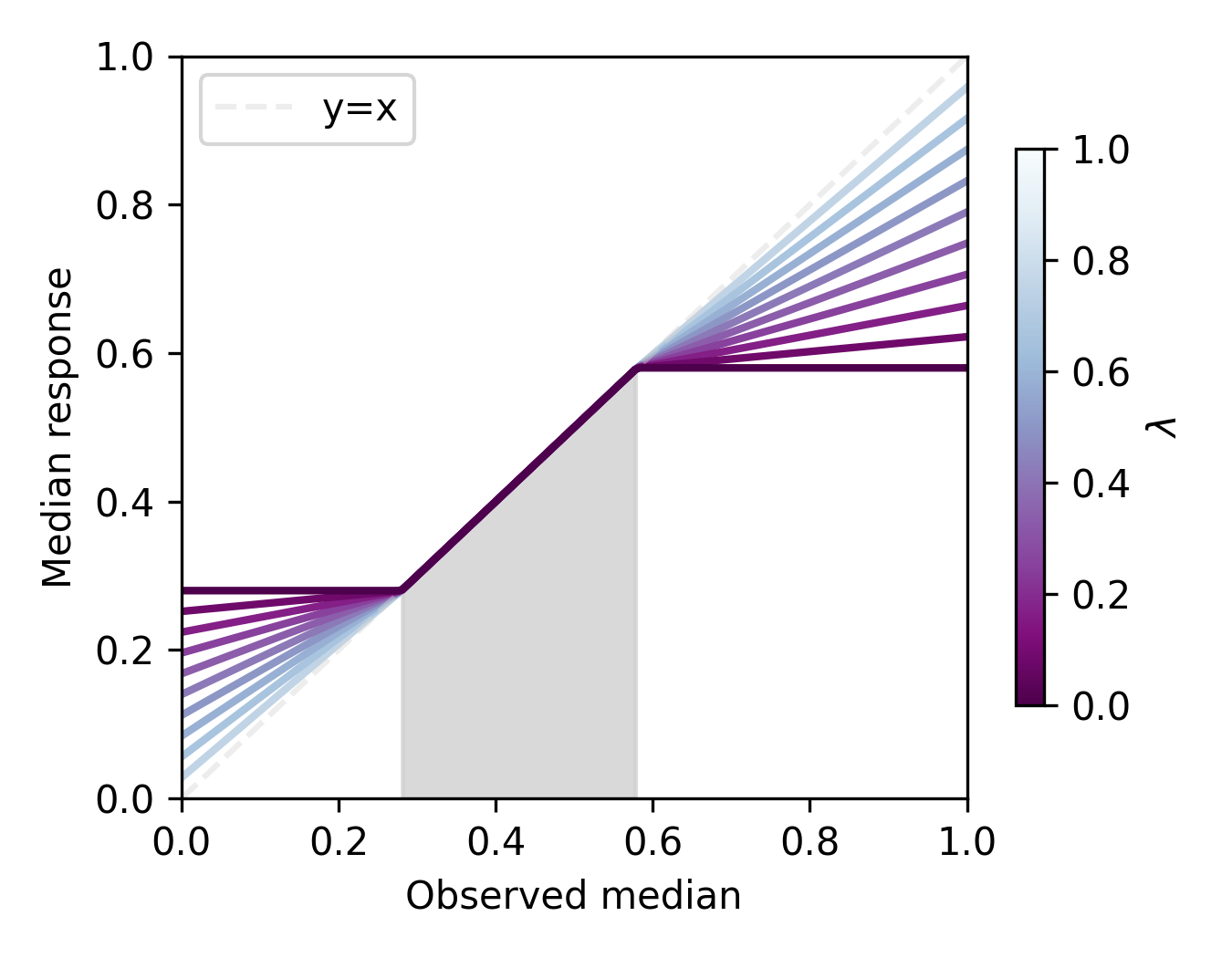}
    \caption{The social influence curves and possible equilibria for the model of \cref{eqModel2} with varying social influence parameter $\lambda$. Even though a higher influence parameter leads to a steeper social influence curve outside the equilibria region, it does not change the region of possible equilibria itself, which is determined merely by the proportion of people who copy the provided social information.}
    \label{fig:mixing}
\end{figure}

This result says that the points where the (median-) social influence curve $g(x)$ lies on the diagonal form an interval $[L,U]$ (\cref{fig:trajectories}, bottom left panel).\footnote{Observe that for $0<c<0.5$, we have $\frac{1}{2(1-c)}>\frac{1}{2}$, hence it follows that $L<U$. Therefore, $[L,U]$ is a proper interval for any $c>0$.} Importantly, the endpoints of this interval do not depend on the form of the `weighting' function $f(x,r_i)$, but only on the distribution of latent beliefs $r_i$ and the copying probability $c$ (\cref{fig:avg_med}B). If we restrict our attention to the case of linear weighting (\cref{eqModel2}), this implies that the equilibria do not depend on the value of $\lambda$. The second part of \cref{theoremMedian3} identifies the exact shape of the social influence curve for the case of linear weighting (\cref{eqModel2}), which turns out to be a piecewise linear function (see \cref{fig:mixing}).

\Cref{theoremMedian3} is a result about the (median-) social influence curve $g(x)$, which refers to an individual agent; it does not by itself say anything about the long-term behavior of the empirical median. The next result makes the connection between the social influence curve $g(x)$ and the long-term dynamics, asserting that the fixed points of $g(x)$ are the possible long-term equilibria of the empirical median.
\begin{theorem}
\label{theoremMedian4}
    Consider the model of \cref{eqModel3}, where $x$ is the median of previous responses. Then:
    \begin{itemize}
        \item The empirical median $M_n$ converges with probability $1$.
        \item Its limit $\hat x$ satisfies the equation $\text{Med}\, [R_i\mid M_{i-1}=\hat x]=\hat x$ with probability 1, that is, $\hat x\in [L,U]$.
        \item For any $x\in (L,U)$, we have
        \begin{equation}
            \Pr{M_n=x\text{ for all } n>N\mid M_N=x}>0.
        \end{equation}
    \end{itemize}
\end{theorem}

The first two bullet points assert that the empirical median converges to one of the fixed points of the social influence curve (identified by \cref{theoremMedian3}). The last bullet point says that once the empirical median visits one of these points (with the possible exception of the endpoints), there is positive probability of never moving again. This also implies that the median can converge \textit{anywhere} on the set of the fixed points with positive probability (\cref{fig:trajectories} bottom panels).

\subsubsection{Discussion}

In binary choice settings, theoretical work on social influence curves has been used to argue that sequential choice systems are path dependent and can sustain more than one equilibrium \cite{arthur1986strong,arthur1987path,pemantle2007survey}. More recent work retrieving actual social influence curves from experimental data has shown that most realistic influence curves can produce at most two equilibria \cite{keijzerpreference,yang2021dynamical}, and very often social influence is not strong enough to support path dependence \cite{van2019self,keijzerpreference}. Sequential estimation systems using the median to aggregate social information, by contrast, can sustain a large number of possible equilibria, in the region where the social influence curve coincides with the diagonal (and the size of which depends on the proportion of people copying the median). This qualitative pattern of collective behavior is different from what has been encountered before in theoretical and empirical work on social dynamics. 

Also, the reason leading to herding is different from what has been identified previously in the herding literature on sequential choice in continuous response settings in Economics. Eyster and Rabin \cite{eyster2010naive}, for example, point out that naïve agents who treat each predecessor’s action as independent information count early signals repeatedly, and can herd with confidence on incorrect beliefs. The failure we document requires no inferential error and is mediated by the aggregate. By Theorem \ref{theoremMedian3}, the set of possible limits depends only on the proportion of copiers.

\enlargethispage{5mm}

\begin{figure} [htb!]
    \centering
    \includegraphics[width=0.8\linewidth]{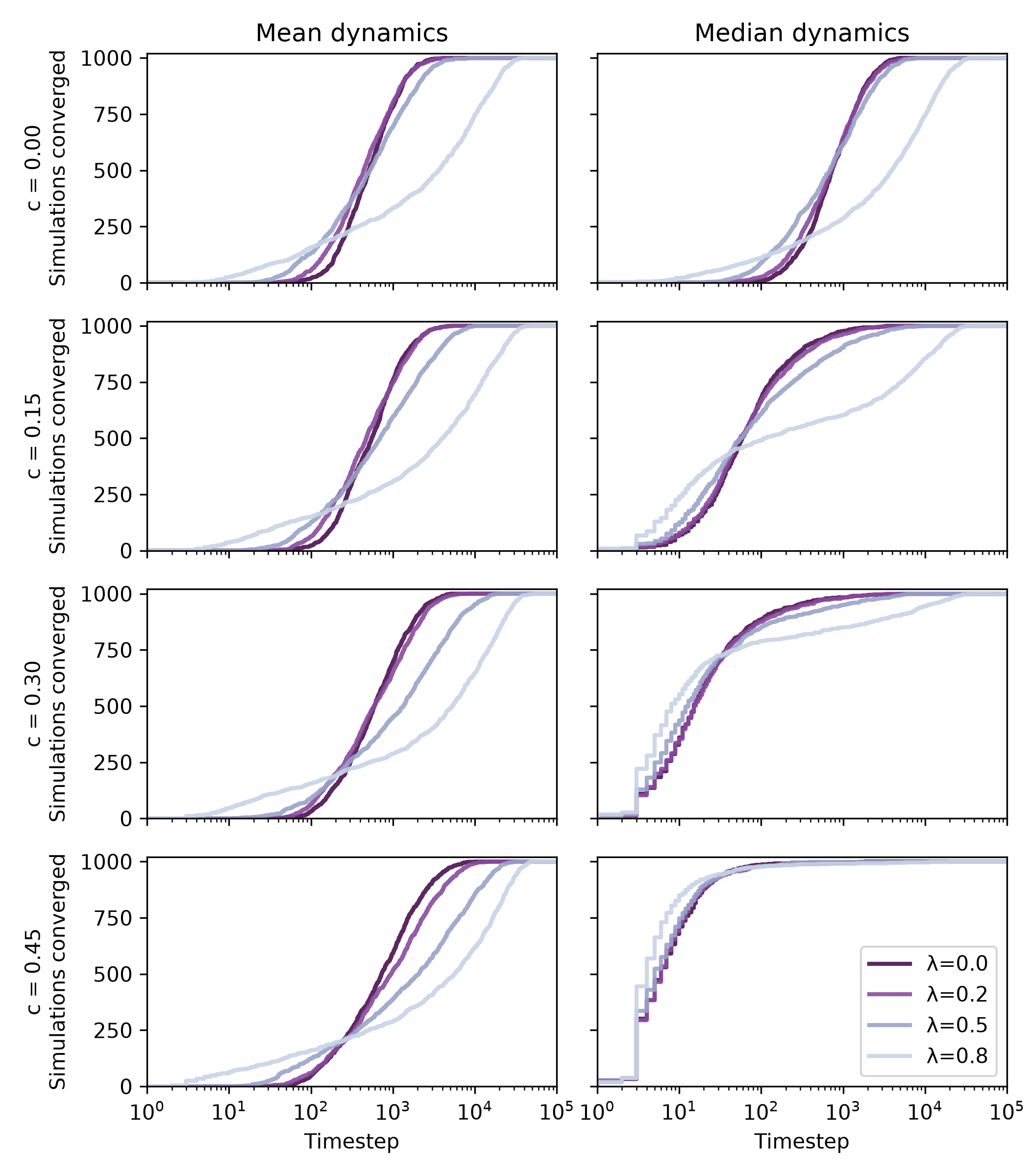}
    \caption{Cumulative distribution of first timestep after which the statistic stays within 0.01 of its terminal value throughout the simulation horizon. for different $(c, \lambda)$ parameter combinations. For each combination, we run $1000$ simulations with $100,000$ users, normally distributed around $0.5$ with $0.2$ standard deviation. The y-axis reports how many of the simulations have converged until timestep $t$. We consider that the system has converged if its aggregate signal stays within $0.01$ of its final value for the rest of the rounds. \textbf{Left}: Distributions under averaging. 
    \textbf{Right}: distributions under median influence. 
    It is important to observe that $c$ makes no critical change in the distributions under mean dynamics, other than subtly pushing the curves to the left as it grows. On the contrary under median dynamics, as $c$ grows, simulations converge significantly faster, even for sharper tolerance parameter $\epsilon$. For $c=0.45$, the median convergence time is either $7$ or $8$ users (depending on $\lambda$) and $95\%$ of the simulations have converged in less than 110 users for all choices of $\lambda$.}
    \label{fig:convergence}
\end{figure}

\subsection{Time to convergence}\label{sec:convergence}

In addition to the possible equilibrium values of the social system, we can  computationally study the number of individuals it takes the system to converge to one of these possible limits using Monte Carlo simulations. For illustration, we  will investigate this question by simulating the time needed for convergence for different values of the copying parameter $c$ and influence parameter $\lambda$, and sampling 100000 users with latent beliefs normally distributed around $0.5$ and with a standard deviation of $0.2$. We report the cumulative distributions of the number of timesteps required for convergence (see Figure \ref{fig:convergence}). For each parameter combination, we run 1000 simulations using either the mean or the median as a social signal. We are interested in the last individual after whom the median/mean enters and remains within a small margin (0.01 in absolute value) from its final value until the simulation finishes.  The reported results are robust to other variations of this setup, including for different distributions and standard deviations.

First note that the distribution of convergence times for the mean remains relatively unaffected by the proportion of people copying $c$ (see Figure \ref{fig:convergence} left). The time needed to converge tends to increase as the influence parameter $\lambda$ increases. By contrast, social systems relying on the median demonstrate very different behavior, as the time to convergence is substantially affected by copying. When the proportion of people copying is 0, the average convergence time is almost identical to a system where the mean is used (compare the top panels in Figure \ref{fig:convergence}). As the copying probability increases, convergence time decreases sharply, and most iterations of the simulation converge after a few dozens of contributors have responded. When 15\% of people copy, for example, more than half of the runs converge after less than 100 individuals have contributed responses and when 45\% of people copy, convergence often occurs even before a dozen of individuals have contributed (see bottom right panel in Figure \ref{fig:convergence}). Unlike for the mean, the median's convergence time is only marginally affected by $\lambda$, except for high values ($\lambda > 0.5$).



\section{Main hypotheses and empirical analysis}

Our theory suggests that the proportion of people copying the presented median moderates the region of possible equilibria sustained by the social system. A larger region of possible equilibria implies that the system may converge to any of many possible values, many of which will be far from the truth. In machine learning terminology, the social process will have a large variance, as different historical iterations of the social system will converge to different outcomes. Thus, our \textbf{first hypothesis} is that collective wisdom will deteriorate as the proportion of people copying the social signal increases. In addition to empirically testing this hypothesis, in section \ref{app:biasVariance} in the Appendix we make the aforementioned bias-variance argument precise and illustrate via simulation the evolution of the mean squared error for social systems using the mean or the median as a social signal. We thus demonstrate that the variance component of error for social systems using the median does not reduce to zero, as it does for the mean, or when people estimate the value of interest independently of one another.

\begin{table*}[htpb!]
\centering
\caption{The domains of questions used in the experiment ordered in increasing order of copying rates within the domain. We provide an example question for each domain, and report on the average number of people who participated in the control and social influence conditions of the experiment. All domains have 20 questions except the movie rating prediction that has 19.}
\label{tab:dataset}

\normalsize
\setlength{\tabcolsep}{4pt}
\renewcommand{\arraystretch}{1.2}

\begin{tabularx}{0.9\linewidth}{
    @{}
    c
    l
    @{\hspace{0.02\linewidth}}
    c
    @{\hspace{0.025\linewidth}}
    >{\raggedright\arraybackslash}X
    c
    c
    @{}
}
\toprule
\textbf{ID} & \textbf{Domain} & $c$ &
\textbf{Example task} & \textbf{\# Control} & \textbf{\# Social} \\
\midrule
1 & Oscar predictions & 0.17 &
What is the likelihood that Meryl Streep will win the Academy Award for Best Actress in a Leading Role? & 110 & 130 \\

2 & Amazon prices & 0.19 &
Estimate the price in USD as listed on Amazon for the following product. & 116 & 135 \\

3 & Calories & 0.20 &
How many calories does 100 g (3.5 oz) of spinach contain? & 112 & 136 \\

4 & Business predictions & 0.20 &
What is the likelihood that the Dakota Access Pipeline will begin transporting oil before 1 October 2017? & 115 & 145 \\

5 & Political predictions & 0.21 &
What is the likelihood that Donald Trump will travel to Russia in his first 100 days? & 114 & 142 \\

6 & Energy & 0.24 &
What is the average energy consumption of a typical clothes dryer in watts? & 106 & 139 \\

7 & Retweets & 0.26 &
How many times will the following message be retweeted? & 106 & 137 \\

8 & Map distances & 0.27 &
What is the distance in miles between Fargo, ND, and Milwaukee, WI? & 116 & 138 \\

9 & Country populations & 0.30 &
What is the population of Mexico? & 112 & 138 \\

10 & Country size ratio & 0.31 &
How many Portugals fit into the continental U.S.? & 104 & 137 \\

11 & GDP estimates & 0.31 &
What is the per-capita GDP of Italy in US dollars? & 113 & 132 \\

12 & Object weight & 0.31 &
What is the weight of this object (in pounds)? & 107 & 135 \\

13 & Celebrity age & 0.33 &
How old is Jennifer Lawrence? & 105 & 143 \\

14 & Car production year & 0.35 &
In what year was the car manufactured? & 114 & 138 \\

15 & Movie rating prediction & 0.38 &
What do you think the rating for this movie will be on Rotten Tomatoes? & 100 & 124 \\

16 & Construction years & 0.40 &
In what year was this building built? & 120 & 133 \\

17 & Painting year & 0.41 &
In what year was this painting created? & 109 & 135 \\

18 & Movie year & 0.43 &
In which year was this movie released? & 110 & 130 \\

19 & Book release year & 0.47 &
In which year was this book published? & 107 & 126 \\

20 & Historical events & 0.64 &
In what year did the Manhattan Project begin? & 121 & 130 \\
\bottomrule
\end{tabularx}
\end{table*}

Our model also generates predictions about the expected time to convergence (see Figure \ref{fig:convergence}). It predicts that when the median is used to aggregate information, the time required to converge should substantially decrease as a function of the proportion of individuals copying the historical median. Thus, our \textbf{second hypothesis} is that the time needed for convergence will decrease as a function of the proportion of people copying the social signal.  

Last, our results predict that dependence on the answers of the first few individuals will be higher in settings where a large number of individuals copy the historical median, for two reasons. First, note that a system where no individual copies is predicted to revert to the population median, as is the case for the mean. As the proportion of people copying increases, the size of the convergence region also increases, and for c larger than 0.5, any response is a possible equilibrium. In addition, we have seen that the convergence time decreases with increasing $c$, which implies that the initial responses will have a higher impact in these systems (at the extreme case where $c=1$ the first response directly becomes the collective outcome). Thus, our \textbf{third hypothesis} is that collective wisdom will be more sensitive to initial conditions in settings where the proportion of people copying is high.

\begin{figure*} [t!]
    \centering
    \includegraphics[width=.5\linewidth]{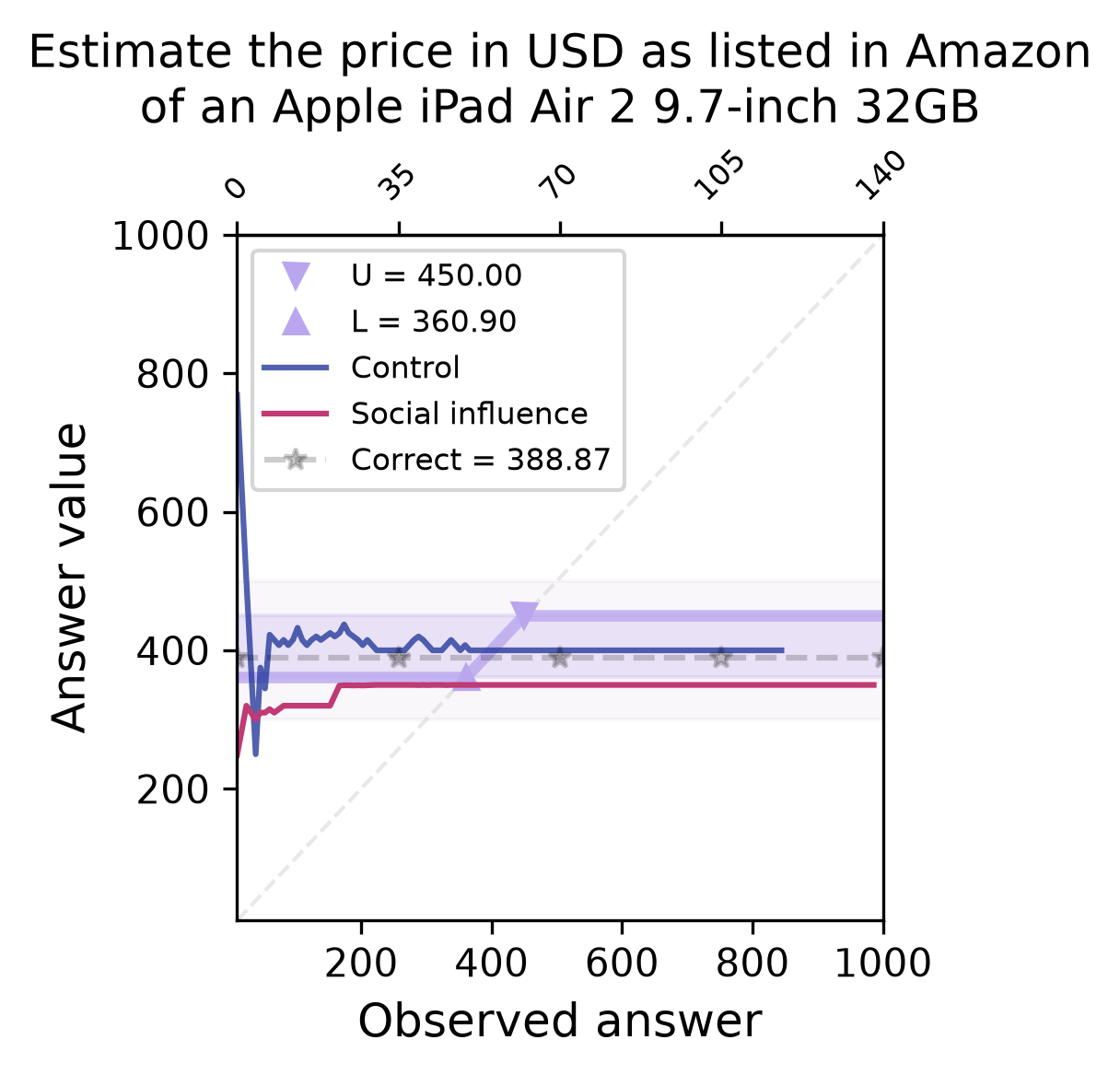}
    \caption{An example of the evolution of the median in a typical experimental task. The purple line corresponds to the social influence curve of the simple model using the average $c$ of its corresponding domain and the gray band around it is a 95\% confidence interval. The pink line corresponds to the empirical median in the social influence condition, and it quickly converges to a value within the predicted equilibrium interval. The blue line corresponds to the empirical median in the control condition. The lines are of different length due to the different numbers of participants in the control and the social influence conditions. Labels on the top axis indicate the timesteps associated with each point along the trajectory.} 
    \label{fig:task_sic}
\end{figure*}

To test these hypotheses, we reanalyze data from a large-scale experiment on the wisdom of crowds with and without social influence conducted by Simoiu et al \cite{simoiu2019studying}. Their contribution is the most ambitious experimental study on the wisdom of the crowds in terms of scale --- the authors quizzed people on several hundreds of questions in various general knowledge domains, including cinema, history, economic measures, and many more (for a summary of the domains see Table \ref{tab:dataset}). The experiment included a \textit{control} condition in which people responded directly to the quiz questions without having access to any social information. These answers can be used to generate an approximate distribution of latent beliefs $r_i$. In addition, it included a condition in which people observed the historical median of all individuals that responded before them. Thus, the condition is consistent with the model discussed in Section \ref{sec:median} and can be used to test our theory. We will refer to this condition interchangeably as the \textit{historical median} or \textit{social influence} condition. Each condition included more than 100 participants (see Table \ref{tab:dataset} for exact numbers), which according to our analysis should be sufficient to observe convergence in most cases (also see Figure \ref{fig:convergence_time}). Every participant in the experiment was paid a flat \$0.4 for each completed domain plus a performance reward that scaled from 0 to \$0.2 depending on the percentage of control participants she outperformed. Each question had a timer of 30 seconds. An example task from the study is illustrated in Figure \ref{fig:task_sic}. In this figure, we illustrate the evolution of the median in the control condition (no social information; blue line), the evolution of the empirical median in the social influence condition (pink line), and the theoretically predicted region where the latter may converge (purple shaded area) according to our model. In Figures \ref{fig:intervals}, \ref{fig:intervals_calories} in the Appendix, we show that the theory predicts the converged responses of the social system quite well, and we provide a peek at the trajectories for all the 20 questions in one of the domains (calorie estimation).


The authors of the original study found that the outcome in terms of collective wisdom depends on the accuracy of the responses of the first few participants, showing in this way that the system is path-dependent. We reproduce their analysis in section \ref{sec:replication} of the Appendix. Here we study how the outcome depends on the proportion of people who copy the social signal. Because this parameter can be directly inferred from the observed responses \footnote{A participant's latent belief may happen to be equal to the historical median, in which case we cannot directly infer whether they are just copying the historical median or reporting their latent belief. In our analysis, we assume that whenever a participant reports an answer equal to the median, it is because they are copying it. In section \ref{sec:sensitivity_c} we drop this assumption and test our main hypothesis using two additional approaches that account for a possible overestimation of $c$, and show that the result is robust.}, it allows us to test the hypotheses derived from our theoretical framework.


\subsection{Methods}
We measure crowd performance using the \textit{percentile score}, defined as the proportion of participants in the control condition whose answers are less accurate than the crowd's response. This rank-based measure is widely used in the wisdom-of-crowds literature and allows us to compare performance across tasks with different answer scales and levels of variability.
In the supplementary material, we also present our main results for alternative metrics that measure normalized absolute distance from the truth (see Appendix~\ref{sec:sensitivity_additional_metrics}). In addition, we simulate the evolution of the mean squared error of the social system drawing data from the control condition of the Simoiu et al. experiment, as this metric allows us to decompose the error to bias and variance components (see sections~\ref{sec:biasVariance-discussion} and \ref{app:biasVariance}).

To test our three main hypotheses we estimate \(c\) as the proportion of participants in the social influence condition whose reported answer exactly matches the signal they received \footnote{The first three participants receive no signal and are excluded from the denominator. The copying rate is therefore the number of exact matches divided by the total number of participants minus three.} and relate it to the percentile score and/or convergence time in different tasks/domains. We focus on the performance difference between the social influence and control conditions, computed within each task. As participants were randomly assigned to conditions, the difference estimates the causal effect of social influence on each task. It controls for task characteristics such as difficulty that affect both conditions equally. 


Our primary unit of analysis is the domain. We aggregate the 399 experimental tasks into 20 domains and fit the domain-level regression
\[
y_i = \alpha + \beta x_i + \varepsilon_i,
\]
where \(y_i\) is the domain-average outcome and \(x_i\) is the domain-average predictor.
We estimate the coefficients by weighted least squares (WLS),

\begin{equation}
\label{eq:WLS}
(\hat{\alpha},\hat{\beta})
=
\arg\min_{\alpha,\beta}
\sum_{i=1}^{D} w_i
\left(y_i-\alpha-\beta x_i\right)^2,
\end{equation}
where \(D\) is the number of domains included in the regression and \(w_i\) is the number of retained tasks in domain \(i\). In the full sample, 19 domains contain 20 tasks each, and the movie rating prediction domain contains 19. We test \(H_0\colon \beta=0\) using a two-sided \(t\)-test with conventional WLS standard errors and \(D-2\) degrees of freedom. 
Domain-level aggregation improves the precision of copying estimates by pooling information across related tasks. We illustrate that for the Calorie domain in Figure~\ref{fig:intervals_calories} in Section~\ref{sec:theory_predictions}, but similar results hold for all domains. Aggregation also reflects the experimental design, since tasks within a domain are completed by the same participants, generally under the same ordering.
The estimated copying rate varied substantially across domains, ranging from roughly 15\% when predicting whether an actor, director or movie will receive an Oscar to more than 50\% when estimating the dates of historical events. Thus, the experiment has substantial variation, allowing us to evaluate the main hypotheses derived by our theory. As a robustness check, we also estimate the relationship between copying and the percentile-score difference at the individual-task level (Appendix~\ref{sec:sensitivity_task}).


\begin{figure} [tb!]
    \centering
    \includegraphics[width=\linewidth]{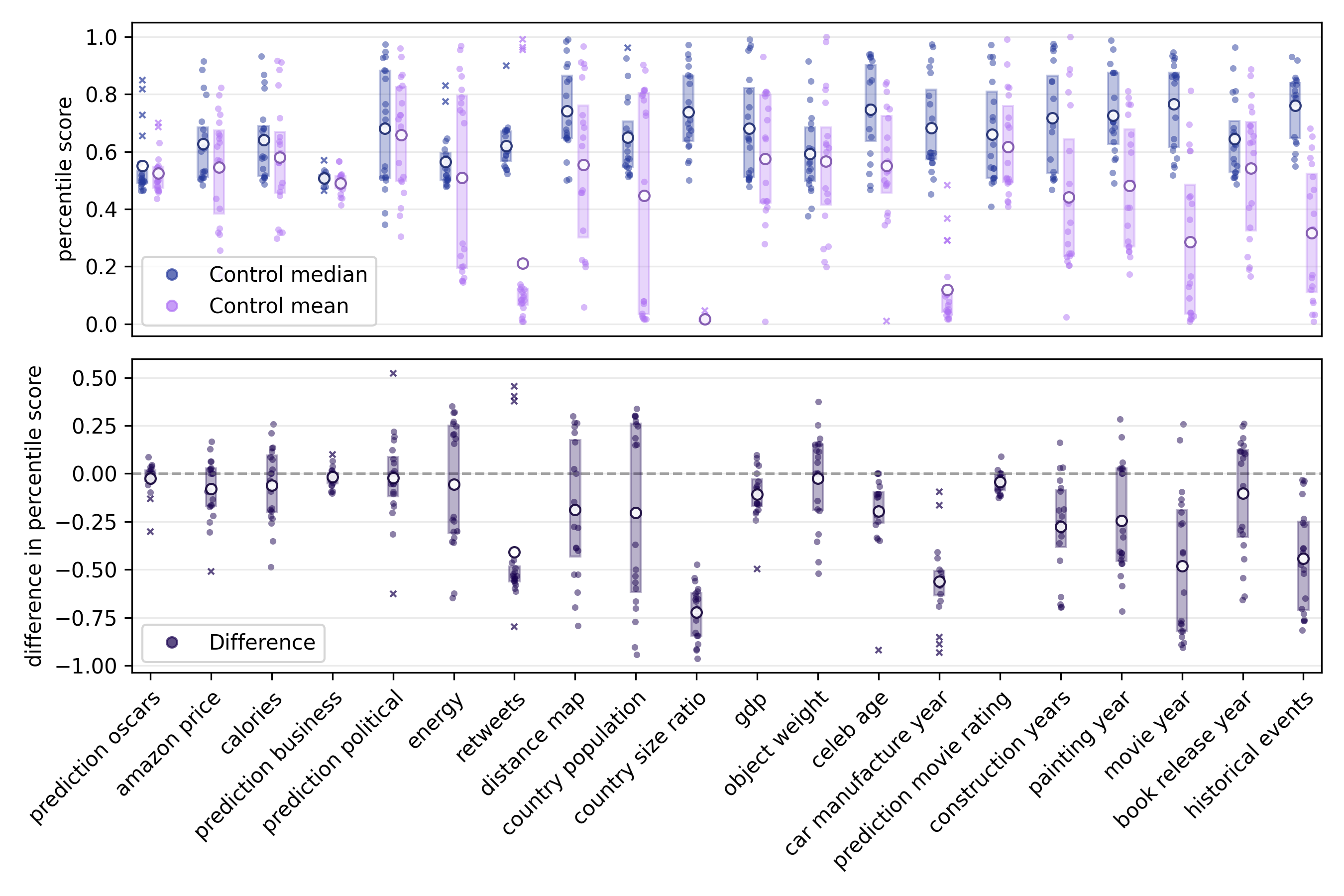}
    \caption{The performance (differences) of the mean and median in terms of percentile score in the 20 domains of the control condition of the experiment (no social influence). Each dot represents a different question within a domain. The boxes span the interquartile range (25th–75th percentile) of the dots. The bottom panel shows the mean–median performance difference for each question/domain directly; negative values indicate that the median performs better.}
    \label{fig:control_mean_median}
\end{figure}

\subsection{Median, mean and the wisdom of the crowd without social influence}

We begin by studying the WoC performance of the mean and median in the absence of social influence. Previous work suggests that the mean is the best performing metric for the wisdom of crowds for bell-shaped  distributions \cite{genre2013combining}, while the median is more robust and has an advantage in settings with skewed distributions \cite{lorenz2011social,mannes2014wisdom,becker2017network}. The dataset we reanalyze here provides an ideal setting for reexamining previous findings about the performance of different aggregation metrics, as it contains 20 distinct settings with 399 tasks in total, and there is substantial variation in the structure of the response distributions.  In addition, in the case of the mean, and when the assumptions of our model hold, the performance of the mean in the control condition provides an upper bound for the performance we could expect in a sequential estimation setting (recall that the social system has a unique equilibrium, which coincides with the mean of the distribution of independent estimates). Therefore, the results are already quite informative regarding what to expect in future experiments where the mean is used to convey social influence. In what follows, we examine the collective wisdom in terms of its percentile score. 

We find that the median outperforms the mean in the large majority of tasks (strictly higher score in 268 out of 399 tasks, or 67.2\% and tied in 29 tasks, 74.4\% overall), and had a higher average score in all twenty question domains included in the experiment (see the mean percentile difference per domain in the bottom panel in Figure \ref{fig:control_mean_median}). In fact, the mean performs quite poorly overall, and performs worse than 50\% of the individuals for a majority of the tasks (223 out of 399 tasks in total). That is, we find that the mean is not particularly wise. That is potentially because the metric is susceptible to outlier responses that can be orders of magnitude larger than the correct response. This finding also implies that a social system where influence would be conveyed via the mean would likely perform rather poorly. Even though the system is predicted to revert to the mean response of the original distribution, this average response would be quite poor to start with.  

We also compare the median with the geometric mean, which has been proposed by several authors as a robust alternative to the mean \cite{jayles2017social,lorenz2011social,becker2017network,moussaid2013social}. We find that the median outperforms the geometric mean in 248 out of 399 tasks (62.2\%) and their difference is at least 50 percentile points in 62 of these tasks, and tied in 46 tasks (see Figure \ref{fig:control_median_vs_gmean}). Although the geometric mean performs better than the mean, the median performs better than both.

In the Appendix \ref{sec:appenix_diff_aggregators} we also assess the performance of the (geometric) mean and the median as a function of the skewness of the task distribution, irrespective of the domain to which a question belonged (see Figure \ref{fig:skewness_full}). We find that the divergence between the median and the (geometric) mean increases as a function of the skewness of the distribution, and their difference is larger than 50 percentile points in highly skewed distributions. Still, in contrast with previous work \cite{genre2013combining}, we find that the median performs better even for distributions that are not skewed.

\begin{figure} [tb!]
    \centering
    \includegraphics[width=0.7\linewidth]{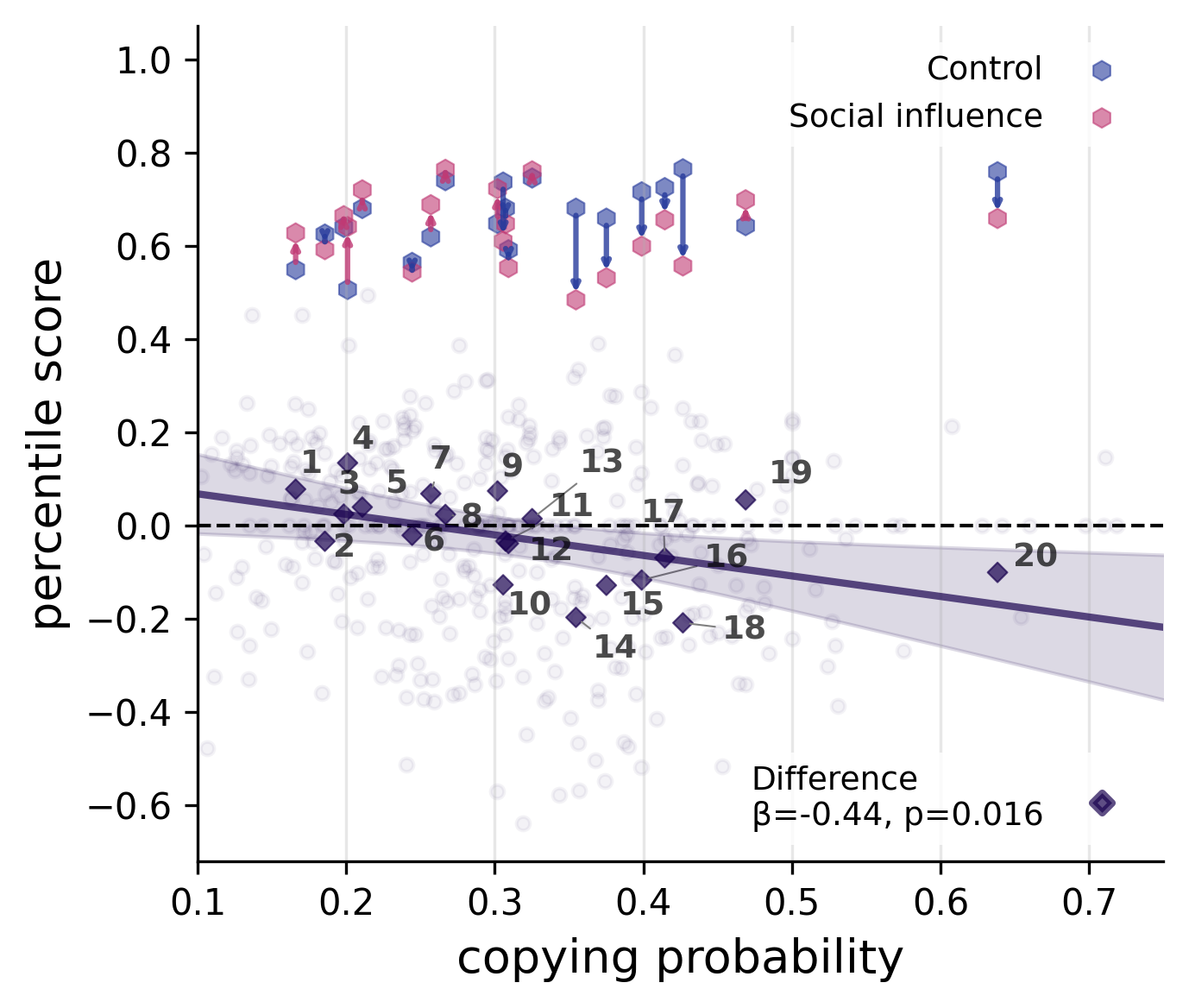}
    \caption{The median’s performance (percentile score) as a function of the fraction of participants who copy the median in a given domain. Each blue (pink) marker shows the domain-average performance in the Control (Social influence) condition, with its x-coordinate given by the domain’s average copying probability $c$. An arrow from the Control average score to the Social influence average score is colored depending on which condition achieves a better score (blue arrow means that the Control condition achieves a higher score and vice versa). The dark purple markers show the difference in scores, Social influence average minus Control average. 
    In the social influence condition, the median tends to perform worse when compared to the control condition in domains where copying is more prevalent. 
    WLS on the social influence–control performance difference yields a slope of $-0.44$ ($p \simeq 0.016)$. Domains are numbered in order of increasing average $c$.}
    \label{fig:WOC_error}
\end{figure}

\subsection{The impact of social influence as a function of copying probability}
\label{sec:main_result}

Our theory predicts that in sequential estimation settings where the median is used to summarize previous responses, an increase in the proportion of people copying the displayed median should lead to a relative decrease of collective wisdom. To test this hypothesis, we first measure the quality of the aggregate estimates in the question domains considered the Simoiu et al. experiment \cite{simoiu2019studying}, as a function of the average proportion ($c$) of people copying in each domain.


Social influence slightly improved collective wisdom compared to the control condition in 9 out of the 20 domains and deteriorated collective wisdom in the remaining 11 (observe the dots above the horizontal line in Figure \ref{fig:WOC_error}). For the large majority of settings where aggregated collective wisdom improved, only a modest percentage of individuals copied the historical median. By contrast, in almost all settings where aggregated collective wisdom deteriorated, a higher percentage of individuals copied the historical median. In Figure \ref{fig:replication} in the supplement, we also provide an additional test of our first hypothesis, showing that relative performance does not deteriorate when we aggregate results from the 10 domains with the lowest copying probabilities, but it does deteriorate considerably when we aggregate the 10 domains with the highest copying probabilities. 


We further illustrate that the performance of the crowd under social influence was moderated by the percentage of people copying by running Weighted Least Squares (WLS) linear regression with $c$ as a predictor. This analysis reveals that, in the social influence condition, collective wisdom deteriorates as the proportion $c$ of people copying the signal increases. This leads to a decrease in performance relative to the control experiment. Overall, the model explains 28.2\% of performance variation in this setting, and $c$ is a statistically significant predictor ($p \simeq 0.016)$. The value of $c$ also has a strong negative correlation of -0.53
with the difference in performance between the social influence and control conditions, meaning that for higher values of $c$, social influence is more detrimental.

We further assess the robustness of our main result along two dimensions. First, we perform leave-one-domain-out analyses, re-estimating each specification after sequentially excluding each of the 20 domains (see Appendix \ref{sec:sensitivity_leave1out}). Second, we repeat the analysis using more fine-grained estimates of the copying parameter $c$ (see Appendix \ref{sec:sensitivity_c}). 
The estimated effects persist under these alternative constructions, suggesting that the results are not driven by any single domain or by a possible inflation in the estimation of the copying parameter.

\subsection{Testing predictions for convergence time}

\begin{figure} [tb!]
    \centering
    \includegraphics[width=0.8\linewidth]{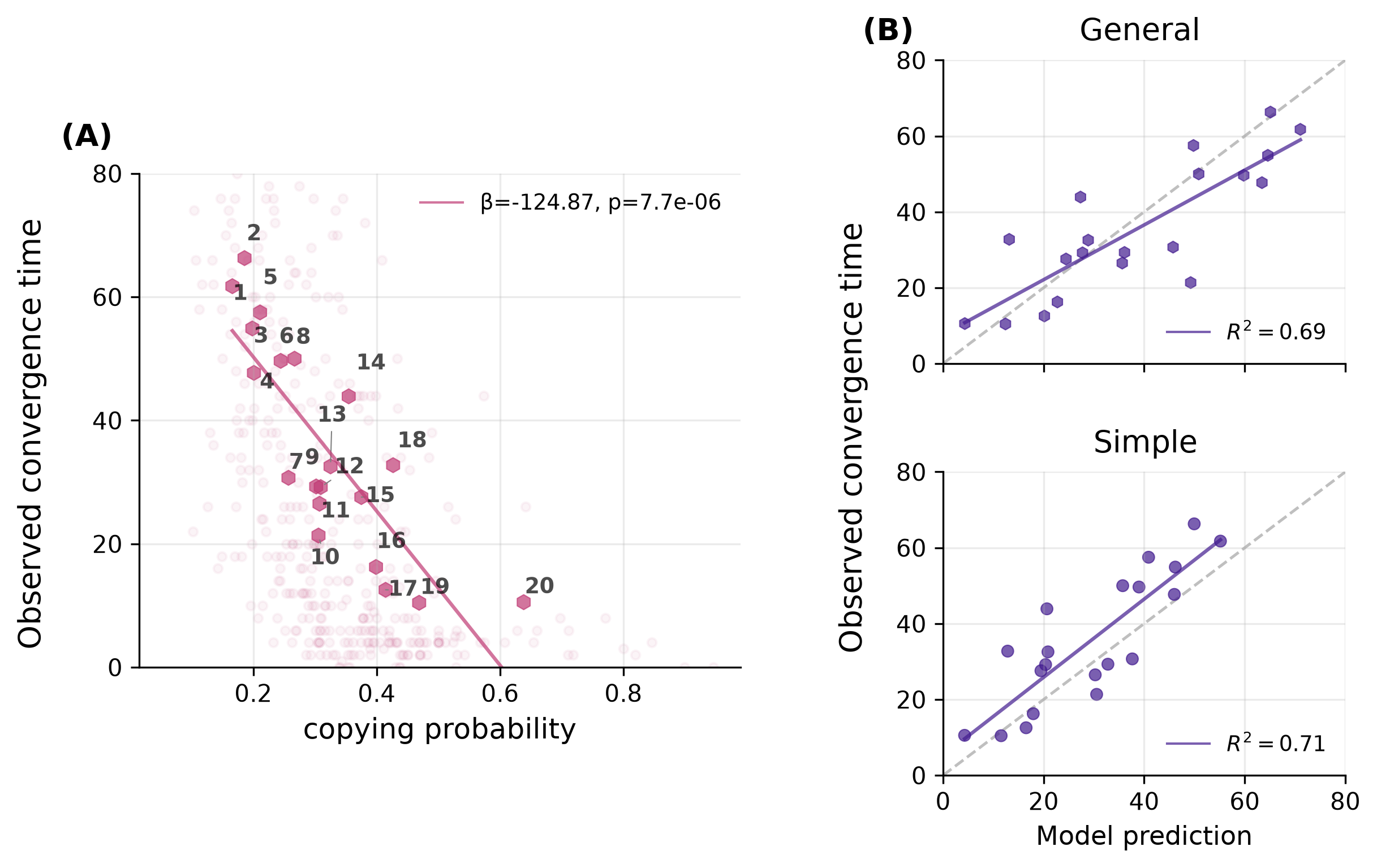}
    \caption{Observed and model-predicted convergence times across experimental domains. Convergence time is defined as the last timestep at which the running median changes, $T=\max\{t:M_t\neq M_{t-1}\}$. Panels show domain-level mean convergence times in the experiment as a function of the estimated copying probability (left) and comparison of observed mean convergence times with predictions from the generalized model with either both copying probability $c$ and parameter $\lambda$ fitted to the data (top right) or only the copying probability $c$  fitted and $\lambda=0$ (bottom right). Simulations use the empirical response distributions from the Control condition. 
    Domains are numbered in order of increasing mean copying probability $c$.}
    \label{fig:convergence_time}
\end{figure}

We also tested the model's predictions regarding time to convergence. To do so, we used the distributions from the control experiments, inferred the copying parameter $c$ from the historical median condition and fitted the $\lambda$ parameter to responses in each of the domains (see section \ref{sec:fitting_lambda}, in the Appendix for the details of the fitting procedure). 
We performed $500$ Monte-Carlo simulations of both the general model (i.e., the model that allows for both $c$ and $\lambda$) and the simple model (setting $\lambda=0$), using $125$ users sampled uniformly with replacement from the control distribution of each task. Number of agents was chosen so that it matches the average number of participants in the conditions of the original experiment.
We present our findings regarding the time needed for the empirical median to converge, defined as the last timestep $t$ for which the median $M_t$ of previous responses differed from its previous value $M_{t-1}$, in Fig. \ref{fig:convergence_time}. 

In the left panel of Figure \ref{fig:convergence_time} we report the average realized time required for convergence in each of the domains of the experiment. In line with the theoretical predictions derived in Section \ref{sec:convergence}, the time to convergence drops substantially from an average of 61 responses in settings where less than 20\% of individuals copied the historical medians to less than 20 timesteps in settings where the percentage of people copying was close to (or larger than) 50\%. 
In the right panel of Figure \ref{fig:convergence_time}, we present the model predictions when we used the generalized model with fitted parameters $c$ and $\lambda$ (top), and  the baseline model that relied only on the parameter $c$ (bottom). WLS on both models reveals that the predictions are remarkably calibrated, as the simple model's coefficient of determination is $0.71$ and can explain 71\% of the observed variance in the data. Interestingly, a model using both the estimated c parameter and the estimated $\lambda$ can explain 69\% of the observed variance, a bit less than the simpler model. This result is line with our theory, that suggests that the proportion of people copying is the main driver of convergence behavior. 

\begin{figure} [tb!]
    \centering
    \includegraphics[width=1\linewidth]{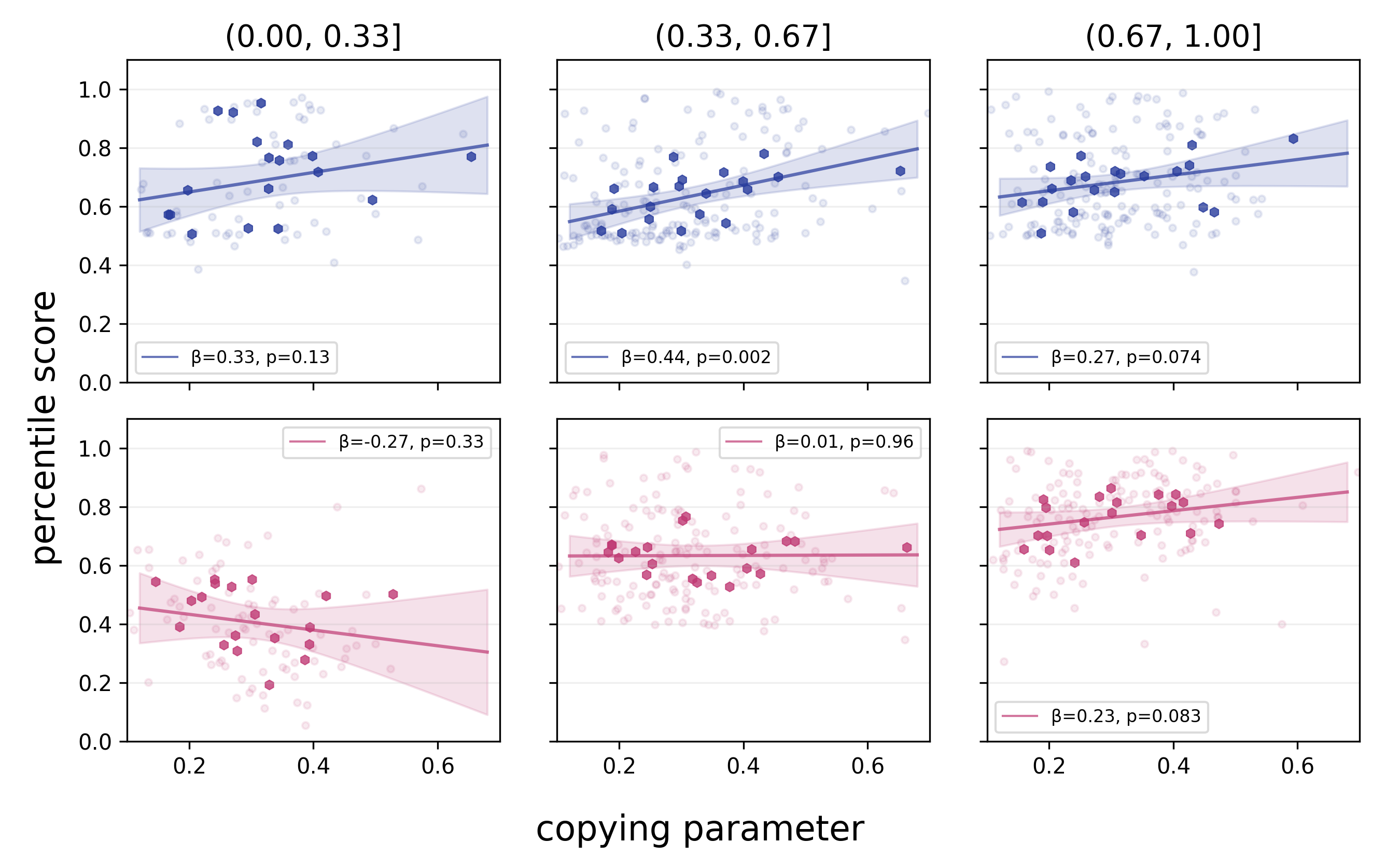}
    \caption{The median's performance in terms of percentile score in the control (top) and social influence (bottom) condition. Tasks (dots) are grouped into three bins depending on the percentile score of the median of the first 3 users (the "seed") in each condition. Bold markers show the domain-level average performance within each bin. In the control condition, performance is largely insensitive to the seed, with values spanning a similar range across the three top panels. In contrast, under social influence, performance improves systematically with higher initial accuracy (as reflected by the domain-level markers and regression lines). Notably, for tasks with low initial accuracy, performance under social influence deteriorates as $c$ increases (bottom-left panel). Regression slopes are computed using WLS with weights adjusted according to the number of tasks retained in each domain per bin.}
    \label{fig:WOC_accurate_starts}
\end{figure}

\subsection{Path dependence on initial answers}

In the beginning of the experiment, the social response was seeded with independent responses from three individuals. Thus, the different initial conditions created sufficient variability that can be used to estimate whether the outcomes were path-dependent. This was already done in the original study of \cite{simoiu2019studying}. Here we ask whether the degree of dependence on those initial responses was modulated by the proportion of the individuals copying the social signal (see our third hypothesis). 

To do so, we categorize the tasks in terms of the percentile score of the median response of the first three participants. This was the first social signal received in the social influence experiment. We divided the performance scale into three equal ranges that corresponded to scores in the percentile intervals \((0,1/3]\), \((1/3,2/3]\), and \((2/3,1]\), respectively\footnote{In the control condition the bins contained 68, 168 and 163 tasks respectively; in the historical median condition they contained 82, 163 and 154 tasks.}. The association between the crowd performance and the copying parameter in each bin is illustrated in Figure \ref{fig:WOC_accurate_starts}.

First, notice that the control condition is virtually unaffected by the initial seed, as expected. The outcome is the same regardless of the quality of the first three responses, with performance increasing as a function of the parameter $c$ in all domains. By contrast, there is a clear connection between the quality of the initial seed and the collective outcome in the historical median condition. This is true both in terms of score ranges and in terms of performance as a function of $c$. Performance was substantially worse when the initial seed was poor, and the relative performance achieved decreases as the parameter $c$ increases (see the left-most panel of the second row; the performance achieved is worse across the board, but more so when $c$ is high). In the middle performance tier, the results deteriorate only relative to the control condition and are unaffected by social influence in the highest performance tier. The results are supported by a statistical comparison of the curves for the control and the social influence conditions for initial seeds of different quality (see Appendix~\ref{sec:sensitivity_init_accuracy} for the methodological details). The slopes of the social influence and the control conditions are shown to be statistically distinguishable when the initial seeds are poor or mediocre (one-sided $p = 0.041$, $p =0.012$; two-sided $p = 0.083$ and $p = 0.024$ respectively), but statistically indistinguishable when the initial seeds are good (one-sided $p = 0.419$; two-sided $p = 0.838$).





\section{General discussion}

We developed a mathematical framework for studying the effects of social influence in sequential estimation settings with alternative aggregation metrics used as social signal. We found that there is a qualitative difference in the behavior of the social system when the signal is the mean (or geometric mean) vs. the median of previous responses. While social influence may deteriorate performance for the mean or geometric mean in the short-term, in the long-run the collective estimate converges deterministically to a unique value which, under simple behavioral assumptions, is the mean of the independent beliefs in the population. In contrast, when the median is used as the social signal, the system is path-dependent and may converge to any of a continuum of possible equilibria, the size of which depends on the proportion of people copying. The reason lies in the median’s defining property: it responds to how many responses lie on each side of it, not to how far they lie. With independent judgments, this property protects it from outliers \cite{huber2011robust} and removes any incentive to exaggerate one’s report \cite{moulin1980strategy}; under social influence, it allows copied responses to accumulate at the displayed value producing lock-in. As a result, even though the median is often a better aggregate of independent judgments, it is much more sensitive to the effects of social influence.

\enlargethispage{10mm}

We then used a large scale experimental dataset by Simoiu et al. \cite{simoiu2019studying} to evaluate the performance of the different aggregation metrics and test the predictions of our framework. In the independent estimation setting (no social influence), the median is the most accurate aggregator available, in terms of percentile score, outperforming the mean in 297 and the geometric mean in 265 of the 399 tasks, and unlike either, it is largely unaffected by skew in the response distribution. In other words, Francis Galton was right to favor the median. In the social influence setting, we tested three novel theoretical hypotheses about social systems using the median. First, the performance of median-based systems should deteriorate as the proportion of people copying the social signal increases. Second, the time required for the median to converge should decrease as the number of people copying the signal increases. Last, the negative impact of inaccurate initial responses on collective performance should become larger as the proportion of people who copy the signal increases. Our empirical analyses corroborated these predictions. Relative collective accuracy declines as copying becomes more prevalent, convergence accelerates sharply from roughly 60 responses in low-copying domains to under 20 in domains where half the crowd copies, while the cost of a poor initial seed is more pronounced in settings where many people copy the median response. These results confirm that the property protecting the median when estimates are independent can also produce path-dependence and herding in settings with social influence when copying is prevalent. By contrast, the mean or geometric mean are predicted to revert back to the mean of the distribution of independent estimates, and the error introduced due to social influence is transient. 

\subsection{A bias-variance decomposition perspective on collective wisdom}
\label{sec:biasVariance-discussion}

The bias–variance decomposition \cite{geman1992neural} offers a useful vocabulary for comparing aggregation metrics in sequential estimation. Consider first the variance component and how much the collective answer would differ if the same process were rerun. Without social influence, outcome variance vanishes as the size of the crowd grows for all three metrics (median, mean, geometric mean), by the central limit theorem. This continues to be true for the mean or geometric mean when there is social influence and the corresponding metric (mean or geometric mean) is used as social signal: Theorem \ref{theoremMean} pins the system to a single limit (see also \cref{sectionGeometricMean}), and the spread across realizations dissipates (blue lines, upper right panel of Figure \ref{fig:trajectories}). The situation is different for the median. Theorems \ref{theoremMedian3} and \ref{theoremMedian4} establish that the support of its limit (i.e., the set of possible limits) is spread over an interval whose width is set by the copying rate, so the process remains path-dependent no matter how many responses accumulate \cite{hofman2017prediction,martin2016exploring,page2006path}, and the variance persists. In other words, different realizations of the process in multiple-world experiments with enough participants would yield the same outcome for the mean but different outcomes for the median \cite{salganik2006experimental,van2019self}.

In contrast to the variance, the bias component is smaller for the median. Earlier evidence \cite{lorenz2011social,moussaid2013social,almaatouq2022distribution} and our reanalysis show that the mean is sensitive to outlier responses and to systematic bias in the population, and while the geometric mean has been proposed as a more robust alternative \cite{jayles2017social,becker2017network}, it does not fully make up for these issues. The median is less prone to outliers and therefore can be less biased. As a result, using the mean as social signal leads to small variance in the long term and consistent estimates but away from the truth (high bias), while using the median leads to better estimates on average (lower bias) but with higher variance. Section \ref{app:biasVariance} develops this argument formally. We use our behavioral model and the same data to simulate the performance of different aggregation metrics in a sequential estimation setting (Figures \ref{fig:simulations_variance} and \ref{fig:simulations_mse}).

 Knyazev and Oosterhuis \cite{knyazev2022bandwagon} have proposed a related decomposition of estimator quality for binary online rating systems, where users observe the running average of previous ratings. They separate bias from consistency and efficiency and show that the sample mean remains unbiased. Yet, when social influence in the system is increasing (i.e. new information input in the system gradually vanishes, similar to $\lambda$ converging to 1 in our case), such systems can fail to converge altogether and that even when they do converge, the number of ratings required may be practically unattainable. The Knyazev and Oosterhuis \cite{knyazev2022bandwagon} efficiency point appears to have a direct counterpart in some of the domains in the Simoiu et al \cite{simoiu2019studying} data. Our simulations in Appendix~\ref{app:biasVariance} show that when a few outlier responses are present, the variance of the mean dissipates only very slowly, so that convergence to the population mean may take far longer than any realistic sequence of participants (see the \textit{Energy} and \textit{Book release year} domains in Fig.~\ref{fig:simulations_variance} and contrast that to other domains and Figure \ref{fig:convergence_time} in the main text). In our case, this is due to a combination of a few outliers in the sampling distribution, and the social influence diverting the process from quickly establishing the mean. 

 \subsection{Strategies for enhancing collective wisdom}

 The trade-off between the two sources of error can, in fact, be avoided. Designers of sequential estimation systems can identify participants who reproduced the displayed median and withhold their responses from the aggregate, reporting the median of the remainder. This approach is in the spirit of methods that improve crowd judgments by separating shared from private information and correcting for the overweighting of the former \cite{palley2019extracting}. Because copying is directly observable (i.e. a response identical to the value just shown), the correction requires no parameter estimation and no modeling of how strongly the remaining respondents weigh the signal. Its effect follows immediately from Theorem \ref{theoremMedian3}: with copied responses excluded, the equilibrium interval collapses to a single point at the median of the latent belief distribution. The corrected system therefore converges to the value the control condition would produce, and the only error remaining is the transient variance accumulated before convergence. Figures \ref{fig:simulations_mse} and \ref{fig:simulations_variance} confirm this in a simulation setup using the behavioral model with best fitting parameters for each domain of the Simoiu et al. experiment \cite{simoiu2019studying}: the corrected median 
 performs only marginally worse than the median in the control experiment. An information system designer who does not know whether copying is prevalent loses little by applying the correction and gains substantially in settings where copying is prevalent. The ease of implementation is a quality that sets this correction apart from other approaches that have been proposed before. In repeated interaction settings, for example, Madirolas and de Polavieja \cite{madirolas2015improving}, propose to extract the subgroup of people who resist social information and aggregate only their opinions. To do so, they use repeated estimates and fit a weighting model to each participant. Although parsimonious, their approach cannot be implemented in most online interfaces, as only one estimate is available.

The experiment by Simoiu et al. \cite{simoiu2019studying} had two additional conditions that we did not reanalyze in our paper. In one experimental condition, people were shown the responses of the three most confident individuals in the sequence and in the other the responses of only the previous three individuals. Both conditions outperformed the median in the control condition and substantially improved the collective outcomes. These two conditions also represent two general approaches for producing collective wisdom. The first suggests providing access to valuable social signals, such as people's confidence \cite{hertwig2012tapping}, displaying response distributions \cite{acemoglu2022learning} or performance records of different individuals \cite{mannes2014wisdom,atanasov2017distilling,almaatouq2020adaptive}. The second approach suggests structuring social interactions by intervening in the information flow. Surprisingly, introducing restrictions such as reducing the memory of a system \cite{mayer2024sequential,mayer2023expertise,sleator1985amortized} or curtailing the social reach of individuals \cite{lazer2007network,becker2017network,march1991exploration,navajas2018aggregated} can sometimes produce beneficial effects for the accumulation of collective wisdom, by reducing the reinforcing nature of social interactions. The correction we propose has a similar effect with interventions in this domain: by withholding the responses of people copying the current median, the correction removes the cause of social reinforcement and allows for new information to flow in the system.

\subsection{Extensions and limitations}

Our theory assumes that whether a person copies the social signal is independent of their own latent belief. This assumption implies convergence to the population average response under the mean. By contrast, social influence improved on the control median in 9 of the 20 domains (see Figure \ref{fig:control_median_vs_consensus}), especially in settings where the copying probability was low. Kontalexi et al. \cite{kontalexi2025social} study online rating systems using the mean as an aggregation metric and letting latent beliefs and susceptibility to influence covary. This would be the case, for example, if people whose beliefs are close to the truth were less inclined to copy than people whose beliefs are further from it. When such correlation exists, the system no longer needs to revert to the mean of the original distribution. Further, the size of the deviation from the mean of the original distribution scales with the strength of the covariance, potentially leading the crowd closer to the truth. An analogous effect may hold for the median, with the equilibrium region displaced and possibly resized relative to the independent case, though we leave the formal treatment to future work. Such a refined model would give a mechanism for social influence improving collective accuracy as selective copying may transmit the beliefs of the better-informed disproportionately, reducing bias, and potentially variance too. While the copying mechanism generating path dependence for the median-based systems would remain in place, the equilibrium region might be better centered around the truth with its size reduced.

So far we have focused on the most prevalent aggregation metrics. A similar approach using social influence curves could be used to analyze other aggregation metrics that are cognitively salient, such as the modal response, or metrics that have appeared in the literature in the wisdom of the crowd as possible robust aggregation metrics, such as trimmed and corrected means \cite{kao2018counteracting,armstrong2001combining,jose2014trimmed}. The tools and concepts that we developed in this contribution can be applied to analyze the dynamic properties of social systems governed by other metrics. Similarly, we have focused on systems that preserve all past responses and where the updating occurs sequentially. A more substantive extension concerns memory. The condition in Simoiu et al. that displayed only the median of the three last responses outperformed both the full-history condition and the control \cite{simoiu2019studying}. Our framework alludes to the mechanism producing this result: path dependence requires copied responses to accumulate until no single deviation can move the aggregate. Short rolling windows prevent the accumulation of identical responses that lock-in the median. Characterizing the properties and equilibria concepts for such systems and the window length at which path dependence disappears, is a natural and challenging next step.

\subsection{Conclusion}

 In systems that aggregate information today, such as rating interfaces, prediction platforms, and collaborative forecasting tools, judgments are often made in view of aggregate information. Here, we have shown that the statistic that is chosen to aggregate estimates is not only a summary of the data, but also becomes part of the data-generating process. Our theoretical framework studied the implications of this feedback loop for the mean and the median. Displaying the mean leads to a social system that converges back to the average of the initial response distribution, but is prone to the mean's fragility to outliers; displaying the median, by contrast, is robust to outliers, but can lead to herding due to people copying the median response. The hard choice between these two sources of error can be, in fact, avoided: copiers can be readily identified in the data and their responses can be removed from the aggregate. In sum, we have shown that collective wisdom in sequential estimation systems is a property of both the crowd and the metric used to aggregate and communicate information.

\section{Code availability}
Our full analysis code and scripts to reproduce the results are available 
\href{https://github.com/anonymousAuthor15/WoC_revisited.git}{here}.

\section*{Acknowledgments}
We thank Dimitris Fotakis, Riccardo di Francesco, Rainer Hegselmann, Jacob Lyngsie, Ville Satopää, Henrik Singmann, Peter Steiglechner, Jens Witkowski, the participants at the 13th Toulouse Economics and Biology Workshop workshop, the members of the NERDS group at ITU Copenhagen, the members of CoReLab at the National Technical University of Athens, and the members of the Department of Economics and the Strategic Organization Design group at the University of Southern Denmark for their insightful feedback. 

\newpage

\bibliographystyle{plain}
\bibliography{socialinfluence}

@article{garbit2023random,
  title   = {Random walks with drift inside a pyramid: convergence rate for the survival probability},
  author  = {Garbit, Rodolphe and Raschel, Kilian},
  journal = {ALEA, Latin American Journal of Probability and Mathematical Statistics},
  volume  = {20},
  pages   = {973--988},
  year    = {2023},
  doi     = {10.30757/ALEA.v20-35}
}

@article{palley2019extracting,
  title={Extracting the wisdom of crowds when information is shared},
  author={Palley, Asa B and Soll, Jack B},
  journal={Management Science},
  volume={65},
  number={5},
  pages={2291--2309},
  year={2019},
  publisher={INFORMS}
}

@article{article,
author = {Kohavi, Ron and Wolpert, David},
year = {1997},
month = {09},
pages = {},
title = {Bias Plus Variance Decomposition for Zero-One Loss Functions}
}

@article{madirolas2015improving,
  title={Improving collective estimations using resistance to social influence},
  author={Madirolas, Gabriel and de Polavieja, Gonzalo G},
  journal={PLoS computational biology},
  volume={11},
  number={11},
  pages={e1004594},
  year={2015},
  publisher={Public Library of Science San Francisco, CA USA}
}

@article{soll2009strategies,
  title={Strategies for revising judgment: How (and how well) people use others’ opinions.},
  author={Soll, Jack B and Larrick, Richard P},
  journal={Journal of experimental psychology: Learning, memory, and cognition},
  volume={35},
  number={3},
  pages={780},
  year={2009},
  publisher={American Psychological Association}
}

@incollection{armstrong2001combining,
  title={Combining forecasts},
  author={Armstrong, J Scott},
  booktitle={Principles of forecasting: A handbook for researchers and practitioners},
  pages={417--439},
  year={2001},
  publisher={Springer}
}

@article{yang2021dynamical,
  title={Dynamical system model predicts when social learners impair collective performance},
  author={Yang, Vicky Chuqiao and Galesic, Mirta and McGuinness, Harvey and Harutyunyan, Ani},
  journal={Proceedings of the National Academy of Sciences},
  volume={118},
  number={35},
  pages={e2106292118},
  year={2021},
  publisher={National Academy of Sciences}
}

@article{keijzerpreference,
  title={From preference to dominance: The reinforcing and regressing effects of social influence},
  author={Keijzer, Marijn A and Gelastopoulos, Alexandros and Jochim, Alexander and Steiglechner, Peter and Steinbrinker, Leonie and Analytis, Pantelis P},
  journal={SocArXiv},
  year={2026},
  publisher={OSF},
  doi={10.31235/osf.io/9y8je}
}

@article{golub2010naive,
  author  = {Golub, Benjamin and Jackson, Matthew O.},
  title   = {Na\"ive Learning in Social Networks and the Wisdom of Crowds},
  journal = {American Economic Journal: Microeconomics},
  year    = {2010},
  volume  = {2},
  number  = {1},
  pages   = {112--149},
  doi     = {10.1257/mic.2.1.112}
}

@article{demarzo2003persuasion,
  author  = {DeMarzo, Peter M. and Vayanos, Dimitri and Zwiebel, Jeffrey},
  title   = {Persuasion Bias, Social Influence, and Unidimensional Opinions},
  journal = {The Quarterly Journal of Economics},
  year    = {2003},
  volume  = {118},
  number  = {3},
  pages   = {909--968},
  doi     = {10.1162/00335530360698469}
}

@article{french1956formal,
  title={A formal theory of social power.},
  author={French Jr, John RP},
  journal={Psychological review},
  volume={63},
  number={3},
  pages={181},
  year={1956},
  publisher={American Psychological Association}
}

@article{almaatouq2022distribution,
  title={The distribution of initial estimates moderates the effect of social influence on the wisdom of the crowd},
  author={Almaatouq, Abdullah and Rahimian, M Amin and Burton, Jason W and Alhajri, Abdulla},
  journal={Scientific Reports},
  volume={12},
  number={1},
  pages={16546},
  year={2022},
  publisher={Nature Publishing Group UK London}
}

@article{jacobs1961perpetuation,
  title={The perpetuation of an arbitrary tradition through several generations of a laboratory microculture.},
  author={Jacobs, Robert C and Campbell, Donald T},
  journal={The Journal of Abnormal and Social Psychology},
  volume={62},
  number={3},
  pages={649},
  year={1961},
  publisher={American Psychological Association}
}

@article{sherif1935study,
  title={A study of some social factors in perception.},
  author={Sherif, Muzafer},
  journal={Archives of Psychology (Columbia University)},
  year={1935}
}

@article{zucker1977role,
  title={The role of institutionalization in cultural persistence},
  author={Zucker, Lynne G},
  journal={American sociological review},
  pages={726--743},
  year={1977},
  publisher={JSTOR}
}

@article{kao2018counteracting,
  title={Counteracting estimation bias and social influence to improve the wisdom of crowds},
  author={Kao, Albert B and Berdahl, Andrew M and Hartnett, Andrew T and Lutz, Matthew J and Bak-Coleman, Joseph B and Ioannou, Christos C and Giam, Xingli and Couzin, Iain D},
  journal={Journal of the Royal Society Interface},
  volume={15},
  number={141},
  pages={20180130},
  year={2018}
}

@article{acemoglu2022learning,
  title={Learning from reviews: The selection effect and the speed of learning},
  author={Acemoglu, Daron and Makhdoumi, Ali and Malekian, Azarakhsh and Ozdaglar, Asuman},
  journal={Econometrica},
  volume={90},
  number={6},
  pages={2857--2899},
  year={2022},
  publisher={Wiley Online Library}
}

@article{hegselmann2005opinion,
  title={Opinion dynamics driven by various ways of averaging},
  author={Hegselmann, Rainer and Krause, Ulrich},
  journal={Computational Economics},
  volume={25},
  number={4},
  pages={381--405},
  year={2005},
  publisher={Springer}
}

@article{analytis2023ranking,
  title={Ranking-based rich-get-richer processes},
  author={Analytis, Pantelis P and Gelastopoulos, Alexandros and Stojic, Hrvoje},
  journal={The Annals of Applied Probability},
  volume={33},
  number={6A},
  pages={4366--4394},
  year={2023},
  publisher={Institute of Mathematical Statistics}
}

@incollection{arthur1986strong,
  title={Strong laws for a class of path-dependent stochastic processes with applications},
  author={Arthur, W Brian and Ermoliev, Yu M and Kaniovski, Yu M},
  booktitle={Stochastic Optimization},
  pages={287--300},
  year={1986},
  publisher={Springer}
}

@book{arthur1994increasing,
  title={Increasing returns and path dependence in the economy},
  author={Arthur, W Brian},
  year={1994},
  publisher={University of michigan Press}
}

@article{banerjee1992simple,
  title={A simple model of herd behavior},
  author={Banerjee, Abhijit V},
  journal={The Quarterly Journal of Economics},
  volume={107},
  number={3},
  pages={797--817},
  year={1992},
  publisher={MIT Press}
}

@article{bikhchandani1992theory,
  title={A theory of fads, fashion, custom, and cultural change as informational cascades},
  author={Bikhchandani, Sushil and Hirshleifer, David and Welch, Ivo},
  journal={Journal of Political Economy},
  volume={100},
  number={5},
  pages={992--1026},
  year={1992},
  publisher={The University of Chicago Press}
}

@article{blum1980strong,
  title={On the strong law of large numbers for dependent random variables},
  author={Blum, JR and Brennan, M},
  journal={Israel Journal of Mathematics},
  volume={37},
  number={3},
  pages={241--245},
  year={1980},
  publisher={Springer}
}

@article{degroot1974reaching,
  title={Reaching a consensus},
  author={DeGroot, Morris H},
  journal={Journal of the American Statistical association},
  volume={69},
  number={345},
  pages={118--121},
  year={1974},
  publisher={Taylor \& Francis}
}

@article{granovetter1978threshold,
  title={Threshold models of collective behavior},
  author={Granovetter, Mark},
  journal={American Journal of Sociology},
  volume={83},
  number={6},
  pages={1420--1443},
  year={1978},
  publisher={University of Chicago Press}
}

@article{hill1980strong,
  title={A strong law for some generalized urn processes},
  author={Hill, Bruce M and Lane, David and Sudderth, William},
  journal={The Annals of Probability},
  volume={8},
  number={2},
  pages={214--226},
  year={1980},
  publisher={JSTOR}
}

@article{muchnik2013social,
  title={Social influence bias: A randomized experiment},
  author={Muchnik, Lev and Aral, Sinan and Taylor, Sean J},
  journal={Science},
  volume={341},
  number={6146},
  pages={647--651},
  year={2013},
  publisher={American Association for the Advancement of Science}
}

@article{pemantle2007survey,
  title={A survey of random processes with reinforcement},
  author={Pemantle, Robin},
  journal={Probability Surveys},
  volume={4},
  pages={1--79},
  year={2007},
  publisher={The Institute of Mathematical Statistics and the Bernoulli Society}
}

@article{salganik2006experimental,
  title={Experimental study of inequality and unpredictability in an artificial cultural market},
  author={Salganik, Matthew J and Dodds, Peter Sheridan and Watts, Duncan J},
  journal={Science},
  volume={311},
  number={5762},
  pages={854--856},
  year={2006},
  publisher={American Association for the Advancement of Science}
}

@article{davis2014crowd,
  title={When is a crowd wise?},
  author={Davis-Stober, Clintin P and Budescu, David V and Dana, Jason and Broomell, Stephen B},
  journal={Decision},
  volume={1},
  number={2},
  pages={79},
  year={2014},
  publisher={Educational Publishing Foundation}
}

@article{jia2023herding,
  title={Herding in probabilistic forecasts},
  author={Jia, Yanwei and Keppo, Jussi and Satop{\"a}{\"a}, Ville},
  journal={Management Science},
  volume={69},
  number={5},
  pages={2713--2732},
  year={2023},
  publisher={INFORMS}
}

@article{toyokawa2019social,
  title={Social learning strategies regulate the wisdom and madness of interactive crowds},
  author={Toyokawa, Wataru and Whalen, Andrew and Laland, Kevin N},
  journal={Nature Human Behaviour},
  volume={3},
  number={2},
  pages={183--193},
  year={2019},
  publisher={Nature Publishing Group UK London}
}

@article{van2019self,
  title={Self-correcting dynamics in social influence processes},
  author={{Van de Rijt}, Arnout},
  journal={American Journal of Sociology},
  volume={124},
  number={5},
  pages={1468--1495},
  year={2019},
  publisher={The University of Chicago Press Chicago, IL}
}

@article{galton1907vox,
  author  = {Galton, Francis},
  title   = {Vox Populi},
  journal = {Nature},
  volume  = {75},
  number  = {1949},
  pages   = {450--451},
  year    = {1907},
  doi     = {10.1038/075450a0}
}

@inproceedings{simoiu2019studying,
  title={Studying the "wisdom of crowds" at scale},
  author={Simoiu, Camelia and Sumanth, Chiraag and Mysore, Alok and Goel, Sharad},
  booktitle={Proceedings of the AAAI Conference on Human Computation and Crowdsourcing},
  volume={7},
  pages={171--179},
  year={2019}
}

@article{rendell2010copy,
  title={Why copy others? Insights from the social learning strategies tournament},
  author={Rendell, Luke and Boyd, Robert and Cownden, Daniel and Enquist, Marquist and Eriksson, Kimmo and Feldman, Marc W and Fogarty, Laurel and Ghirlanda, Stefano and Lillicrap, Timothy and Laland, Kevin N},
  journal={Science},
  volume={328},
  number={5975},
  pages={208--213},
  year={2010},
  publisher={American Association for the Advancement of Science}
}

@inproceedings{kontalexi2025social,
  title={Social influence distorts ratings in online interfaces},
  author={Kontalexi, Marina and Gelastopoulos, Alexandros and Analytis, Pantelis P},
  booktitle={Companion Proceedings of the ACM on Web Conference 2025},
  pages={1086--1090},
  year={2025}
}

@book{page2008difference,
  title={The difference: How the power of diversity creates better groups, firms, schools, and societies-new edition},
  author={Page, Scott},
  year={2008},
  publisher={Princeton University Press}
}

@article{page2006path,
  title={Path dependence},
  author={Page, Scott E},
  journal={Quarterly Journal of Political Science},
  volume={1},
  number={1},
  pages={87--115},
  year={2006},
  publisher={Now Publishers, Inc.}
}

@article{lorenz2011social,
  title={How social influence can undermine the wisdom of crowd effect},
  author={Lorenz, Jan and Rauhut, Heiko and Schweitzer, Frank and Helbing, Dirk},
  journal={Proceedings of the national academy of sciences},
  volume={108},
  number={22},
  pages={9020--9025},
  year={2011},
  publisher={National Academy of Sciences}
}

@article{frey2021social,
  title={Social influence undermines the wisdom of the crowd in sequential decision making},
  author={Frey, Vincenz and {Van de Rijt}, Arnout},
  journal={Management science},
  volume={67},
  number={7},
  pages={4273--4286},
  year={2021},
  publisher={Informs}
}

@article{simon1954bandwagon,
  title={Bandwagon and underdog effects and the possibility of election predictions},
  author={Simon, Herbert A},
  journal={Public Opinion Quarterly},
  volume={18},
  number={3},
  pages={245--253},
  year={1954},
  publisher={Oxford University Press}
}

@article{arthur1987path,
  title={Path-dependent processes and the emergence of macro-structure},
  author={Arthur, W Brian and Ermoliev, Yu M and Kaniovski, Yu M},
  journal={European journal of operational research},
  volume={30},
  number={3},
  pages={294--303},
  year={1987},
  publisher={Elsevier}
}

@article{friedkin1990social,
  title={Social influence and opinions},
  author={Friedkin, Noah E and Johnsen, Eugene C},
  journal={Journal of mathematical sociology},
  volume={15},
  number={3-4},
  pages={193--206},
  year={1990},
  publisher={Taylor \& Francis}
}

@article{gelastopoulos2026marginal,
  title={The marginal majority effect: when social influence produces lock-in},
  author={Gelastopoulos, Alexandros and Analytis, Pantelis P and Le Mens, Ga{\"e}l and Van De Rijt, Arnout},
  journal={Science advances},
  volume={12},
  year={2026},
  publisher={American Association for the Advancement of Science}
}

@inproceedings{knyazev2022bandwagon,
  title={The bandwagon effect: not just another bias},
  author={Knyazev, Norman and Oosterhuis, Harrie},
  booktitle={Proceedings of the 2022 ACM SIGIR International Conference on Theory of Information Retrieval},
  pages={243--253},
  year={2022}
}

@article{yaniv2000advice,
  title={Advice taking in decision making: Egocentric discounting and reputation formation},
  author={Yaniv, Ilan and Kleinberger, Eli},
  journal={Organizational behavior and human decision processes},
  volume={83},
  number={2},
  pages={260--281},
  year={2000},
  publisher={Elsevier}
}

@article{sleator1985amortized,
  title={Amortized efficiency of list update and paging rules},
  author={Sleator, Daniel D and Tarjan, Robert E},
  journal={Communications of the ACM},
  volume={28},
  number={2},
  pages={202--208},
  year={1985},
  publisher={ACM New York, NY, USA}
}

@article{mayer2024sequential,
  title={Sequential collaboration: The accuracy of dependent, incremental judgments.},
  author={Mayer, Maren and Heck, Daniel W},
  journal={Decision},
  volume={11},
  number={1},
  pages={212},
  year={2024},
  publisher={Educational Publishing Foundation}
}

@article{mayer2023expertise,
  title={Expertise determines frequency and accuracy of contributions in sequential collaboration},
  author={Mayer, Maren and Bro{\ss}, Marcel and Heck, Daniel W},
  journal={Judgment and Decision Making},
  volume={18},
  pages={e2},
  year={2023},
  publisher={Cambridge University Press}
}

@incollection{henrich2015secret,
  title={The secret of our success: How culture is driving human evolution, domesticating our species, and making us smarter},
  author={Henrich, Joseph},
  booktitle={The secret of our success},
  year={2015},
  publisher={princeton University press}
}

@article{geman1992neural,
  title={Neural networks and the bias/variance dilemma},
  author={Geman, Stuart and Bienenstock, Elie and Doursat, Ren{\'e}},
  journal={Neural computation},
  volume={4},
  number={1},
  pages={1--58},
  year={1992},
  publisher={MIT Press}
}

@inproceedings{kohavi1996bias,
  title={Bias plus variance decomposition for zero-one loss functions},
  author={Kohavi, Ron and Wolpert, David H and others},
  booktitle={ICML},
  volume={96},
  pages={275--283},
  year={1996}
}

@article{forsell2019predicting,
  title={Predicting replication outcomes in the Many Labs 2 study},
  author={Forsell, Eskil and Viganola, Domenico and Pfeiffer, Thomas and Almenberg, Johan and Wilson, Brad and Chen, Yiling and Nosek, Brian A and Johannesson, Magnus and Dreber, Anna},
  journal={Journal of Economic Psychology},
  volume={75},
  number={Part A SI},
  year={2019},
  publisher={Elsevier}
}

@article{becker2022crowd,
  title={The crowd classification problem: Social dynamics of binary-choice accuracy},
  author={Becker, Joshua Aaron and Guilbeault, Douglas and Smith, Edward Bishop},
  journal={Management Science},
  volume={68},
  number={5},
  pages={3949--3965},
  year={2022},
  publisher={INFORMS}
}

@article{march1991exploration,
  author  = {March, James G.},
  title   = {Exploration and Exploitation in Organizational Learning},
  journal = {Organization Science},
  volume  = {2},
  number  = {1},
  pages   = {71--87},
  year    = {1991},
  doi     = {10.1287/orsc.2.1.71}
}

@article{larrick2006intuitions,
  title={Intuitions about combining opinions: Misappreciation of the averaging principle},
  author={Larrick, Richard P and Soll, Jack B},
  journal={Management science},
  volume={52},
  number={1},
  pages={111--127},
  year={2006},
  publisher={INFORMS}
}

@article{black1948rationale,
  title={On the rationale of group decision-making},
  author={Black, Duncan},
  journal={Journal of political economy},
  volume={56},
  number={1},
  pages={23--34},
  year={1948},
  publisher={The University of Chicago Press}
}

@article{larson2015inertia,
  title={Inertia in social learning from a summary statistic},
  author={Larson, Nathan},
  journal={Journal of Economic Theory},
  volume={159},
  pages={596--626},
  year={2015},
  publisher={Elsevier}
}

@article{botelho2024audience,
  title={From audience to evaluator: when visibility into prior evaluations leads to convergence or divergence in subsequent evaluations among professionals},
  author={Botelho, Tristan L},
  journal={Organization Science},
  volume={35},
  number={5},
  pages={1682--1703},
  year={2024},
  publisher={INFORMS}
}

@article{vives1993fast,
  title={How fast do rational agents learn?},
  author={Vives, Xavier},
  journal={The Review of Economic Studies},
  volume={60},
  number={2},
  pages={329--347},
  year={1993},
  publisher={Wiley-Blackwell}
}

@article{moulin1980strategy,
  title={On strategy-proofness and single peakedness},
  author={Moulin, Herv{\'e}},
  journal={Public Choice},
  volume={35},
  number={4},
  pages={437--455},
  year={1980},
  publisher={Springer}
}

@article{eyster2010naive,
  title={Naive herding in rich-information settings},
  author={Eyster, Erik and Rabin, Matthew},
  journal={American economic journal: microeconomics},
  volume={2},
  number={4},
  pages={221--243},
  year={2010},
  publisher={American Economic Association}
}

@article{lee1993convergence,
  title={On the convergence of informational cascades},
  author={Lee, In Ho},
  journal={Journal of Economic theory},
  volume={61},
  number={2},
  pages={395--411},
  year={1993},
  publisher={Elsevier}
}

@article{besbes2018information,
  title={On information distortions in online ratings},
  author={Besbes, Omar and Scarsini, Marco},
  journal={Operations Research},
  volume={66},
  number={3},
  pages={597--610},
  year={2018},
  publisher={INFORMS}
}

@article{lobo2026fat,
  title={Fat Tails in Human Judgment: Empirical Evidence and Implications for the Aggregation of Estimates and Forecasts},
  author={Lobo, Miguel Sousa and Yao, Dai},
  journal={Management Science},
  volume={72},
  number={3},
  pages={2364--2379},
  year={2026},
  publisher={INFORMS}
}

@book{huber2011robust,
  title={Robust statistics},
  author={Huber, Peter J and Ronchetti, Elvezio M},
  year={2011},
  publisher={John Wiley \& Sons}
}

@article{stigler1977robust,
  title={Do robust estimators work with real data?},
  author={Stigler, Stephen M},
  journal={The annals of statistics},
  volume={5},
  number={6},
  pages={1055--1098},
  year={1977},
  publisher={Institute of Mathematical Statistics}
}

@article{jose2014trimmed,
  title={Trimmed opinion pools and the crowd's calibration problem},
  author={Jose, Victor Richmond R and Grushka-Cockayne, Yael and Lichtendahl Jr, Kenneth C},
  journal={Management Science},
  volume={60},
  number={2},
  pages={463--475},
  year={2014},
  publisher={INFORMS}
}

@article{atanasov2017distilling,
  title={Distilling the wisdom of crowds: Prediction markets vs. prediction polls},
  author={Atanasov, Pavel and Rescober, Phillip and Stone, Eric and Swift, Samuel A and Servan-Schreiber, Emile and Tetlock, Philip and Ungar, Lyle and Mellers, Barbara},
  journal={Management science},
  volume={63},
  number={3},
  pages={691--706},
  year={2017},
  publisher={INFORMS}
}

@article{almaatouq2020adaptive,
  title={Adaptive social networks promote the wisdom of crowds},
  author={Almaatouq, Abdullah and Noriega-Campero, Alejandro and Alotaibi, Abdulrahman and Krafft, PM and Moussaid, Mehdi and Pentland, Alex},
  journal={Proceedings of the National Academy of Sciences},
  volume={117},
  number={21},
  pages={11379--11386},
  year={2020},
  publisher={National Academy of Sciences}
}

@article{madsen2025goal,
  title={Goal-line oracles: Exploring accuracy of wisdom of the crowd for football predictions},
  author={Madsen, Jens Koed},
  journal={PloS one},
  volume={20},
  number={1},
  pages={e0312487},
  year={2025},
  publisher={Public Library of Science San Francisco, CA USA}
}

@article{da2020harnessing,
  title={Harnessing the wisdom of crowds},
  author={Da, Zhi and Huang, Xing},
  journal={Management Science},
  volume={66},
  number={5},
  pages={1847--1867},
  year={2020},
  publisher={INFORMS}
}

@article{mannes2014wisdom,
  title={The wisdom of select crowds.},
  author={Mannes, Albert E and Soll, Jack B and Larrick, Richard P},
  journal={Journal of personality and social psychology},
  volume={107},
  number={2},
  pages={276},
  year={2014},
  publisher={American Psychological Association}
}

@article{galton1907one,
  title={One vote, one value},
  author={Galton, Francis},
  journal={Nature},
  volume={75},
  number={1948},
  pages={414--414},
  year={1907},
  publisher={Nature Publishing Group UK, London}
}

@article{moussaid2013social,
  title={Social influence and the collective dynamics of opinion formation},
  author={Moussa{\"\i}d, Mehdi and K{\"a}mmer, Juliane E and Analytis, Pantelis P and Neth, Hansj{\"o}rg},
  journal={PloS one},
  volume={8},
  number={11},
  pages={e78433},
  year={2013},
  publisher={Public Library of Science San Francisco, USA}
}

@article{wallis2014revisiting,
  title={Revisiting Francis Galton's forecasting competition},
  author={Wallis, Kenneth F},
  journal={Statistical Science},
  pages={420--424},
  year={2014},
  publisher={JSTOR}
}

@article{genre2013combining,
  title={Combining expert forecasts: Can anything beat the simple average?},
  author={Genre, V{\'e}ronique and Kenny, Geoff and Meyler, Aidan and Timmermann, Allan},
  journal={International Journal of Forecasting},
  volume={29},
  number={1},
  pages={108--121},
  year={2013},
  publisher={Elsevier}
}

@book{surowiecki2005wisdom,
  title={The wisdom of crowds},
  author={Surowiecki, James},
  year={2005},
  publisher={Vintage}
}

@article{hooker1907mean,
  title={Mean or median},
  author={Hooker, Reginald H},
  journal={Nature},
  volume={75},
  number={1951},
  pages={487--488},
  year={1907},
  publisher={Nature Publishing Group UK London}
}

@article{schlag1998imitate,
  title={Why imitate, and if so, how?: A boundedly rational approach to multi-armed bandits},
  author={Schlag, Karl H},
  journal={Journal of economic theory},
  volume={78},
  number={1},
  pages={130--156},
  year={1998},
  publisher={Elsevier}
}

@article{jayles2017social,
  title={How social information can improve estimation accuracy in human groups},
  author={Jayles, Bertrand and Kim, Hye-rin and Escobedo, Ram{\'o}n and Cezera, St{\'e}phane and Blanchet, Adrien and Kameda, Tatsuya and Sire, Cl{\'e}ment and Theraulaz, Guy},
  journal={Proceedings of the National Academy of Sciences},
  volume={114},
  number={47},
  pages={12620--12625},
  year={2017},
  publisher={National Academy of Sciences}
}

@inproceedings{martin2016exploring,
  title={Exploring limits to prediction in complex social systems},
  author={Martin, Travis and Hofman, Jake M and Sharma, Amit and Anderson, Ashton and Watts, Duncan J},
  booktitle={Proceedings of the 25th International conference on world wide web},
  pages={683--694},
  year={2016}
}

@article{bahrami2010optimally,
  title={Optimally interacting minds},
  author={Bahrami, Bahador and Olsen, Karsten and Latham, Peter E and Roepstorff, Andreas and Rees, Geraint and Frith, Chris D},
  journal={Science},
  volume={329},
  number={5995},
  pages={1081--1085},
  year={2010},
  publisher={American Association for the Advancement of Science}
}

@article{hertwig2012tapping,
  title={Tapping into the wisdom of the crowd—with confidence},
  author={Hertwig, Ralph},
  journal={Science},
  volume={336},
  number={6079},
  pages={303--304},
  year={2012},
  publisher={American Association for the Advancement of Science}
}

@article{navajas2018aggregated,
  title={Aggregated knowledge from a small number of debates outperforms the wisdom of large crowds},
  author={Navajas, Joaquin and Niella, Tamara and Garbulsky, Gerry and Bahrami, Bahador and Sigman, Mariano},
  journal={Nature Human Behaviour},
  volume={2},
  number={2},
  pages={126--132},
  year={2018},
  publisher={Nature Publishing Group UK London}
}

@article{hofman2017prediction,
  title={Prediction and explanation in social systems},
  author={Hofman, Jake M and Sharma, Amit and Watts, Duncan J},
  journal={Science},
  volume={355},
  number={6324},
  pages={486--488},
  year={2017},
  publisher={American Association for the Advancement of Science}
}

@article{lazer2007network,
  title={The network structure of exploration and exploitation},
  author={Lazer, David and Friedman, Allan},
  journal={Administrative science quarterly},
  volume={52},
  number={4},
  pages={667--694},
  year={2007},
  publisher={SAGE Publications Sage CA: Los Angeles, CA}
}

@book{sunstein2015wiser,
  title={Wiser: Getting beyond groupthink to make groups smarter},
  author={Sunstein, Cass R and Hastie, Reid},
  year={2015},
  publisher={Harvard Business Press}
}

@article{becker2017network,
  title={Network dynamics of social influence in the wisdom of crowds},
  author={Becker, Joshua and Brackbill, Devon and Centola, Damon},
  journal={Proceedings of the national academy of sciences},
  volume={114},
  number={26},
  pages={E5070--E5076},
  year={2017},
  publisher={National Academy of Sciences}
}


\newpage

\appendix
\section{Appendix}

\subsection{Agents reporting an arithmetic weighted average of the geometric mean and their latent rating}
\label{appendixGeometricMean}

In \cref{sectionGeometricMean} we saw that when the signal presented is the geometric mean, as long as non-copiers report a weighted \textit{geometric} average of the signal and their latent rating ($x^{\lambda}\cdot r_i^{1-\lambda}$), then the empirical geometric mean converges to the true geometric mean. Here we deal with the case that the signal is the geometric mean, but agents (non-copiers) report an \textit{arithmetic} weighted average of the signal and their latent rating, that is, $\lambda x+(1-\lambda )r_i$.

In that case, the equation for $\log R_i$ becomes
\begin{equation}
\label{eqModelgeometric2}
    \log R_i = 
\begin{cases} 
\log x & \text{w.p.}\;c \\ \log (\lambda x +(1-
\lambda)r_i )& \text{w.p.}\;1-c.
\end{cases} 
\end{equation}
Taking conditional expectations, we obtain
\begin{equation}
\label{eqGeometricMeanEquilibrium}
    \E{\log R_i\mid x}=c\log x+(1-c)\E{\log [\lambda x+(1-\lambda)r_i]}.
\end{equation}
An equilibrium for $\overline{\log R_i}$ occurs where $\E{\log R_i\mid x}=\overline{\log R_i}=\log x$.
Substituting this into the above equation and simplifying, we get
\begin{equation}
    \log x=\E{\log [\lambda x+(1-\lambda)r_i]}.
\end{equation}
In the case $\lambda =0$, we obtain the same solution as before, that is, $x=e^{\E{\log r_i}}$, showing that the only equilibrium for the empirical geometric mean is at the true geometric mean. In the case $\lambda >0$, \cref{eqGeometricMeanEquilibrium} is not solvable analytically, and in general the equilibrium will differ from the true geometric mean. However, it is clear that (except perhaps for degenerate cases), the solutions will be isolated points.

\subsection{Proof of \cref{theoremMean}}

\begin{proof}
    Recall that $\E{R_i\mid x}=f(x)$, where $f(x):=(c+\lambda-c\lambda)x+(1-\lambda )(1-c)\mu$, and where $f$ can be considered as a function defined on all of $\R$. It then trivially satisfies the assumptions of \cite[Theorem 1]{blum1980strong}, namely:
    \begin{itemize}
        \item There exist numbers $a,b$ such that $|f(x)|\leq a+b|x|$ for all $x\in\R$ (take $a=(1-\lambda )(1-c)\mu$, $b=c+\lambda-c\lambda$).
        \item There exists some $M>0$ such that $f(x)\geq x$ for $x<-M$ and $f(x)\leq x$ for $x>M$ (take $M=1$ and recall that $\mu\in [0,1]$).
        \item Every open interval $I\subset [-M,M]$ contains a subinterval $I'\subset I$ such that $f(x)\geq x$ for all $x\in I'$ or $f(x)\leq x$ for all $x\in I'$ ($f(x)-x$ changes sign only at a single point).
    \end{itemize}
    Therefore, \cite[Theorem 1]{blum1980strong} guarantees that $\overline R_n$ converges as $n\to\infty$. Moreover, because $f$ is continuous, \cite[Theorem 2]{blum1980strong} asserts that the limit $\hat x$ satisfies $f(\hat x)=\hat x$ with probability 1. Because the only solution of $f(x)=x$ is $x=\mu $ (see \cref{eqEquilibriumMean}), we obtain $\overline R_n\to \mu$ with probability 1.
\end{proof}

\subsection{Proof of \cref{theoremMedian3}}


    

\begin{lemma}
\label{lemmaMonotonicity1}
    \begin{enumerate}
        \item[i)] For any $y\in[0,1]$, $\Pr{R_i>y\mid M_{i-1}=x}$ is non-decreasing in $x$ and left-continuous in $x$. Similarly, $\Pr{R_i<y\mid M_{i-1}=x}$ is non-increasing in $x$ and right-continuous in $x$.
        \item[ii)] $\Pr{R_i>x\mid M_{i-1}=x}$ and $\Pr{R_i\geq x\mid M_{i-1}=x}$ are continuous and strictly decreasing in $x$; similarly, $\Pr{R_i<x\mid M_{i-1}=x}$ and $\Pr{R_i\leq x\mid M_{i-1}=x}$ are continuous and strictly increasing in $x$.
        \item[iii)] $\Pr{R_i>L\mid M_{i-1}=L}\leq 0.5$ and $\Pr{R_i<U\mid M_{i-1}=U}\leq 0.5$. If $L>0$, then $\Pr{R_i>L\mid M_{i-1}=L}=0.5$. If $U<1$, then $\Pr{R_i<U\mid M_{i-1}=U}=0.5$.
    \end{enumerate}
\end{lemma}

\begin{proof}
    \begin{enumerate}
        \item[i)] We have
        \begin{equation}
        \label{eq83}
            \Pr{R_i>y\mid M_{i-1}=x}=c\cdot \mathbf{1}_{x>y}+(1-c)\cdot \Pr{f(x,r_i)>y}.
        \end{equation}
        The first term on the right-hand side is clearly non-decreasing in $x$. The same is true for the second term, because $f$ is non-decreasing in $x$, implying that the set $\{r_i:f(x,r_i)>y\}$ is non-decreasing in $x$.

        Left-continuity of the first term of \cref{eq83} is also immediate. For the second term, let $x_n\uparrow x$. By monotonicity (in $x$) and continuity of $f$, $f(x_n,r_i)\uparrow f(x,r_i)$, hence also $\mathbbm{1}_{f(x_n,r_i)>y}\uparrow \mathbbm{1}_{f(x,r_i)>y}$. Therefore, by the monotone convergence theorem, $\Pr{f(x_n,r_i)>y}\to \Pr{f(x,r_i)>y}$.
        
        The proof for $\Pr{R_i<y\mid M_{i-1}=x}$ is analogous.

        \item[ii)] When the agent copies the median $x$, the event $R_i>x$ does not materialize. Therefore, the only way for this inequality to hold is if the agent reports $f(x,r_i)$. We thus have
        \begin{equation}
        \label{auxEq41}
        \begin{aligned}
            \Pr{R_i> x\mid M_{i-1}=x} & =(1-c)\cdot \Pr{f(x,r_i)>x}\\
            & =(1-c)\cdot \Pr{r_i>x},
        \end{aligned}
        \end{equation}
        because $f(x,r_i)>x$ if and only if $r_i>x$, by assumption. Also by assumption, $r_i$ is continuously-distributed with full support, hence $\Pr{r_i>x}$ is continuous and strictly decreasing in $x$. By \cref{auxEq41}, the same is true for $\Pr{R_i>x\mid M_{i-1}=x}$ (recall that $c<1$ by assumption). Because $\Pr{R_i\geq x\mid M_{i-1}=x}=\Pr{R_i>x\mid M_{i-1}=x}+c$, it follows that $\Pr{R_i\geq x\mid M_{i-1}=x}$ is also continuous and strictly decreasing in $x$. 
        The proof for $\Pr{R_i<x\mid M_{i-1}=x}$ and $\Pr{R_i\leq x\mid M_{i-1}=x}$ is completely analogous.
        \item[iii)] Setting $x=L$ in \cref{auxEq41}, we obtain
        \begin{equation}
            \Pr{R_i>L\mid M_{i-1}=L}=(1-c)\cdot \Pr{r_i>L}.
        \end{equation}
        If $c\geq 0.5$, then this is always $\leq 0.5$. If $c<0.5$, then by  \cref{eq:LU} this becomes equal to $0.5$. The result for $U$ is analogous.
    \end{enumerate}
\end{proof}

\begin{lemma}
\label{lemmaxLxU}
    Let $L,U$ be defined by \cref{eq:LU}. For any $x$, denote $x_L=\lambda x+(1-\lambda )L$ and $x_U=\lambda x+(1-\lambda )U$. If $x<L$, then
    \begin{equation}
        \Pr{R_i>x_L\mid M_{i-1}=x}=0.5
    \end{equation}
    and if $x>U$, then
    \begin{equation}
        \Pr{R_i<x_U\mid M_{i-1}=x}=0.5.
    \end{equation}
\end{lemma}
\begin{proof}
    We may assume that $c<0.5$, so that $L>0$ and $U<1$, because otherwise both $x<L$ and $x>U$ are impossible.
    
    Conditioned on the displayed median being $x$, if the agent simply copies it, then $R_i>x_L$ does not materialize because $x_L>x$ (using the definition of $x_L$ and the fact that $x<L$ and $\lambda <1$). On the other hand, if the agent does not copy the displayed median, which occurs with probability $1-c$, they respond $R_i=\lambda x+(1-\lambda)r_i$, where $r_i$ is their latent rating. Hence,
    \begin{equation}
    \begin{aligned}
        \Pr{R_i>x_L\mid M_{i-1}=x} & =(1-c)\cdot \Pr{\lambda x+(1-\lambda)r_i>x_L}\\
        & =(1-c)\cdot \Pr{\lambda x+(1-\lambda)r_i>\lambda x+(1-\lambda)L}\\
        & =(1-c)\cdot \Pr{r_i>L}\\
        & = 0.5,
    \end{aligned}
    \end{equation}
    where for the third line we have used the fact that $\lambda <1$, and the last line follows from \cref{eq:LU}. The proof for the case $x>U$ is analogous.
\end{proof}

\begin{proof}[Proof of \cref{theoremMedian3}]
\begin{enumerate}
    \item For any $x$, if the median is equal to $x$, the only way for $R_i>x$ to materialize is if the agent does \textit{not} copy the median and instead reports $f(x,r)>x$. Suppose $x<L$, which implies in particular that $L>0$. Then
    \begin{equation}
    \begin{aligned}
        \Pr{R_i>x\mid M_{i-1}=x} & =(1-c)\cdot \Pr{f(x,r)>x}\\
        & =(1-c)\cdot \Pr{r_i>x}\\
        & >(1-c)\cdot \Pr{r_i>L}\\
        & =\frac{1}{2}
    \end{aligned}
    \end{equation}
    where the second equality follows from the assumptions on $f$, the third line from $x<L$ and the fact that $r$ has full support, and the last equality from the definition of $L$. We conclude that $\text{Med}[R_i\mid M_{i-1}=x]>x$, or equivalently $g(x)>x$. We similarly get $g(x)<x$ when $x>U$.

    If $x\in [L,U]$, we obtain similarly $\Pr{R_i>x\mid M_{i-1}=x}\leq \Pr{R_i>L\mid M_{i-1}=L}\leq 0.5$ and $\Pr{R_i<x\mid M_{i-1}=x}\leq \Pr{R_i<U\mid M_{i-1}=U}\leq 0.5$ by \cref{lemmaMonotonicity1}iii. These two inequalities show that $x$ is a median of the conditional distribution. It is also the unique median. Indeed, let $y>x$. By continuity of $f$ and the fact that $f(x,x)=x$, there exists some $\epsilon >0$ such that $f(x,r)<y$ for any $r\in (x,x+\epsilon)$. Also, by the assumptions on $f$, $f(x,r)>x$ for any $r>x$, therefore, $r\in (x,x+\epsilon)\Rightarrow f(x,r)\in (x,y)$. Because the distribution of $r$ has full support and $c<1$, we have
    \begin{equation}
        \Pr{x<R_i<y\mid M_{i-1}=x}\geq (1-c)\cdot \Pr{r_i\in(x,x+\epsilon)}>0,
    \end{equation}
    therefore
    \begin{equation}
    \begin{aligned}
        \Pr{R_i\geq y\mid M_{i-1}=x} & =\Pr{R_i>x\mid M_{i-1}=x}-\Pr{x<R_i<y\mid M_{i-1}=x}\\
        & < \Pr{R_i>x\mid M_{i-1}=x}\leq 0.5,
    \end{aligned}
    \end{equation}
    implying that $y$ cannot be a median. An analogous argument rules out any $y<x$, showing that $x$ is the unique median, that is, $\text{Med}[R_i\mid M_{i-1}=x]=x$.

    \item We may assume that $L>0$. Let $x\in [0,L)$. For any $L'\in (L,1]$, we have that
    \begin{equation}
    \label{eqAux11}
    \begin{aligned}
        \Pr{R>\lambda x+(1-\lambda )L'\mid M=x} 
        & <\Pr{R_i>\lambda x+(1-\lambda )L\mid M_{i-1}=x}\\
        & =0.5,
    \end{aligned}
    \end{equation}
   where the inequality follows from $L'>L$, $\lambda<1$, and the fact that $r$ has full support, and the second line follows from \cref{lemmaxLxU}. \Cref{eqAux11} is saying that there is strictly less than $50\%$ probability that $R_i>\lambda x+(1-\lambda )L'$ when $M_{i-1}=x$, hence $\text{Med}[R_i\mid M_{i-1}=x]\leq \lambda x+(1-\lambda )L'$. Since this is true for all $L'>L$, we get $\text{Med}[R_i\mid M_{i-1}=x]\leq \lambda x+(1-\lambda )L$.

    To get a lower bound, let $L'\in (x,L)$. Given that the displayed median is $x$, the only way for the participant to give an answer strictly larger than $\lambda x+(1-\lambda )L'$  (which is greater than $x$) is if they do not copy the displayed median and moreover their latent rating is $r>L'$. 
    Therefore,
    \begin{equation}
    \label{eqAux12}
    \begin{aligned}
        \Pr{R_i>\lambda x+(1-\lambda )L'\mid M_{i-1}=x} & =(1-c)\cdot \Pr{r>L'}\\
        & > (1-c)\cdot \Pr{r_i>L}\\
        & =0.5,
    \end{aligned}
    \end{equation}
    by \cref{lemmaMonotonicity1}iii. The above inequality says that there is more than $50\%$ probability that $R_i$ is larger than $\lambda x+(1-\lambda )L'$, when the displayed median is $x$, hence $\text{Med}[R_i\mid M_{i-1}=x]> \lambda x+(1-\lambda )L'$. Since this is true for all $L'\in (x,L)$, we get $\text{Med}[R_i\mid M_{i-1}=x]\geq \lambda x+(1-\lambda )L$. Since we have already shown that $\text{Med}[R\mid M=x]\leq \lambda x+(1-\lambda )L$ also holds, we conclude that $\text{Med}[R_i\mid M_{i-1}=x]=\lambda x+(1-\lambda )L$ whenever $x<L$. The case $x>U$ is similar.
\end{enumerate}
\end{proof}

\subsection{Proof of \cref{theoremMedian4}}
For the proof of \cref{theoremMedian4}, we will need the following lemma, which gives a quantitative version of the standard fact that a random walk whose drift lies in the interior of a cone has positive probability of never exiting the cone \cite{garbit2023random}, in the special case of random walks in the positive orthant with unit coordinate increments. For a stochastic process $X_n$, we use the notation $\Delta X_n=X_{n+1}-X_n$.
\begin{lemma}
\label{lemma2dRandomWalk}
    Let $(X_n,Y_n)$ be a random walk on $\Z^2$, with $X_0,Y_0\geq 0$, $\Delta X_n,\Delta Y_n\in \{-1,1\}$, and $\E{\Delta X_n},\E{\Delta Y_n}\geq \epsilon >0$. Then, there exists some constant $\rho (\epsilon)>0$, depending only on $\epsilon$, such that 
    \begin{equation}
        \Pr{\forall n>0:\, X_n,Y_n>0}>\rho (\epsilon).
    \end{equation}
\end{lemma}

\begin{proof}
    Consider a random walk $W_n$ on $\Z$ with $W_0=0$, $\Delta W_n\in\{-1,1\}$, and such that $\E{\Delta W_n}=\epsilon $. Because $W_n$ is biased to the right, we have that $W_n\to\infty $ a.s. Therefore, there exists some $M\in\N$, depending only on $\epsilon$, such that
    \begin{equation}
    \label{eq15}
        \Pr{\exists n\in\N:\, W_n\leq -M}<1/4.
    \end{equation}
    
    Let $A_M$ denote the event that for each $n\in\{0,\ldots ,M-1\}$, $\Delta X_n=\Delta Y_n=1$. Observe that because $X_0\geq 0$, if $A_M$ occurs, then $X_M\geq M$. Therefore, if it was also the case that $X_n-X_M>-M$ for all $n>M$, we would get that $X_n>0$ for all $n>0$. In other words, the following implication holds:
    \begin{equation}
        \left.\begin{array}{c}
            A_M\text{ occurs}\\
            X_n-X_M>-M\text { for }n>M
        \end{array}\right\} \Rightarrow X_n>0\text{ for all }n>0,
    \end{equation}
     and similarly for $Y_n$. Consequently,
    \begin{equation}
    \label{eq23}
    \begin{aligned}
        & \Pr{\forall n>0:\, X_n,Y_n>0}\\ \geq\ & \Pr{A_M\ \text{ and }\ \forall n>M:\, X_n-X_M>-M,\ Y_n-Y_M>-M}\\
        =\ & \Pr{A_M}\cdot \Pr{\forall n>M:\, X_n-X_M>-M,\ Y_n-Y_M>-M\mid A_M}\\
        =\, & \Pr{A_M}\cdot \Pr{\forall n>M:\, X_{n}-X_M>-M,\ Y_{n}-Y_M>-M},
    \end{aligned}
    \end{equation}
    where the last line follows from independence of future increments from the past.
    
    Observe that $X_{n+M}-X_M$ is a random walk starting at $0$, with steps in $\{-1,1\}$, and drift $\E{\Delta X_n}\geq \epsilon $. Comparing $X_{n+M}-X_M$ and $W_n$, it is easy to see (e.g., using a coupling argument) that
    \begin{equation}
        \Pr{\exists n\in\N:\, X_{n+M}-X_M\leq -M}\leq \Pr{\exists n\in\N:\, W_n\leq -M}.
    \end{equation}
    and combining with \cref{eq15}, we obtain
    \begin{equation}
    \label{eq16}
        \Pr{\exists n\in\N:\, X_{n+M}-X_M\leq -M} <1/4.
    \end{equation}
    A similar argument gives
    \begin{equation}
    \label{eq17}
        \Pr{\exists n\in\N:\, Y_{n+M}-Y_M\leq -M} <1/4.
    \end{equation}
    
    Taking the union of the events appearing in the last two equations and then the complement, we obtain
    \begin{equation}
        \Pr{\forall n\in\N:\, X_{n+M}-X_M>-M, Y_{n+M}-Y_M>-M}>1/2.
    \end{equation}
    Substituting this into \cref{eq23}, we get
    \begin{equation}
    \label{eq25}
        \Pr{\forall n>0:\, X_n,Y_n>0}>\Pr{A_M}/2. 
    \end{equation}
    To bound $\Pr{A_M}$, observe that
    \begin{equation}
        \epsilon\leq \E{\Delta X_n}=2\cdot \Pr{\Delta X_n=1}-1\Leftrightarrow \Pr{\Delta X_n=1}\geq \frac{1+\epsilon}{2}
    \end{equation}
    and similarly $\Pr{\Delta Y_n=1}\geq \frac{1+\epsilon}{2}$. Therefore,
    \begin{equation}
    \begin{aligned}
        & \Pr{\Delta X_n=\Delta Y_n=1}\\ =\ & \Pr{\Delta X_n=1}+\Pr{\Delta Y_n=1}-\Pr{\Delta X_n=1\text{ or }\Delta Y_n=1}\\
        \geq\ & \Pr{\Delta X_n=1}+\Pr{\Delta Y_n=1}-1\\
        \geq\ & \frac{1+\epsilon}{2}+\frac{1+\epsilon}{2}-1=\epsilon.
    \end{aligned}
    \end{equation}
    We conclude that $\Pr{A_M}\geq \epsilon ^M$, hence \cref{eq25} becomes
    \begin{equation}
        \Pr{\forall n>0:\, X_n,Y_n>0}>\epsilon ^M/2. 
    \end{equation}
    Since $M$ depends only on $\epsilon$, the proof is complete.
\end{proof}

For any $z\in [0,1]$ define
\begin{equation}
\begin{aligned}
\label{defRandomWalks}
    Z^+_{z,n} & =\left|\{i\leq n: R_i\geq z\}\right|-\left|\{i\leq n: R_i<z\}\right|\\
    Z^-_{z,n} & =\left|\{i\leq n: R_i\leq z\}\right|-\left|\{i\leq n: R_i>z\}\right|
\end{aligned}
\end{equation}
$Z^+_{z,n}$ and $Z^-_{z,n}$ are nearest-neighbor processes on $\Z$, whose transition probabilities are adapted to the filtration generated by $M_n$. More precisely, we have $Z^{+}_{z,n+1}-Z^{+}_{z,n}=1$ if and only if $R_{n+1}\geq z$, and for any $x$,
\begin{equation}
\label{eq33}
    \Pr{Z^+_{z,n+1}-Z^+_{z,n}=1\mid M_{n}=x}= \Pr{R_{n+1}\geq z\mid M_{n}=x}.
\end{equation}
Similar properties hold for $Z^{-}_{z,n}$.

\begin{proof}[Proof of \cref{theoremMedian4}]
The proof consists of three parts.
\begin{itemize}
    \item \underline{If $\underset{n\to\infty }{\lim}M_n=\hat x$, then $\hat x\in [L,U]$}. It is enough to show that $\liminf M_n\geq L$ and $\limsup M_n\leq U$. We only give the proof of the first statement, since the second is proved analogously. We will show that for any $z<L$, there exists some $z'>z$, such that if $\liminf M_n\geq z$, then $\liminf M_n\geq z'$ as well, from where $\liminf M_n\geq L$ follows immediately.

    If $z<L$, we have from \cref{lemmaMonotonicity1}ii and iii that
    \begin{equation}
    \begin{aligned}
        \Pr{R_{n}>z\mid M_{n-1}=z} &>\Pr{R_{n}>L\mid M_{n-1}=L}\\
        & =1/2.
    \end{aligned}
    \end{equation}
    Because $\Pr{R_{n}>y\mid M_{n-1}=z}$ is the complement of a conditional cumulative distribution function, it is continuous from the right. Therefore, we can find some $z'>z$ such that
    \begin{equation}
        \Pr{R_{n}>z'\mid M_{n-1}=z}>1/2.
    \end{equation}
    Also, by \cref{lemmaMonotonicity1}i, $\Pr{R_{n}>z'\mid M_{n-1}=z}$ is continuous from the left as a function of $z$, therefore we can find $\epsilon,\eta>0$ such that
    \begin{equation}
    \label{eq82}
        \Pr{R_{n}>z'\mid M_{n-1}=x}>1/2+\eta
    \end{equation}
    whenever $x\in (z-\epsilon,z]$. Moreover, because $\Pr{R_{n}>z'\mid M_{n-1}=x}$ is non-decreasing in $x$ (\cref{lemmaMonotonicity1}i), \cref{eq82} holds for any $x>z-\epsilon$. 
    Combining this with \cref{eq33}, we obtain
    \begin{equation}
        \Pr{Z^+_{z',n+1}-Z^+_{z',n}=1\mid M_n}> 1/2+\eta,\ \ \ \text{ a.s. on }\ \{M_n>z-\epsilon\}.
    \end{equation}
    If $\liminf M_n\geq z$, the condition $M_n>z-\epsilon $ is satisfied for all sufficiently large $n$. Therefore, for sufficiently large $n$, $Z^+_{z',n}$ stochastically dominates a simple (biased) random walk $X_n$ with probability of moving to the right equal to $1/2+\eta$. Such an upward-biased random walk escapes to $+\infty$ with probability $1$, therefore the same is true for $Z^+_{z',n}$, implying that $M_n\geq z'$ for all sufficiently large $n$. This shows that $\liminf M_n\geq z'$ and concludes the proof.
    \item \underline{For any $z\in (L,U)$, $\Pr{M_n=z\text{ for all }n\geq N\mid M_N=z}>0$}. Fix some $z\in (L,U)$ and recall the definition of $Z^+_{z,n}$ and $Z^-_{z,n}$ from \cref{defRandomWalks}. Observe that $M_n=z$ implies $Z^+_{z,n}\geq 0$ and $Z^-_{z,n}\geq 0$. Conversely, if $Z^+_{z,n}>0$ and $Z^-_{z,n}>0$, then $M_n=z$.

    Let $\tau=\inf\,\{n>N:M_n\neq z\}$. Conditional on the event $M_N=z$, for $N\leq n\leq \tau$, the processes $Z^+_{z,n}$ and $Z^-_{z,n}$ each perform a nearest-neighbor random walk on the integers, with probability of moving to the right equal to $q^+_z=\Pr{R_i\geq z\mid M_{i-1}=z}$ and $q^-_z=\Pr{R_i\leq z\mid M_{i-1}=z}$, respectively. More precisely, conditional on the event $M_N=z$, these processes can be coupled with a pair of nearest-neighbor random walks $X^{\pm}_{z,n}\in\Z$ with probabilities of moving to the right equal to $q^{\pm}_z$, such that $Z^{\pm}_{z,n}=X^{\pm}_{z,n-N}$ for $n=N,\ldots ,\tau$. By \cref{lemmaMonotonicity1}ii, 
    $q^+_z$ is strictly decreasing and $q^-_z$ strictly increasing in $z$, hence
    \begin{equation}
    \label{eq27}
    \begin{aligned}
        q^+_z & \geq q^+_{U-\delta}>q^+_{U}=1-\Pr{R_i<U\mid M_n=U}\geq 0.5\ \ \text{ and }\\
        q^-_z & \geq q^-_{L+\delta}>q^-_{L}=1-\Pr{R_i>L\mid M_n=L}\geq 0.5,
    \end{aligned}
    \end{equation}
    where for last inequality on each line we have used \cref{lemmaMonotonicity1} iii.
    Define
    \begin{equation}
        \epsilon = \min\,\left\{2q^+_{U-\delta}-1,2q^-_{L+\delta}-1\right\}>0.
    \end{equation}
    Then, for the drifts of $X^{\pm}_{z,n}$, we have
    \cref{eq27} gives
    \begin{equation}
    \label{eq29}
    \begin{aligned}
        \E{\Delta X^{\pm}_{z,n}}=2q^{\pm}_z-1\geq \epsilon.
    \end{aligned}
    \end{equation}
    Additionally, on $M_N=z$ we have $X^{\pm}_{z,0}=Z^{\pm}_{z,N}\geq 0$. Therefore, \cref{lemma2dRandomWalk} gives that
    \begin{equation}
    \label{eq34}
        \Pr{\forall n>0:\, X^+_{z,n}>0,X^-_{z,n}>0\mid M_N=z}>\rho(\epsilon)>0.
    \end{equation}
    Recall that $\{Z^{\pm}_{z,n}\}_{n\geq N}$ and $\{X^{\pm}_{z,n}\}_{n\geq 0}$ are coupled up to time $n=\tau $. On the event $X^{\pm}_n>0$ for all $n>0$, we have $\tau=\infty$, hence also $Z^{\pm}_{z,n}=X^{\pm}_{z,n-N}$ for all $n\geq N$. Therefore, \cref{eq34} gives
    \begin{equation}
    \label{eq85}
        \Pr{\forall n>N:\, Z^{\pm}_{z,n}>0\mid M_N=z}>\rho(\epsilon).
    \end{equation}

    Because $Z{\pm}>0$ implies $M_n=z$, we further obtain
    \begin{equation}
    \label{eq88}
        \Pr{\forall n>N:\, M_n=z\mid M_N=z}>\rho(\epsilon).
    \end{equation}
    This shows that for every $z\in B_{\delta}$, if $M_n$ visits $z$, there is positive probability that it never moves again. Since $\delta $ was arbitrary, this is true for every $z\in (L,U)$. 
    \item \underline{$M_n$ converges with probability 1}. Let $\tau_k$ denote the $k$-th time the median \textit{moves} and ends up within $B_{\delta}$. More precisely, $\tau_1=\inf \{n\in\N:M_n\in B_{\delta}\}$ and
    \begin{equation}
        \tau_k=\inf\{n\in\N:n>\tau _{k-1}, M_n\neq M_{n-1},M_n\in B_{\delta}\},\ k\geq 2,
    \end{equation}
    with the usual convention that $\tau _k=\infty $ if the corresponding set is empty. Given that every time $M_n$ is in $B_{\delta}$ the probability that it never moves again is at least $\rho(\epsilon)$ (\cref{eq88}), we have
    \begin{equation}
    \begin{aligned}
        \Pr{\tau _{k+1}<\infty \mid \tau _{k}<\infty }\leq 1-\rho(\epsilon).
    \end{aligned}
    \end{equation}
    We obtain recursively that
    \begin{equation}
    \begin{aligned}
        \Pr{\tau _{k+1}<\infty}\leq [1-\rho(\epsilon)]^k
    \end{aligned}
    \end{equation}
    Summing over $k,$ we get $\sum_{k\in\N}\Pr{\tau _{k+1}<\infty}<\infty $, hence by the Borel-Cantelli lemma, only finitely many of the events $\{\tau_k<\infty \}$ may occur. In other words, $M_n$ does not move and end up inside $B_{\delta }$ infinitely many times. We distinguish two cases:
    \begin{itemize}
        \item There exists some $\delta$ such that $M_n\in B_{\delta}$ infinitely often. Because $M_n$ cannot \textit{move} and land in $B_{\delta}$ infinitely often, we conclude that $M_n$ remains constant for sufficiently large $n$, hence it converges to some $z\in B_{\delta}$.
        
        \item For each $\delta>0$, $M_n\in B_{\delta}$ only finitely often. By the first part of this proof, we also have that $M_n\in [0,L-\delta )\cup (U+\delta ,1]$ only finitely often, therefore we get that for sufficiently large $n$, $M_n\in [L-\delta ,L+\delta]$ or $M_n\in [U-\delta ,U+\delta]$. Because this is true for any $\delta>0$, the only possible accumulation points of the sequence $M_n$ are $L$ and $U$. The proof will be complete if we show that $M_n$ cannot jump between $[L-\delta ,L+\delta]$ and $[U-\delta ,U+\delta]$ for arbitrarily large $n$ (and small $\delta $).

        Without loss of generality, assume that $L$ is an accumulation point (otherwise $U$ is the unique accumulation point and hence the limit), that is, for any $\delta >0$, $M_n$ visits $(L-\delta ,L+\delta)$ infinitely often. Let $m=\max\{f(L,r_i):r_i\in[0,1]\}$. We will show that $m<U$.

        If $m<U$, then by continuity of $f$, for sufficiently small $\delta $ we have that $\sup\{f(x,r_i):x\in(L-\delta, L+\delta),r_i\in[0,1]\}<U-\delta $. In other words, if $M_{i-1}$ is $\delta $-close to $L$, the agent cannot give a response $\delta $-close to $U$ or larger. Consequently, the empirical median cannot jump from $(L-\delta ,L+\delta)$ to $(U-\delta ,U+\delta)$.
        
        On the other hand, if $m\geq U$, then by continuity of $f$ and the fact that $f(L,L)=L$, the intermediate value theorem guarantees that there exists some $s\in [0,1]$ such that $f(L,s)=(L+U)/2$. Again by continuity of $f$, we can find $\delta >0$ such that $f(x,r_i)\in B_{\delta}=(L+\delta,U-\delta)$ whenever $x\in (L-\delta,L+\delta)$ and $r_i\in (s-\delta ,s+\delta)$. Therefore, for any $x\in (L-\delta,L+\delta)$,
        \begin{equation}
        \begin{aligned}
            \Pr{R_i\in B_{\delta}\mid M_{i-1}=x}
             & \geq (1-c)\cdot \Pr{f(x,r_i)\in B_{\delta}}\\
            & \geq (1-c)\cdot \Pr{r_i\in (s-\delta,s+\delta)},\ \ \text{ a.s.}
        \end{aligned}
        \end{equation}
        Because $r_i$ has full support, the latter quantity is positive. This shows that whenever the empirical median $M_{i-1}$ lies in a $\delta$-neighborhood of $L$, there is positive and bounded away from zero probability that $R_i$ takes a value in $(L+\delta ,U-\delta )$. Because we are assuming that $L$ is an accumulation point (of $M_n$), this condition will occur infinitely often, and at each such occurrence the probability of $R_i\in B_{\delta}$, given the history, is bounded below by the same constant. Hence $R_i\in B_{\delta }$ infinitely often almost surely. Once there are at least two such cases, any empirical median $M_n=\med{R_1,\ldots ,R_n}$ cannot jump from below $L+\delta $ to above $U-\delta$.
        

    \end{itemize}
    \end{itemize}
\end{proof}

\newpage





\newpage
\subsection{Replication of the original qualitative result in Simoiu et al. (2019)}
\label{sec:replication}

In this section, we replicate key parts of the analysis of \cite{simoiu2019studying} and extend it in two ways. First, we examine performance across domains with different levels of social influence, as quantified by the copying parameter $c$. Second, we assess the statistical significance of the observed differences using Welch's t-tests. Overall, the historical median condition performs significantly worse than the control condition, with the difference in mean percentile score yielding a p-value of $3.6\times 10^{-3}$. Furthermore, the performance gap between tasks with accurate and inaccurate initial estimates is highly significant ($p = 1.57 \times 10^{-19}$). Finally, we find a statistically significant difference between tasks with low and high copying probabilities ($p = 2.75 \times 10^{-4}$), showing that increased copying is associated with worse relative performance in settings with social influence.

\begin{figure} [htbp!]
    \centering
    \includegraphics[width=0.78\linewidth]{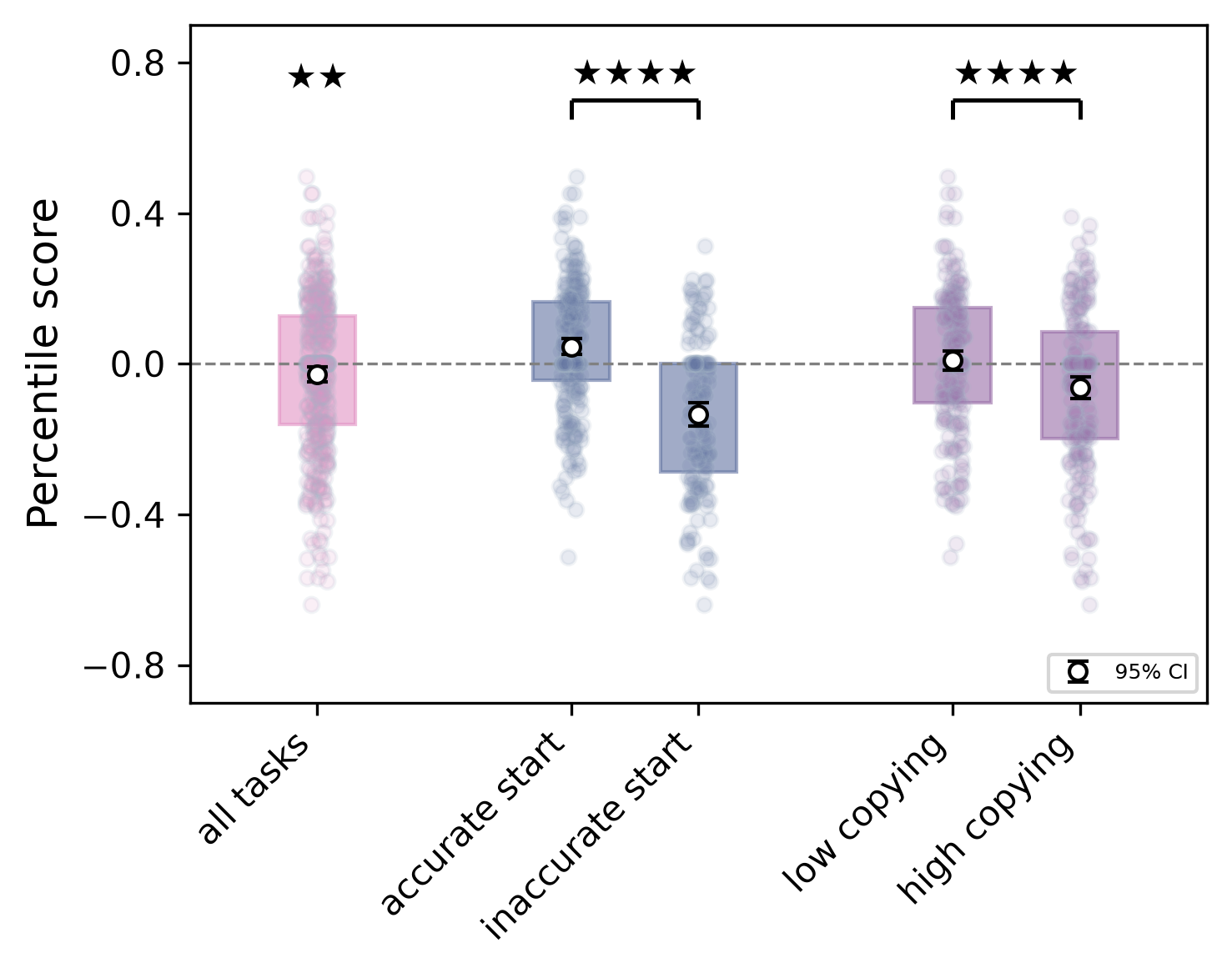}
    \caption{Task-level differences in percentile scores, calculated as Social influence -- Control. Positive (negative) values indicate that the Social influence condition outperforms (underperforms) the Control condition. Error bars indicate 95\% confidence intervals and boxes indicate 25th-75th interquantile range.
    The pink boxplot (left-most) shows all tasks. The blue boxplots (middle) group tasks by the accuracy of the first three participants in the Social influence condition. Starts are classified as accurate if initial accuracy is higher than 50\% (231 tasks) and inaccurate otherwise (168 tasks). The purple boxplots (right-most) group tasks by their estimated copying parameter $c$. Tasks with $c$ above the across-task median of $0.3$ are classified as high copying, and vice versa.
    }
    \label{fig:replication}
\end{figure}

\newpage
\subsection{Contrasting the performance of different aggregation metrics}
\label{sec:appenix_diff_aggregators}

In this section we present results on the performance of different aggregation metrics in the control condition as a function of the skewness of the response distribution in terms of the percentile score achieved. The performance of the mean is very sensitive to the skewness of the response distribution, while the performance of the median is not affected by skewness. The geometric mean is less vulnerable than the mean, but its performance is still substantially affected by distribution skewness. Similarly to the control condition, performance in the social influence condition of the experiment, where the median was used to convey social information, remained largely unaffected by skewness. 

\begin{figure} [htbp!]
    \centering
    \includegraphics[width=1\linewidth]{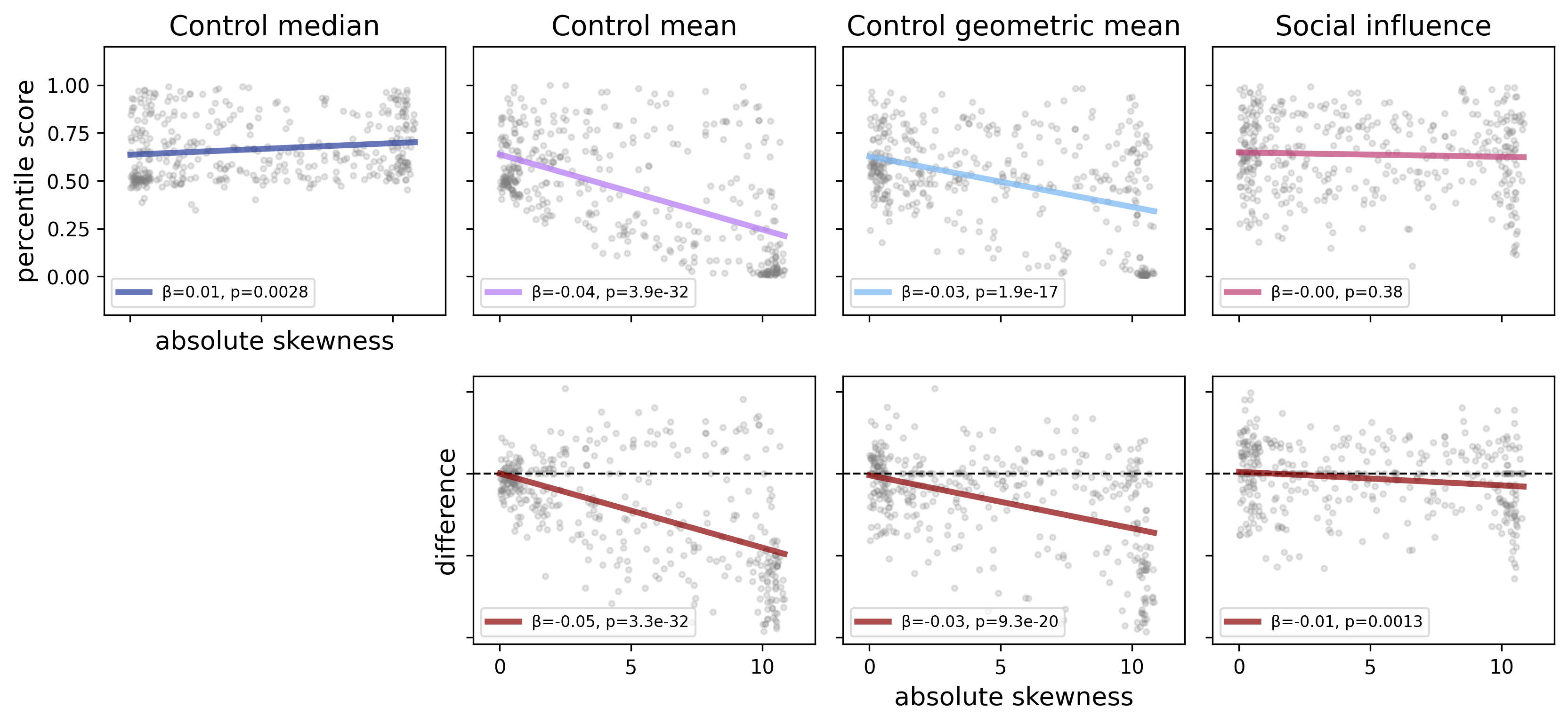}
    \caption{The performance (percentile score) of the control median compared with the control mean (2nd column), the control geometric mean (3rd column), and the social influence median (rightmost column), as a function of the skewness of the control response distribution for each task. Each dot on the bottom panel represents the difference between the percentile score of the column condition and that of the control median (condition -- control). Performance of the mean and geometric mean degrades markedly as skewness increases, whereas the median (in both conditions) is largely unaffected. Overall, the control median performs best across all settings, with a particularly strong advantage under high skewness.}
    \label{fig:skewness_full}
\end{figure}

\newpage
\subsection{Comparing the performance of the geometric mean and social influence median with the median in the control condition}

To better understand when the control median offers an advantage over alternative aggregation methods, we compare performance across methods at the task and domain level. For each of the 20 domains (ordered by the average copying rate $c$), we report their percentile scores and differences from the control median, with individual dots representing tasks and the lower panel summarizing the corresponding pairwise differences. We first contrast the control median with the control geometric mean, and then compare the median in the control condition with the median under social influence, to assess how copying intensity shapes relative performance.

\begin{figure} [htbp!]
    \centering
    \includegraphics[width=1\linewidth]{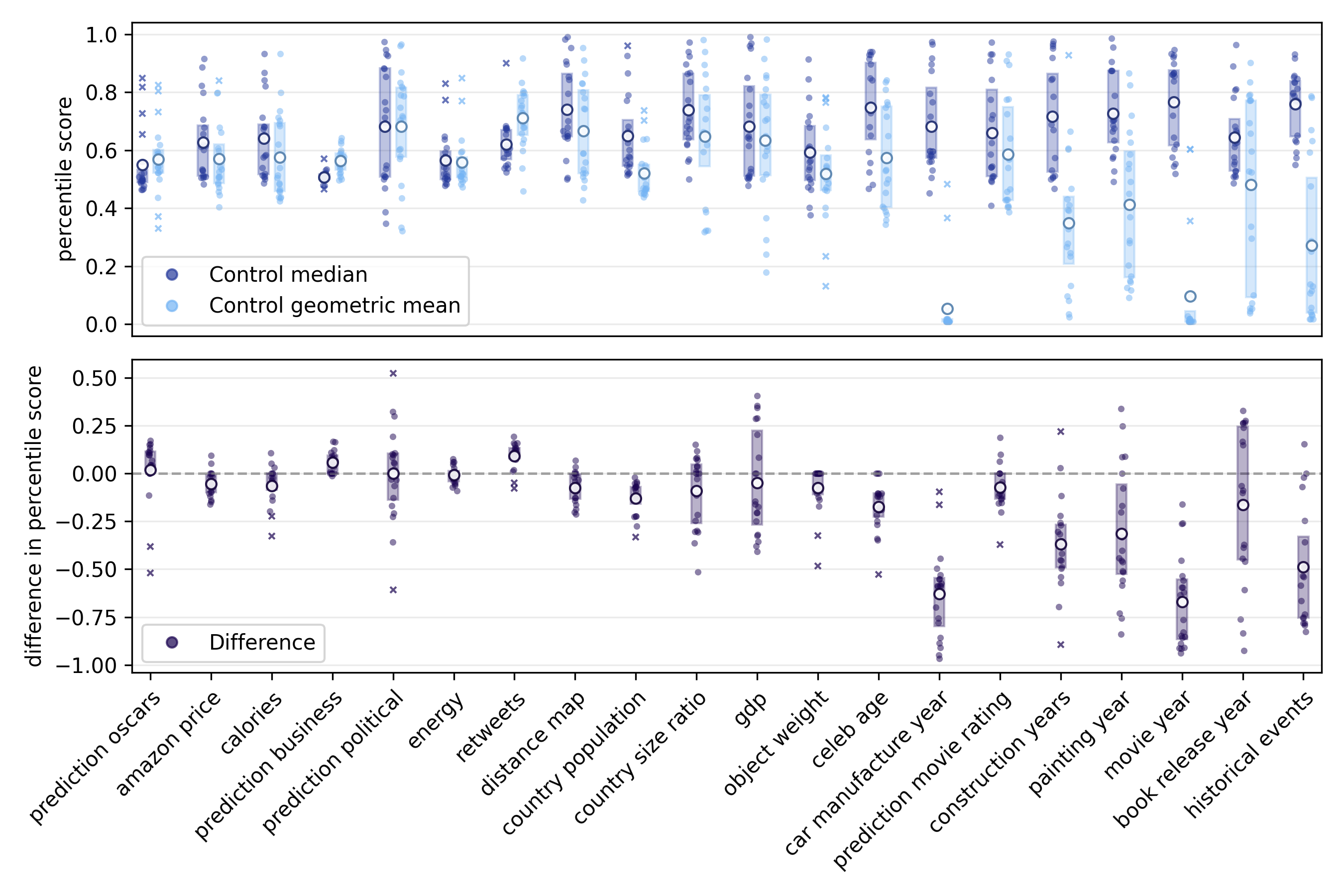}
    \caption{domain- and task-level percentile scores comparing the control median to the control geometric mean (dots = tasks; bottom panel = geometric mean minus median). The average performance of the geometric mean is higher than the performance of the control median only in 3 domains and in 105 (26.3\%) tasks. Both of them have a bounded response interval as they quiz the likelihood of an event that necessarily lies in [0,1].
    }
    \label{fig:control_median_vs_gmean}
\end{figure}

\newpage


\begin{figure} [htbp!]
    \centering
    \includegraphics[width=1\linewidth]{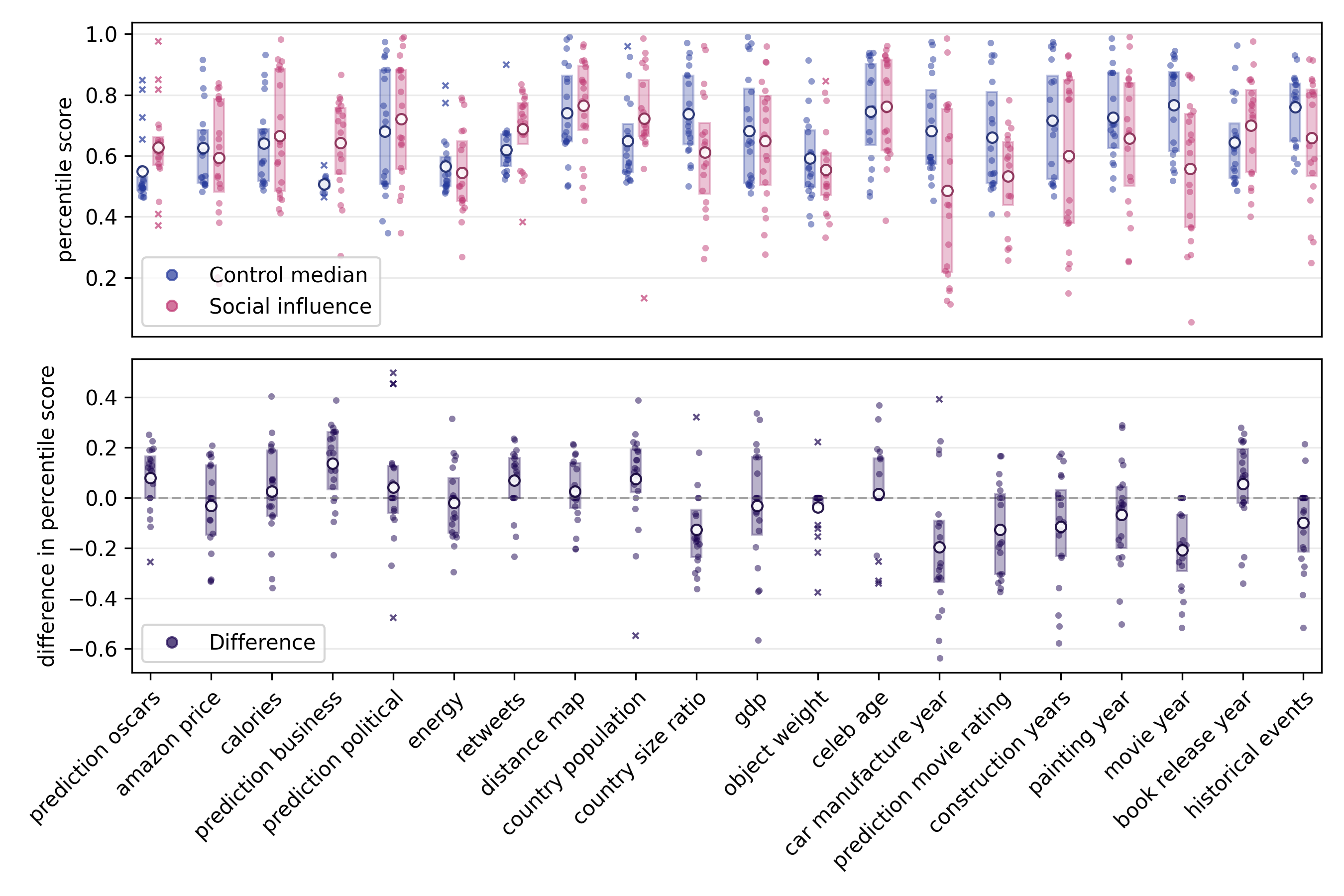}
    \caption{domain- and task-level percentile scores comparing the social-influence median to the control median (dots = tasks; bottom panel = social influence minus control). The average performance of the median under social influence is higher than the performance of the control median in 9 out of the 20 domains and in 151 (37.8\%) tasks. Their relative scores (social influence - control) get progressively worse as copying rate $c$ increases (that is a statistically significant correlation as established in section \ref{sec:main_result}). Also, percentile scores in the historical median condition have a large span within each domain (especially as $c$ increases), indicating that the method produces larger variance of outcomes.
    }
    \label{fig:control_median_vs_consensus}
\end{figure}

\newpage

\subsection{Sensitivity tests}
\label{sec:sensitivity}

\subsubsection{Task-level regression}\label{sec:sensitivity_task}
As an additional robustness check to empirically validate our first hypothesis, we fit an ordinary least squares (OLS) regression using all 399 individual tasks. We regress the difference in percentile scores (Social influence minus Control) on the task’s estimated probability of copying \(c\), giving each task equal weight. We test whether the slope differs from zero using a two-sided Student’s \(t\)-test with conventional OLS standard errors and \(399-2=397\) degrees of freedom.
This allows us to exploit variation across all 399 tasks, but introduces greater noise, partly because task-level copying probabilities are estimated less precisely than domain-level averages. Hypothesis one is also supported when all the tasks are used in the regression, but the directional coefficient is smaller compared to when the domains were used (see Figure \ref{fig:WOC_task_vs_domain} below). Despite the increased variability,  the estimated relationship remains statistically significant, providing further support for our main hypothesis. 

\begin{figure} [htbp!]
    \centering
    \includegraphics[width=1\linewidth]{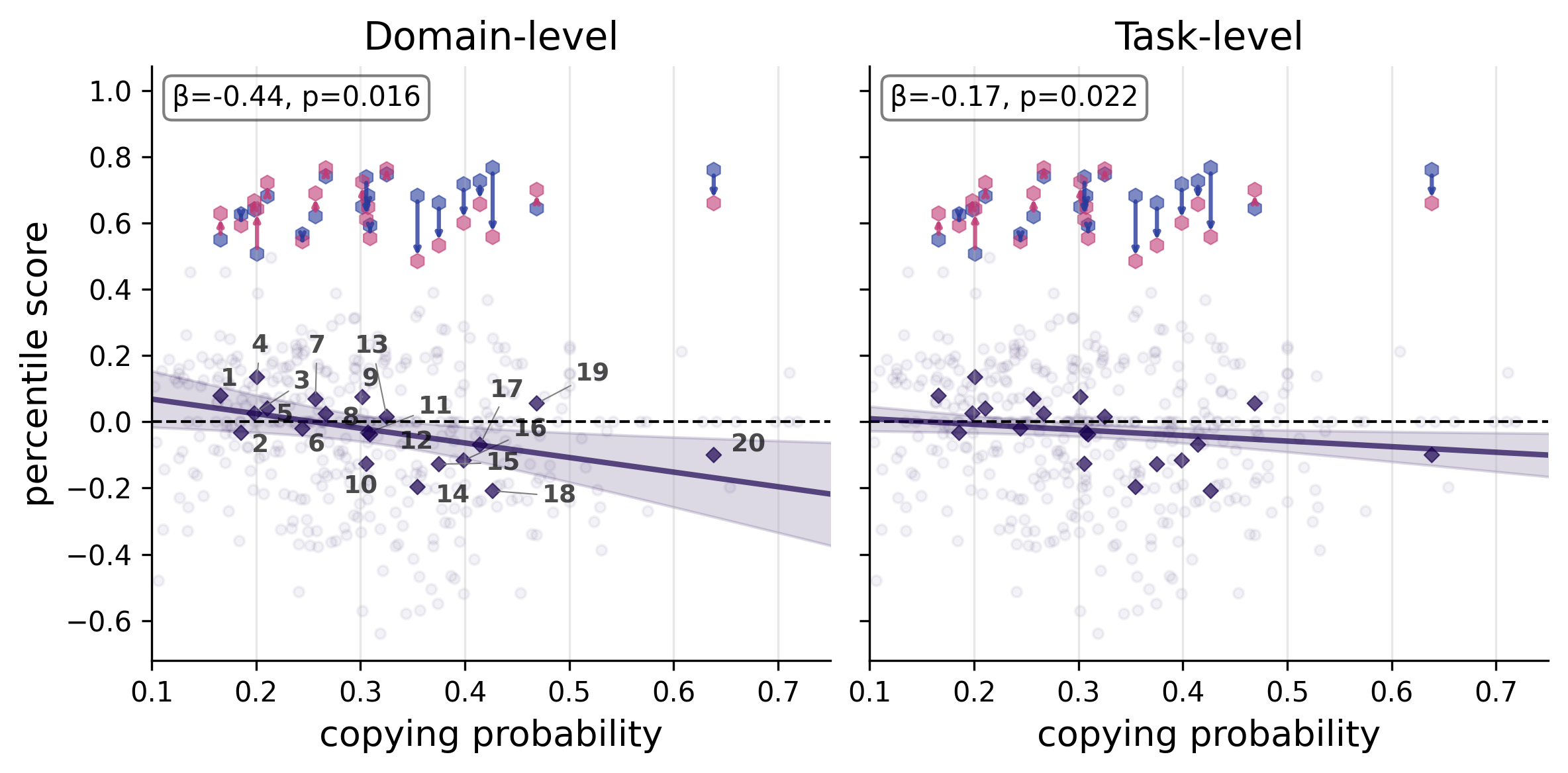}
    \caption{Crowd performance and the effect of social influence as a function of the estimated probability of copying $c$. In both panels, blue and pink markers show the mean percentile scores for each domain in the Control and Social influence conditions, respectively, plotted at the domain's mean $c$. Arrows point from Control to Social influence and are colored blue when Control scores higher than (outperforms) the Social influence and pink otherwise. Dark purple diamonds show the difference between the two domain means (Social influence minus Control), and faint points show the corresponding differences for individual tasks. Solid lines show WLS fits of the score difference against $c$, using domain averages in the left panel and all 399 individual tasks in the right panel. All markers are the same between panels, the only element changing is the WLS fit. Domains are ordered in increasing average $c$. The text-box in each plot reports the estimated regression slope $\beta$ and its $p$-value ($\beta=-0.44$, $p=0.016$ at the domain level and $\beta=-0.17$, $p=0.022$ at the task level).}
    \label{fig:WOC_task_vs_domain}
\end{figure}

\newpage

\subsubsection{Inferring copying probability c}\label{sec:sensitivity_c}

\paragraph{Removing tasks where a large portion of individuals knows the truth}

A potential limitation in our approach is that our approach for estimating parameter c is relatively crude and may conflate knowing the correct response with copying the current median. To address this criticism, we conduct an additional  analysis to assess whether the observed relationship between copying probability and performance in the social influence condition is driven by a potential overestimation of the copying parameter $c$. To this end, we used the control condition to identify tasks in which the correct answer is reported in high frequency. In these settings, our assumption of a continuous latent response distribution was violated, and a genuine agreement on the correct answer might have been incorrectly attributed to copying inflating the estimates of $c$. To assess the robustness of our findings, we progressively exclude tasks for which more than a proportion $p$ of control participants know the exact correct answer exceeds a threshold $t$, for $t$ = $0$, $1\%$ and $10\%$. We then re-estimate the copying parameter and repeat the regression analysis for each value of $t$. The results indicate that correcting for this potential source of overestimation strengthens the observed relationship, with the estimated effect becoming even more pronounced. This suggests that there was a potential interference of people knowing the correct response and the results reported in the main text, but this only attenuated the magnitude of the result. 


\begin{table}[htpb!]
  \centering
  \caption{Sensitivity of the association between estimated copying probability and performance in the social influence condition to the exclusion of tasks for which the estimated probability of independently reporting the exact correct answer exceeds threshold \(t\). The Tasks column gives the number of tasks retained at each threshold. All domain-level and task-level coefficients are statistically significant at the 5\% level. The domain-level coefficient \(\beta\) becomes consistently more negative as \(t\) decreases, making the association stronger.}
  \label{tab:threshold-results}
  \begin{tabular}{
    r
    S[table-format=1.4, table-number-alignment=right]
    S[table-format=3.0]
    *{2}{S[table-format=-1.4]}
    *{2}{S[table-format=1.4]}
  }
    \toprule
    & & \multicolumn{2}{c}{Coefficient (\(\beta\))}
      & \multicolumn{2}{c}{\(p\)-value} \\
    \cmidrule(lr){3-4} \cmidrule(lr){5-6}
    {Threshold (\%)} & {Retained Tasks} & {Domain-level} & {Task-level}
                & {Domain-level} & {Task-level} \\
    \midrule
    10 & 333 & -0.592 & -0.238 & 0.0201 & 0.019 \\
    1 & 197 & -0.910 & -0.296 & 0.0056 & 0.027 \\
    0 & 147 & -1.170 & -0.320 & 0.0020 & 0.043 \\
    \bottomrule
  \end{tabular}
\end{table}

\paragraph{Frequency-based method}

To further assess the sensitivity of the estimated copying probability \(c\) to coincidental agreement with the historical median, we applied a frequency-based adjustment using responses from the Control condition. For each task, we identified apparent copying events as responses equal to the preceding running median, excluding the first three responses as the corresponding participants did not receive any social signal. For a target value \(v\), we calculated its empirical frequency \(f_{\mathrm{Control}}(v)\) among Control responses and discounted the number of apparent copying events involving that value by this proportion. Specifically, if \(N_{\mathrm{copy}}(v)\) denotes the number of such events and \(N\) is the total number of responses in the Social influence condition, the adjustment subtracts \(f_{\mathrm{Control}}(v)N_{\mathrm{copy}}(v)/(N-3)\) from the estimated copying probability. We applied this correction cumulatively to the correct answer, the control response mode, and the final historical median, counting each distinct target value only once when these coincided. We then averaged the adjusted task-level estimates within domains and repeated the regression of the domain-level Social influence – Control score difference on copying probability. This analysis examines whether the association depends on classifying agreements at commonly occurring values as copying. It is a sensitivity adjustment rather than an identification of individual copying decisions, because the Control frequency provides a proxy for the propensity to select a value independently.

\begin{figure} [htbp!]
    \centering
    \includegraphics[width=1\linewidth]{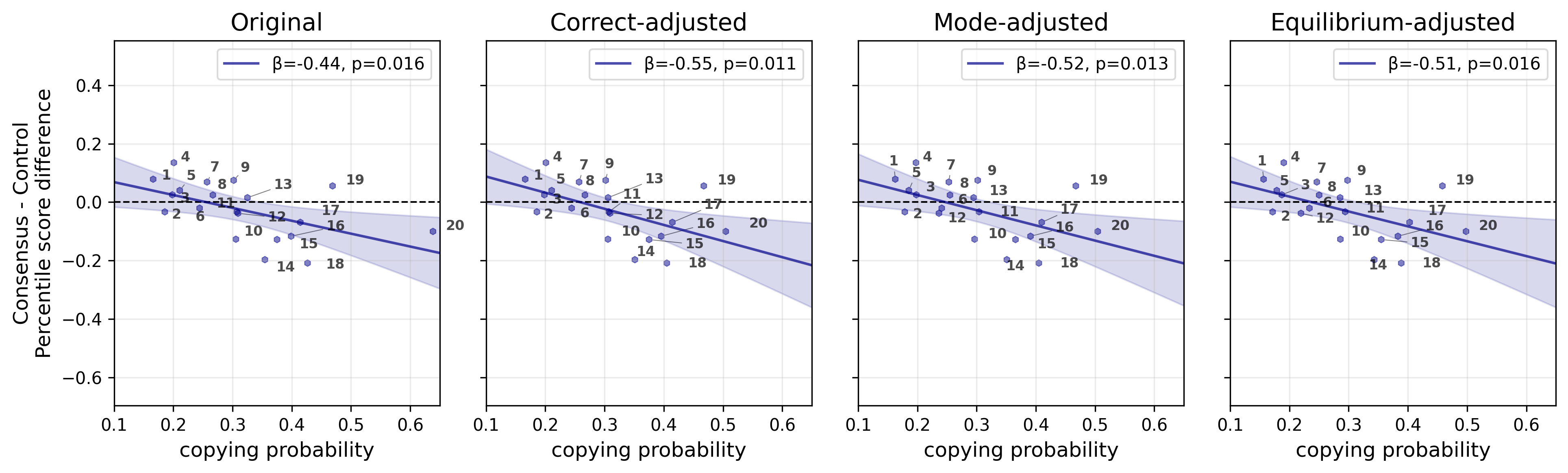}
    \caption{Sensitivity of the association between copying probability and the Social influence -- Control percentile score difference to sequential adjustments for coincidental agreement with the historical median. From left to right, panels show the original copying estimates and cumulative corrections for agreement at the correct answer, the Control response mode, and the final median of the Social influence condition. At each stage, the apparent copying count for the target value is reduced by its empirical frequency in the Control condition; coinciding target values are counted only once. Points represent domain means, with domain identifiers retained across panels. Solid lines show WLS regressions, with each domain weighted by its number of tasks; shaded bands indicate pointwise 95\% confidence intervals for the fitted mean. The estimated slopes are $\hat\beta=-0.44$ ($p=0.016$) for the original estimates, $-0.55$ ($p=0.011$) after the correct-answer adjustment, $-0.52$ ($p=0.013$) after the additional mode adjustment, and $-0.51$ ($p=0.016$) after the additional final-median adjustment. Across all corrections, the association remains negative and statistically significant, with adjusted slopes larger in absolute magnitude than the original estimate.}
    \label{fig:c_sensitivity_independent}
\end{figure}

\newpage

\subsubsection{Leaving one domain out}\label{sec:sensitivity_leave1out}

\begin{figure} [htbp!]
    \centering
    \includegraphics[width=1\linewidth]{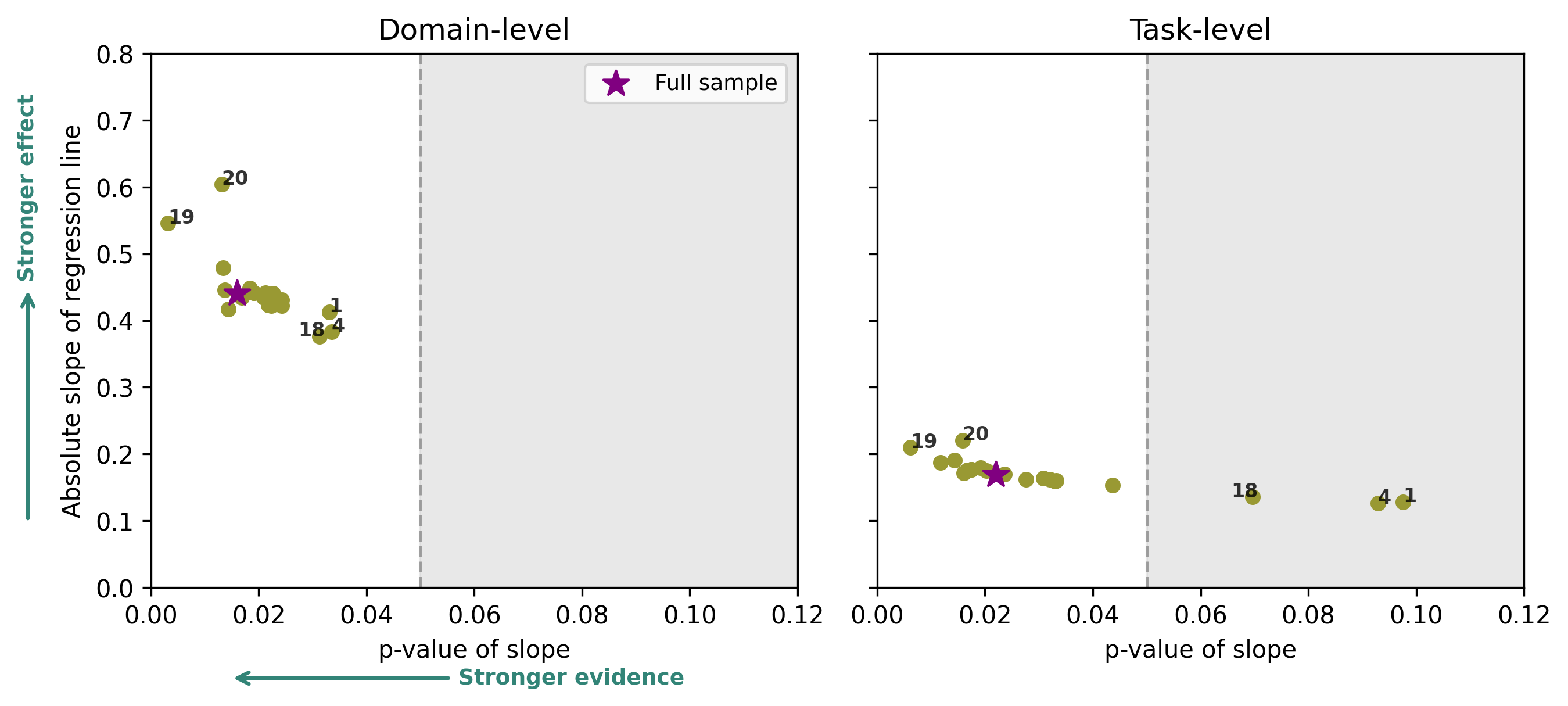}
    \caption{Leave-one-domain-out sensitivity analysis. The figure shows the estimated regression slopes and associated \(p\)-values for the task-level and domain-level regressions after excluding each of the 20 domains in turn. Stars indicate the corresponding full-sample estimates. The results remain qualitatively consistent across exclusions at both levels.}
    \label{fig:leave_one_domain_out}
\end{figure}

To assess whether our findings are driven by any particular domain, we repeat the regression analysis 20 times at both the task and the domain level, excluding one domain at a time. For each iteration, we re-estimate the regression slope and its associated p-value and compare them with the full-sample estimates (star sign in Fig. \ref{fig:leave_one_domain_out}). Both the domain and the task level results remain qualitatively robust across these exclusions, suggesting that the observed relationship is not driven by any single domain, but rather the different domains/tasks appear to have a balanced effect on the overall results.

\newpage

\subsubsection{Additional measures for evaluating the wisdom of the crowd with social influence} \label{sec:sensitivity_additional_metrics}

In the main text, we evaluate collective performance using percentile scores, which provide a scale-free measure that is comparable across tasks with different units and ranges. Here, we complement this analysis with standard error-based metrics computed on normalized responses: the mean absolute error divided by the control standard deviation ($\mathrm{MAE}/\sigma$) and the root mean squared error of the same normalized quantity ($\mathrm{RMSE}(\mathrm{AE}/\sigma)$). These measures capture absolute deviations from the correct answer while accounting for task-specific dispersion, allowing us to verify that the patterns observed with percentile scores are consistent under alternative, more conventional accuracy metrics. The qualitative dependence on the copying rate $c$ matches what we observe with percentile scores, indicating that our conclusions are robust to the choice of performance metric.

\begin{figure} [htbp!]
    \centering
    \includegraphics[width=0.75\linewidth]{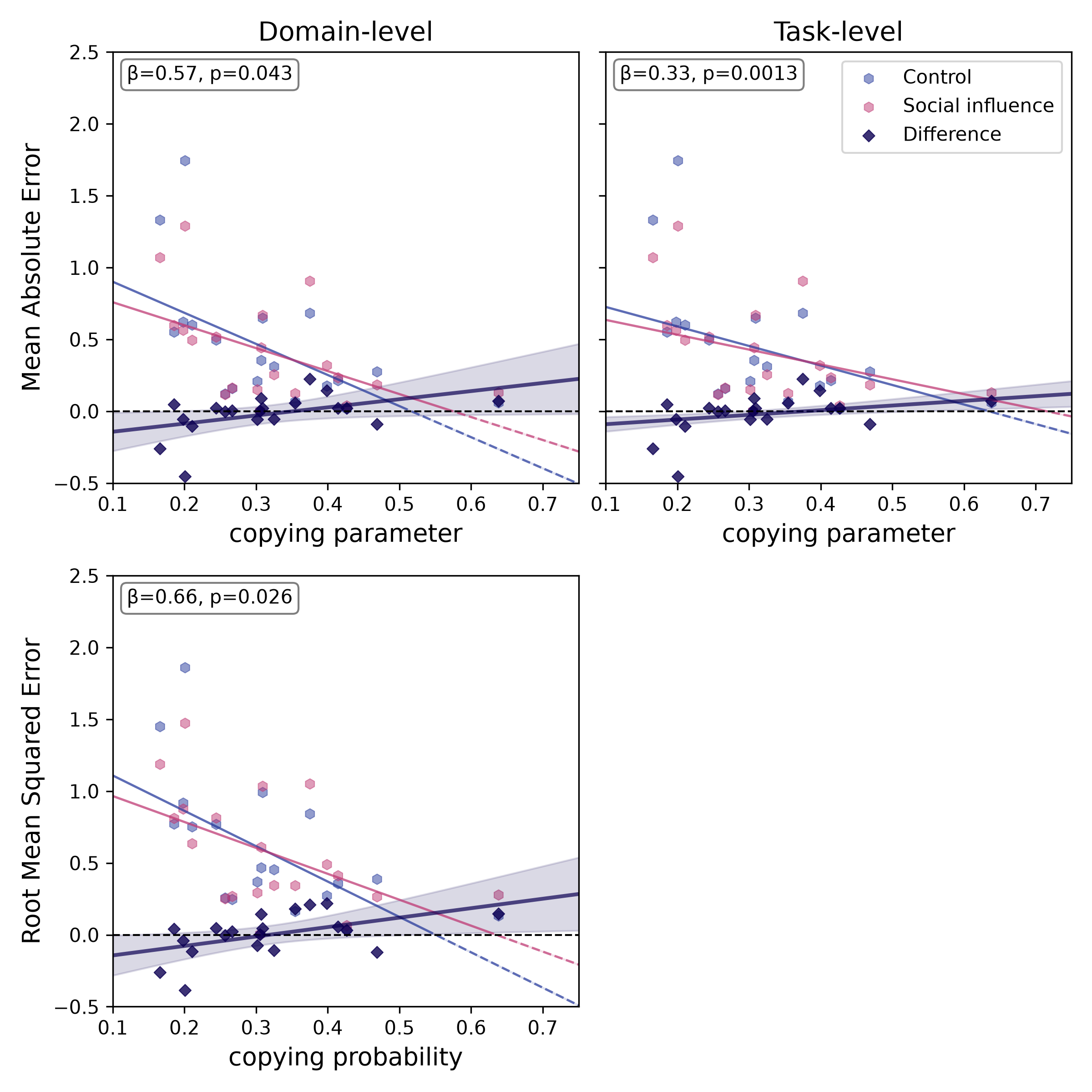}
    \caption{Normalized error-based performance of the median as a function of the copying rate $c$. (Left) Domain markers display the average $\mathrm{AE}/\sigma$ of the tasks within the respective domain. (Right) Domain markers display the rooted average $(\mathrm{AE}/\sigma)^2$. Bottom right panel is missing because it is identical to the top right, as RMSE per task is equal to MAE. Statistical significance is assessed via regression of each metric on $c$ and the produced $p$ values are all below 0.05.}
    \label{fig:WOC_metrics}
\end{figure}



\newpage

\newpage

\subsection{Statistical methods for testing Hypothesis 3}
\label{sec:sensitivity_init_accuracy}

The association between percentile scores and copying parameter in each experimental condition is computed using Weighted Least Squares (WLS) regression separately in every bin, see Fig.\ref{fig:WOC_accurate_starts}. In this case, we cannot directly compare the discrepancy between the Control and the Social influence condition per bin, because only 137 (12, 70 and 55, respectively) belong in the same bin in both conditions.

For this reason we implemented a more sophisticated statistical analysis for comparing the resulting slopes. 
For each domain and condition, we averaged the final percentile scores of the medians and the copying probabilities over the tasks retained in that bin. Each domain--condition mean was weighted by its own retained-task count. A domain with no retained
tasks in a condition contributed no observation for that condition.

Within each bin \(b\), we fitted the pooled weighted least-squares model
\[
\overline{Y}_{dkb}
= \alpha_b + \gamma_b I_k + \beta_b \overline{c}_{dkb}
  + \delta_b \overline{c}_{dkb} I_k + \varepsilon_{dkb},
\]
where \(d\) indexes domains, \(k\) indexes conditions, and \(I_k\)
equals one for HM and zero for Control. The model allows the conditions
to have different intercepts and slopes. The interaction coefficient
\(\delta_b = \beta_{\mathrm{HM},b} - \beta_{\mathrm{Control},b}\)
is the difference between the HM and Control slopes.

In each bin, we tested \(H_0\colon \delta_b \geq 0\) against
\(H_1\colon \delta_b < 0\) using a lower-tail Student \(t\)-test with
the conventional WLS standard error and \(N_b - 4\) residual degrees
of freedom, where \(N_b\) is the number of domain--condition observations
in the bin. This test assumes independent errors with variances
inversely proportional to the retained-task weights.

At the 0.05 level, the HM slope was significantly lower than the
Control slope in the low and intermediate starting-accuracy bins
(one-sided \(p=0.041\) and \(p=0.012\), respectively). In the high
starting-accuracy bin, the test yielded \(p=0.419\)\footnote{Two-sided p-values were $0.083$, $0.024$ and $0.838$ respectively.}.

\newpage

\subsection{A peek into the results from entire domains}

\label{sec:theory_predictions}

\begin{figure*} [htbp!]
    \centering
    \includegraphics[width=1\linewidth]{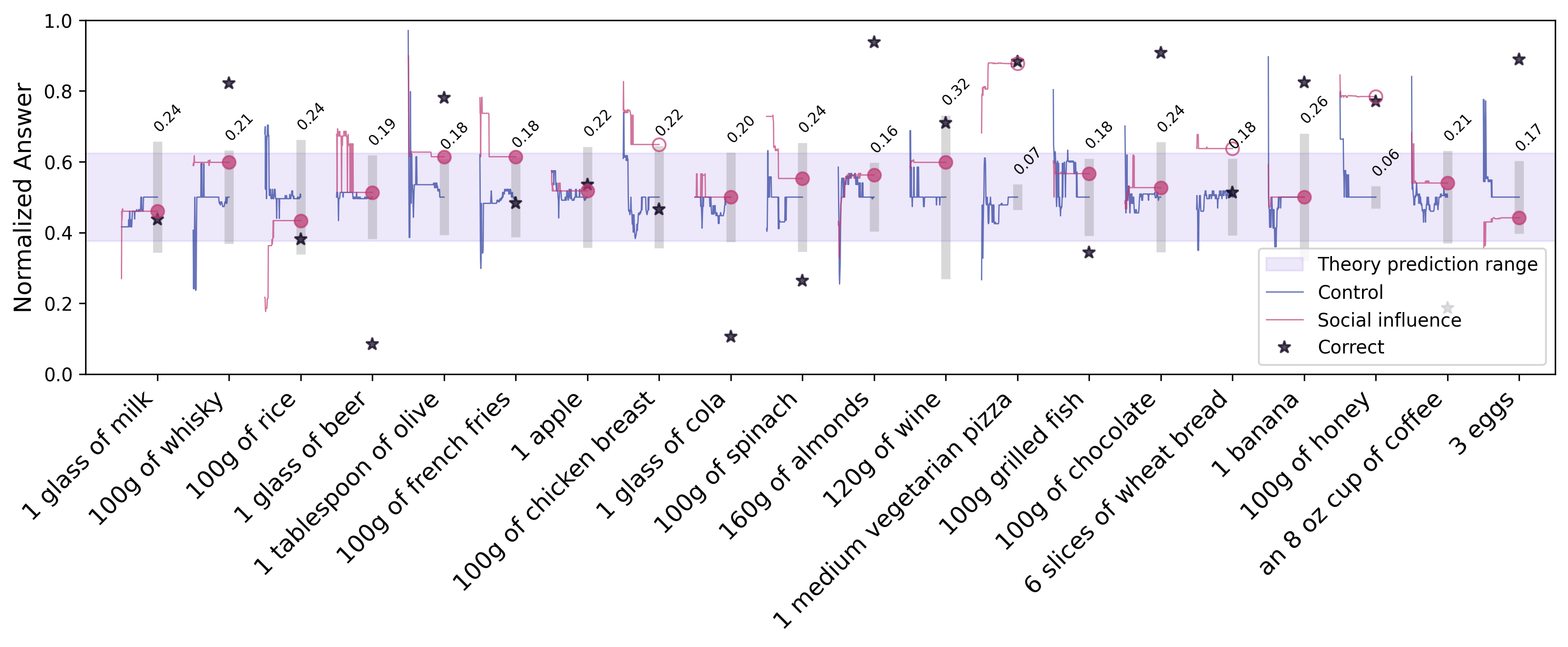}
    \caption{The dynamics in all the questions from a single domain. Y-axis is the percentile rank from the control-condition distribution. The pink line represents the evolution of the median in the historical median condition of the experiment and the blue line the evolution of the median in the control. Gray vertical lines represent the predicted interval using a task-specific $c$, whereas the shaded purple region is the predicted interval using the average $c$ of the whole domain. In particular the \textit{calories} domain has an average $c=0.2$, which corresponds to an (L, U) interval of length $0.25$ (in percentile distance) centered around 0.5. } 
    \label{fig:intervals_calories}
\end{figure*}

In this section, we present the predicted intervals in all 20 domains, and the eventual outcomes for all tasks belonging in them. In addition, we present the exact social dynamics observed in one of the domains (calories, see Figure \ref{fig:intervals_calories}). Because answer ranges vary substantially across tasks and some tasks include isolated responses far outside the main cluster, we normalize each value by its percentile rank computed from the task-specific control distribution, so the results are reported as normalized response over the control distribution. 

\begin{figure*} [htbp!]
    \centering
    \includegraphics[width=1\linewidth]{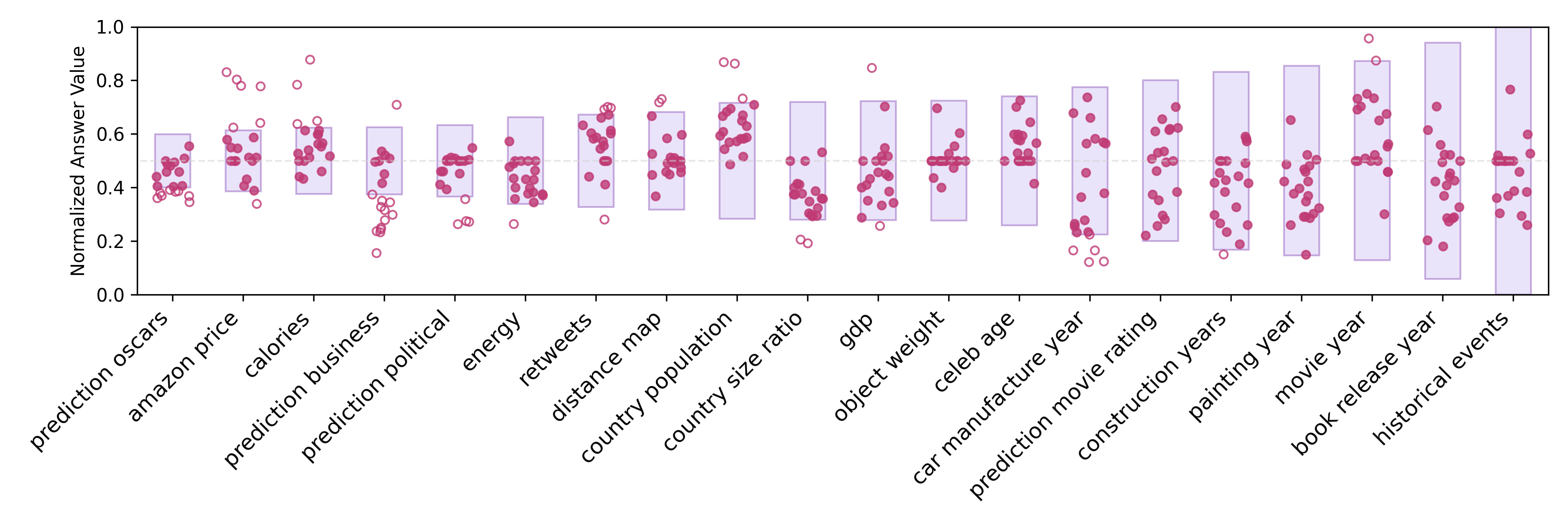}
    \caption{Predicted intervals across all domains, expressed as percentiles of the control distribution of each task. Every domain has one point per task with a y-value equal to the final median of the Social influence condition of the corresponding task. The purple boxes are the equilibrium intervals predicted by our theory, with a length equal to $k = \min \{1, \frac{c}{1-c} \}$, where $c$ is the average copying probability across the respective domain. Domains are ordered by increasing $c$.} 
    \label{fig:intervals}
\end{figure*}

Looking at Figure \ref{fig:intervals}, it becomes visually apparent that domains with a larger estimated value $c$  have a larger variance in terms of the eventual outcomes. In addition, the intervals are generally quite accurate in that (i) most of the answers are contained within them, and (ii) they are rarely larger than what would be required to contain most of the responses.

\newpage

Looking at the calories domain, we can see that the social influence condition converges much faster than the control condition (pink line compared to the blue line). Also, the divergence between the per-domain (purple band) and per-task estimates (grey vertical lines) of the equilibrium region is generally small, which justifies estimating $c$ and the equilibrium region per domain, as a way to reduce estimation noise. Also notice that for many questions the true response lies outside of the band, which indicates that the response distribution can be somewhat biased. For most questions, the median in social influence condition stays within the predicted band or very close to it. For the calories domain there are just two questions where the social influence condition converges clearly outside the band. For both of these questions, the social system converges to the true value. This indicates that for discrete distributions, the modal response might provide an additional equilibrium, something that could be theoretically explored in the future.  

\newpage

\subsection{Fitting $\lambda$}
\label{sec:fitting_lambda}

To retrieve the parameters of the model we fitted the data from the historical median condition into our model. To achieve this goal, we cleared the social influence dataset from answers that copied the previous median. For the rest of the data points we had tuples of the form $(m_t, r_t)$ = (previous median, answer). Fixing $\lambda$, we were able to construct a $\lambda$-control distribution, by assuming that $r_t = \lambda m_t + (1-\lambda)r_t^\lambda$ and solving for $r_t^\lambda$. Finally, we chose the $\lambda$ parameter that minimized the Wasserstein distance between the control and the constructed $\lambda$-control distribution.

\begin{figure} [htbp!]
    \centering
    \includegraphics[width=1\linewidth]{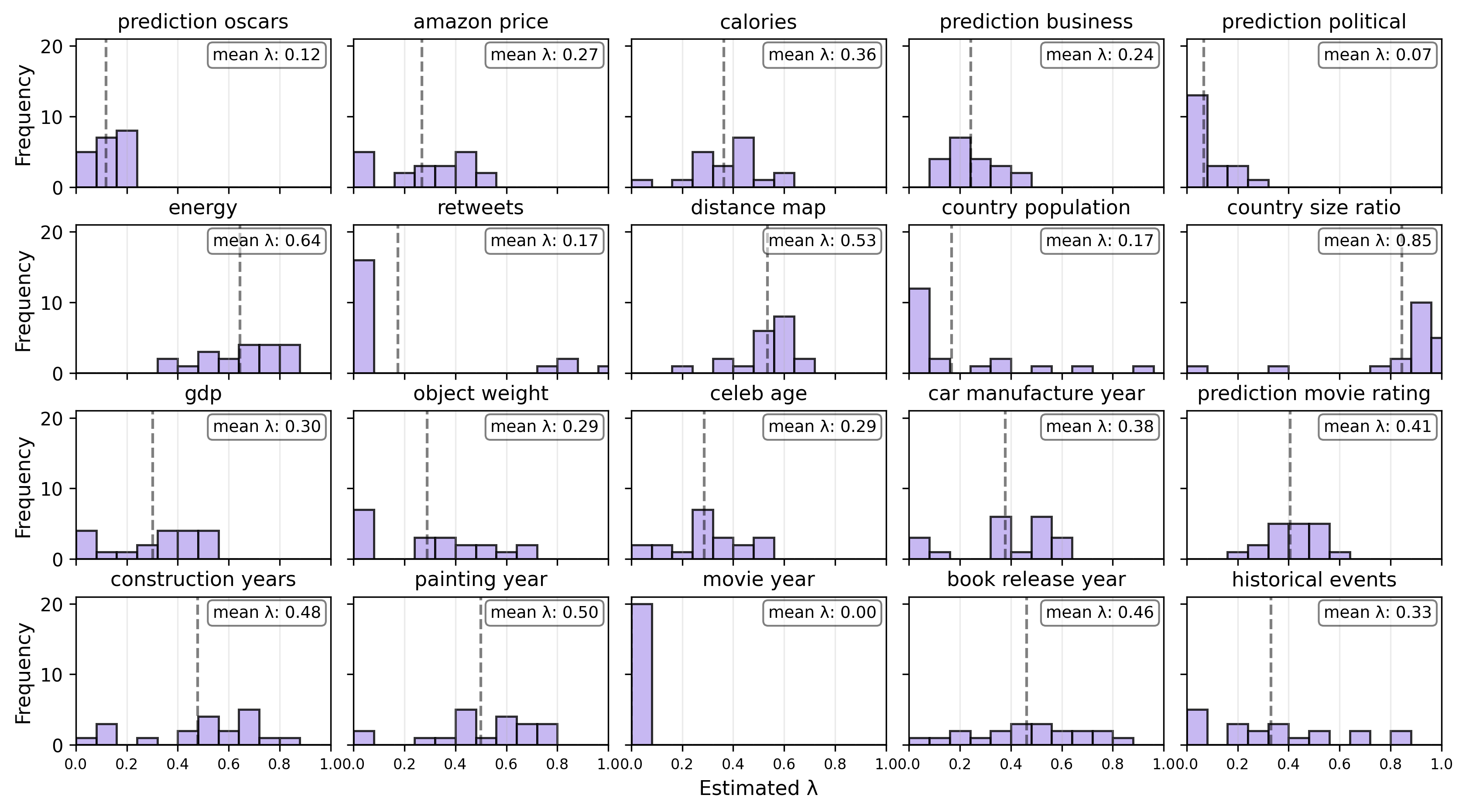}
    \caption{Distribution of the fitted $\lambda$ values in each the 20 domains considered. Each domain included 20 tasks, with the exception of the movie rating domain that included 19. The retrieved $\lambda$ for each task best describes all participants who did not copy. The domains appear in increasing order of the copying parameter $c$.}
    \label{fig:lambda_distribution}
\end{figure}

Although our theoretical results do not depend on the parameter $\lambda$, the approach can be used to retrieve the full behavioral model in other settings, and therefore we report the values that we retrieved using our method, as well as results on the overall stability of the method. We find $\lambda$ varied substantially between settings, ranging from practically 0 in the \emph{movie year} prediction domain to close to 0.85 on average in the \emph{country size ratio} domain. Further, there was some variation in the dispersion of $\lambda$  within a single domain. For example, in the \emph{book release year} domain the retrieved $\lambda$ ranged from 0 to 0.85, whereas in the \emph{Oscar prediction} domain all the estimates fell between 0 and 0.2.

To assess how stable the fitted $\lambda$ values are, we ran a bootstrap test separately for each task. For every task, we performed 1000 bootstrap rounds. In each round, we sampled (with replacement) a set of responses of the same size as the constructed $\lambda$-control distribution and computed Wasserstein distances to the original control distribution. We then defined a bootstrap $p$-value as the fraction of rounds in which the fitted $\lambda$-control distribution was closer to the control distribution than a typical bootstrap resample of the control itself. Intuitively, larger $p$-values indicate that the fitted $\lambda$ produces a distribution that more consistently matches the control distribution under resampling.

\begin{figure} [htbp!]
    \centering
    \includegraphics[width=1\linewidth]{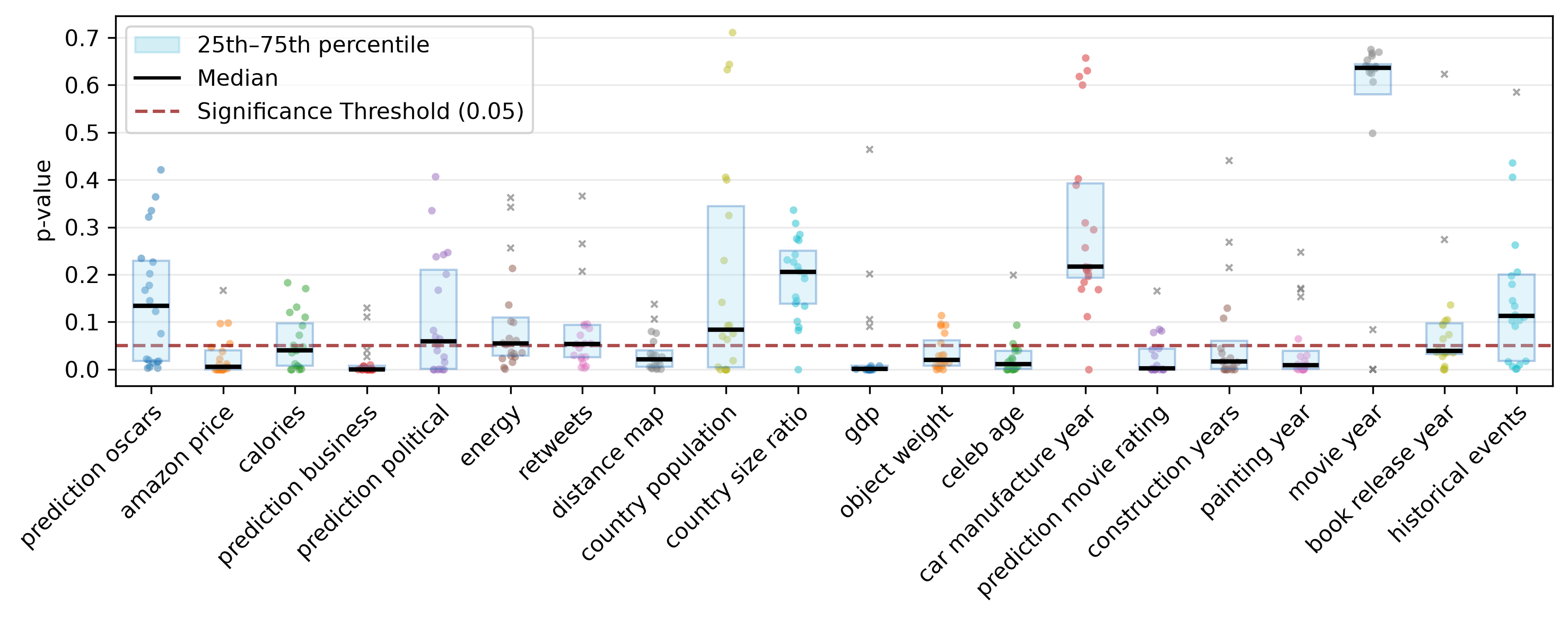}
    \caption{Bootstrapping experiment for $\lambda$ values produced by minimizing Wasserstein distance between the control distribution and the $\lambda$-control distribution constructed from the historical median condition.}
    \label{fig:lambda_fit}
\end{figure}

\newpage

\subsection{Bias-variance decomposition}
\label{app:biasVariance}

Revisiting Galton's work, his motivation was to investigate the statistical reliability of a large collection of independent judgments with varying degrees of expertise. After examining them, he concluded that the median was ``more creditable to the trustworthiness of a democratic judgment than might have been expected.'' In statistical terms, the reliability of an aggregation procedure $A_n$ based on $n$ judgments can be measured by its mean squared error
$$
e_n(A):=\mathbb{E}\big[(A_n-\theta)^2\big],
$$
where $\theta$ is the value we wish to approximate, let's say the \textit{ground truth}. In the machine learning literature, $e_n(A)$ is also called the mean squared error (MSE) or the $L^2$-risk. Previous seminal work (\cite{geman1992neural}, \cite{kohavi1996bias} among others) lets us understand the properties of the estimation error through its decomposition into two distinct sources, bias and variance. Formally, 

\begin{equation} \label{eq:bias_variance}
\mathbb{E}\big[(A_n-\theta)^2\big] =
\underbrace{\big(\mathbb{E}[A_n]-\theta\big)^2}_{\mathrm{Bias}_{A,n}^2}
+
\underbrace{\mathbb{E}\big[\big(A_n-\mathbb{E}[A_n]\big)^2\big]}_{\mathrm{Var}_{A,n}}.
\end{equation}
Using the decomposition it is possible to study crowd performance along two dimensions: whether after repeated experiments the average estimate is centered around the truth (bias component), and how concentrated or consistent the estimates are (variance component).

Most of the debate between the (geometric) mean and the median has been focused on comparing their biases. Without social influence, in both cases, the variance term is controlled by the central limit theorem that states that variance decreases at a $1/n$ rate and it approaches 0 as n goes to infinity, thus making this comparison sufficient. In dynamic settings where people influence each other, this is no longer true. 

\subsubsection{Bias-variance tradeoffs in social dynamics}

Simulating social processes and decomposing the error term in bias and variance can provide new insights in social systems that complement our convergence results. First, the bias-variance decomposition makes it possible to assess the potentially detrimental effects of social influence in systems with irreducible variance, once the system has converged. Second, our theorems characterize the limits of the process  but do not describe how fast convergence will happen. Comparing the variance component of error at each step against the no-influence benchmark of the same length isolates the transient variance due to social influence. This excess variance is crucial in the short and mid-term even in social systems where the variance eventually collapses to zero, such as those displaying the mean or the corrected median.

Recall that Theorem \ref{theoremMedian4} shows that when the displayed signal is the median, the answers of the initial participants can affect the empirical median in the long-term. Thus, rerunning history with different early responses could result to different outcomes, with the median converging anywhere within an interval of positive width. This implies that the variance term in \cref{eq:bias_variance} remains positive regardless of how many people have contributed their responses. in addition, as indicated by the simulations in section \ref{sec:convergence}, the time required for the social process to converge decreases as a function of the proportion of people copying the median.

By contrast, when the (geometric) mean is used as a social signal, or when a system using the median is corrected by removing copiers, Theorem \ref{theoremMean} shows that the social system has a deterministic limit which coincides with the actual mean of the latent distribution. This implies that the variance term in \cref{eq:bias_variance} over time drops to $0$. People are still influenced by previous responses, and social influence affects the course of events in the short or mid-term, producing transient variance when compared to aggregating judgments without social influence (i.e. the case of Galton). Nonetheless, the process always converges to the mean of the independent response distribution, and the variance component gradually reduces to zero. 


Although generating enough samples to obtain precise estimates for the bias and variance components of error is prohibitive in real world experiments due to the cost of the approach, it is possible to obtain an approximation by simulating people's behavior on real or synthetic data using a Monte-Carlo approach. 

The bias-variance decomposition is especially valuable for studying the \textit{corrected} median that we proposed, where copied answers are not included in the social signal. The correction promises that path-dependence due to copying will be eliminated, and the median evolves as if copying probability were $0$. Thus, it should have a unique equilibrium that coincides with the median of the control distribution. Still, the proposed correction has a potential weakness. In some occasions, consecutive correct answers may be interpreted as copying behavior and discarded. There is no way, ex ante, to distinguish between copiers and people knowing the truth. However, it is possible to assess the importance and potential complications introduced by this issue by simulating the process using the data from the control condition (where a proportion of people may have indeed provided the correct response as an estimate) and realistic assumptions about people's behavior (e.g. using fitted parameters for the behavioral model in each domain).

The general bias-variance approach that we put forward can be used to study social systems where other robust or corrected metrics are used to summarize social information, or even in other types of social systems where the truth is objectively verifiable and where agents update their opinions dynamically due to social interaction (e.g. bounded confidence models \cite{hegselmann2005opinion}, French-Degroot models \cite{degroot1974reaching}, etc.)

\subsubsection{Simulation procedures}

In our experimental setting, the mean squared error (MSE) is calculated using the normalized error $\frac{|\mathrm{final}-\mathrm{correct}|}{\sigma}$, where \(\sigma\) is the standard deviation of the control distribution (see Section~\ref{sec:sensitivity_additional_metrics}). We run simulations using experimental data from the control condition and best fitting estimates for model parameters from the historical median condition. We use these estimates as approximations for the social influence conditions. We then compare estimates for the bias and variance components of errors for the mean and median in the control and when they are used as social signals. 



\begin{figure} [htbp!]
    \centering
    \includegraphics[width=0.4\linewidth]{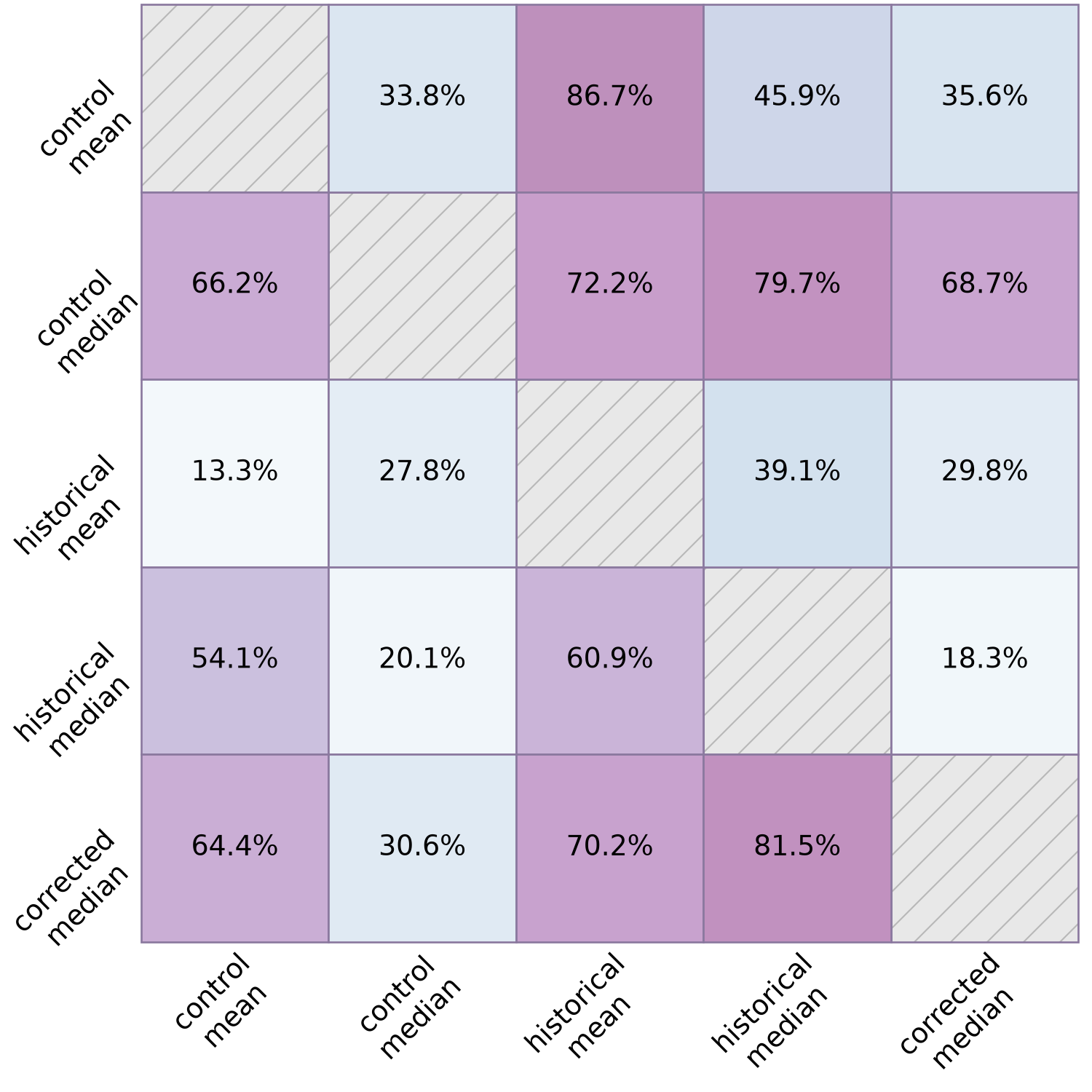}
    \caption{Percentage of tasks where row aggregator has lower average MSE than (outperforms) column aggregator across all 200 simulations, after $100$ users. Results stay qualitatively the same after 20,000 users.}
    \label{fig:comparisons_heatmap}
\end{figure}

For every task we perform $200$ simulations for each of the experimental conditions. In each simulation, we randomly sample \(20,000\) participants from the control distribution. In the social conditions (i.e., where participants received a signal), participants are assumed to follow the model of \eqref{eqModel2} with copying parameter \(c\) fixed to the average $c$ of the corresponding domain and \(\lambda\) parameter set to the value that minimizes the Wasserstein distance (see Appendix~\ref{sec:fitting_lambda}). In the corrected median condition, answers equal to the signal received are filtered out. This means that the final aggregated median comes only from the answers of people who did not repeat the previous response and that are fewer than 20,000. Using the data of all simulations, we compute the MSE and the variance after $N$ participants for multiple intermediate values of $N$. The MSE and the variance per condition are then averaged across simulations for each task, and these task-level averages are subsequently averaged within each domain. 
The group sizes in the original experimental conditions ranged from 110 to 130 participants per condition. 


\subsubsection{Results} 

First, to give an overview of the comparative performance of the different approaches at the end of the simulation, in Fig.~\ref{fig:comparisons_heatmap} we report the proportion of tasks in which each condition outperforms the others in pair-wise comparisons. Each cell represents the percentage of tasks in which the row aggregator outperforms the column aggregator after $100$ users. The results remain qualitatively consistent for larger values of $N$ and we report the results for $N=100$ to emulate the experimental setup. Notice that the control median wins each pairwise comparison in 66.2\%–79.7\% of tasks, and is the unique winner among all five in 51.6\%, supporting Galton's usage of this metric in his field experiments. In contrast, the historical mean is the aggregator performing worse than all other aggregators, in pairwise comparisons, in the vast majority of the tasks (more than 60\% of them). The historical mean performs worse than the control mean in 86.7\% of the tasks. Although the two estimators have the same bias (also see Figure \ref{fig:simulations_mse}), and their variance will eventually converge to 0, the historical mean process has not fully converged after 100 agents, which leads to poorer outcomes.

\begin{figure} [h!]
    \centering
    \includegraphics[width=0.9\linewidth]{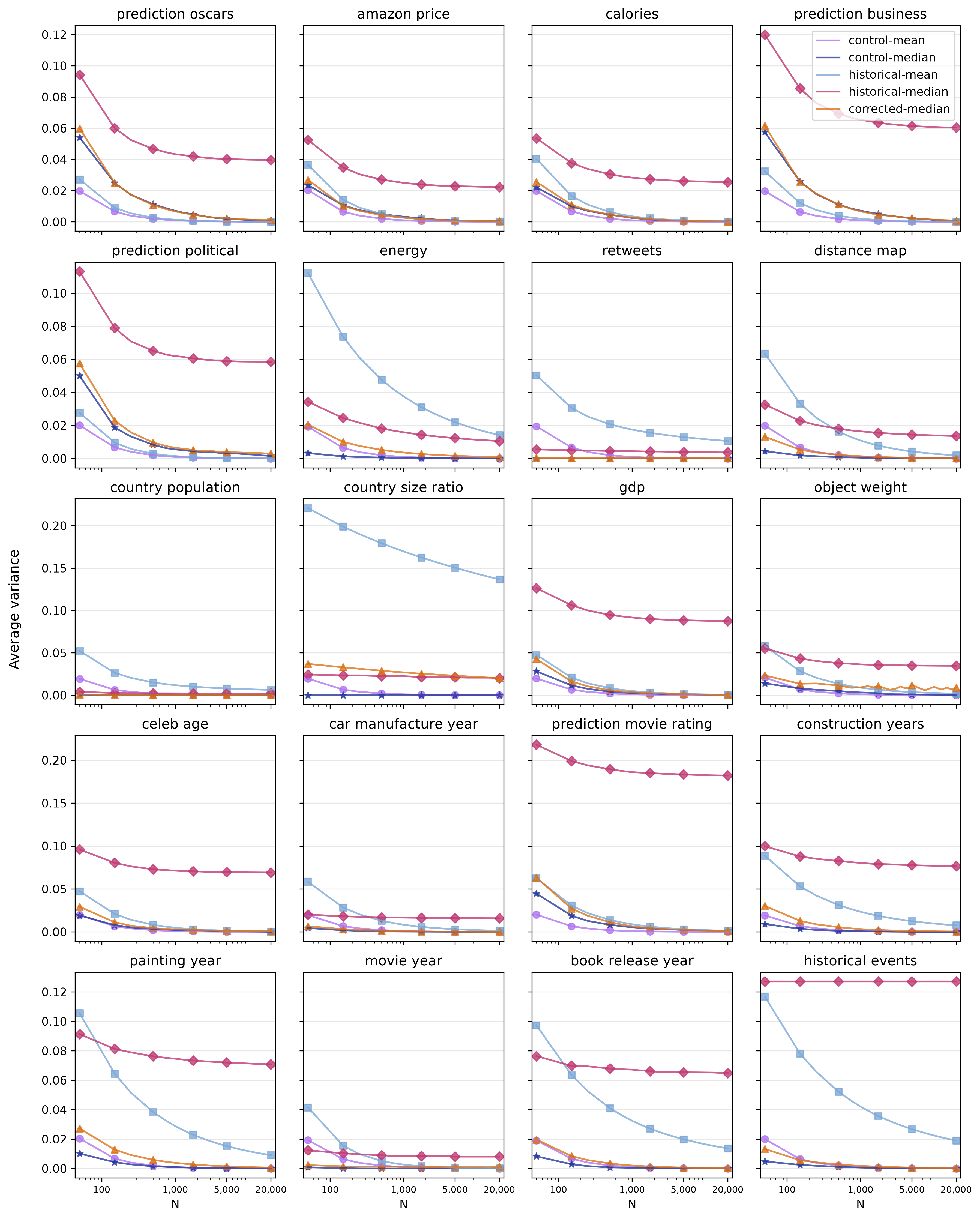}
    \caption{Normalized variance as a function of crowd size.
    For each task and procedure, variance across 200 simulation runs
    is divided by the variance of the task's control responses and
    then averaged across tasks within each domain. 
    Crowd size $N$ ranges from 50 to 20,000 on a logarithmic axis. 
    Historical-median variance remains constant at $N=20,000$ in many domains,
    whereas variances in all other conditions are generally
    smaller and converge to $0$ as $N$ increases. 
    Domains are ordered by increasing copying parameter.
    }
    \label{fig:simulations_variance}
\end{figure}

Further, the historical median outperforms the control mean in more than half the tasks and the historical mean in more than 60 \%. This implies that in many tasks the benefit from the smaller bias of the estimator exceeds the loss due to the irreducible variance. Finally, the corrected median mimics the behavior of the control median when compared to other conditions, and performs better than the other estimators in roughly the same proportion of tasks (but predictably performs worse than the control median in most tasks).

Furthermore, notice the variance in social systems where the median is used as a social signal is substantially larger than in the control condition (see Figures \ref{fig:simulations_variance} and \ref{fig:simulations_mse}). In addition, it is larger than in systems where the mean is used to summarize social information in 16 out of the 20 domains. In line with the convergence time simulations that we present in the main text, the variance for social systems using the median decreases sharply for the first hundred or few hundred agents, but then decelerates and eventually stabilizes. Further, note that the variance is a substantial component of the total error and, in line with our theory, increasingly so as the proportion of people copying increases (see the breakdown for domains towards the bottom of Figure \ref{fig:simulations_mse}).

\begin{figure} [h!]
    \centering
    \includegraphics[width=0.9\linewidth]{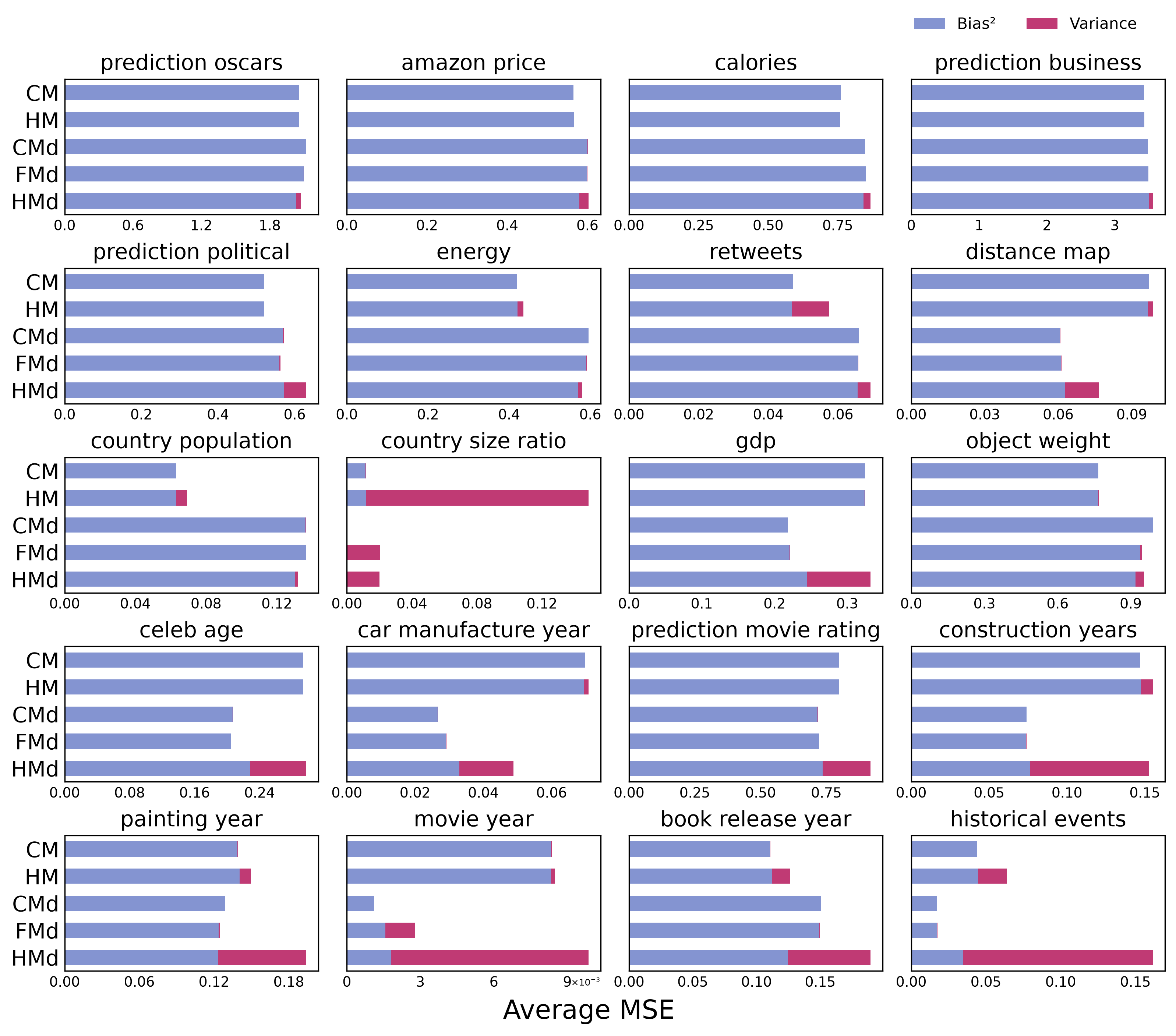}
    \caption{Normalized MSE decomposition after 20,000 agents.
    For each task and aggregator, squared error relative to the ground truth is divided by the variance of the task's control responses, averaged over 200 simulation runs, and then averaged across tasks within each domain. In the aggregator labels, \textit{C}, \textit{H}, and \textit{F} denote Control, Historical, and Filtered (Corrected), respectively, while \textit{M} denotes Mean and \textit{Md} denotes Median.
    No aggregator achieves the lowest MSE in every domain. The Historical Mean (HM) exhibits substantial variance in some domains, including country size ratio and historical events, owing to high skewness. As Fig.~\ref{fig:simulations_variance} shows, this variance declines slowly toward zero as the number of agents increases.
    Domains are ordered by increasing copying parameter.}
    \label{fig:simulations_mse}
\end{figure}

In social systems using the mean, by contrast, the variance of the social process tends to be slightly larger than the variance in systems when people judge independently. In most of the domains the variance drops close to zero, as predicted by the theory. In the remaining domains, the variance is still decreasing at the end of the simulation. The few domains where variance remains substantial after 20,000 agents are suggestive in regards to the mechanisms that can delay convergence. The country size ratio domain, for example, has an outlier estimate that is several orders of magnitude larger than the other estimates. Such outliers in combination with the parameters $c$ and $\lambda$, can substantially slow down convergence. Finally, with the exception of the country size domain, and in contrast to when the median is used as a social signal, variance is a much smaller component of the overall error.

Finally, using a corrected median as a social signal outperforms both using the mean and the median. It almost eliminates variance, while its bias is only slightly larger than the bias for the median in the control condition. This analysis also demonstrates that the potential accuracy losses by occasionally throwing away correct responses are minimal. Such information loss would occur only when the process has already converged to the correct response, and therefore its impact appears to be minimal.

\end{document}